\pdfoutput=1 %

\documentclass[11pt,letterpaper]{scrartcl}

\makeatletter
\DeclareOldFontCommand{\rm}{\normalfont\rmfamily}{\mathrm}
\DeclareOldFontCommand{\sf}{\normalfont\sffamily}{\mathsf}
\DeclareOldFontCommand{\tt}{\normalfont\ttfamily}{\mathtt}
\DeclareOldFontCommand{\bf}{\normalfont\bfseries}{\mathbf}
\DeclareOldFontCommand{\it}{\normalfont\itshape}{\mathit}
\DeclareOldFontCommand{\sl}{\normalfont\slshape}{\@nomath\sl}
\DeclareOldFontCommand{\sc}{\normalfont\scshape}{\@nomath\sc}
\makeatother

\usepackage[top=2.4cm, bottom=2.4cm, left=3.2cm, right=3cm,footskip=0.8cm]{geometry}

\usepackage[T1]{fontenc}
\usepackage[utf8]{inputenc}
\usepackage{abstract}

\usepackage[hidelinks]{hyperref}
\usepackage[parfill]{parskip}
\usepackage{slashed}
\usepackage{microtype}
\usepackage{csquotes}
\usepackage{graphicx}
\usepackage{amsmath}
\usepackage{mathtools}
\usepackage{amssymb}
\usepackage{braket}
\usepackage{array}
\usepackage{caption}
\usepackage{subcaption}
\usepackage{verbatim}
\usepackage{xcolor}

\usepackage[numbers,sort&compress]{natbib}

\usepackage[automark]{scrlayer-scrpage}
\clearpairofpagestyles
\ohead{\leftmark\ifstr{\rightmark}{\leftmark}{}{ -- \rightmark}}
\ofoot*{\centering\pagemark}
\usepackage{cleveref}

\usepackage[auth-sc,affil-it]{authblk}

\usepackage{scalefnt}
\newcommand{\abbrev}{\scalefont{.9}}
\newcommand{\IR}{\text{\abbrev IR}}

\newcommand{\UV}{\text{\abbrev UV}}
\newcommand{\QCD}{\text{\abbrev QCD}}

\newcommand{\PDF}{\text{\abbrev PDF}}

\newcommand{\qgraf}{\text{\abbrev QGRAF}}

\newcommand{\GPD}{\text{\abbrev GPD}}
\newcommand{\MSBAR}{\text{\abbrev $\overline{\text{MS}}$}}
\newcommand{\LmuP}{\ensuremath{L_\mu^\mathcal{P}}}
\newcommand{\LmuQ}{\ensuremath{L_\mu^\mathcal{Q}}}

\newcommand{\diffmaster}{\ensuremath{I^\eta(1,0,0,1)}}
\newcommand{\diffmastertwo}{\ensuremath{I^\eta(0,1,1,0)}}

\newcommand{\zt}{\tilde{z}}
\newcommand{\alphas}{\ensuremath{\alpha_\text{s}}}
\newcommand{\pz}{\ensuremath{p\cdot z}}

\newcounter{notecount}

\makeatletter
\renewcommand\maketitle{
	\begin{center}
		{\Large\bfseries\@title\par\vspace{0.3em}}
		{\scshape\@author\ifx\@date\@empty\else, \@date\fi}
	\end{center}
}
\makeatother

\newpairofpagestyles{firstpage}{
	\ohead*{\normalfont }%
	\ofoot*{\centering\pagemark}
}

\begin{document}
	\thispagestyle{firstpage}
	\title{One-loop matching of polarized quasi- and pseudo-distributions:\\ gluon correlator decomposition and the \texorpdfstring{$\gamma_5/\varepsilon$}{gamma5/epsilon} scheme}

	\author[1]{Christopher Monahan}
	\author[2]{Tobias Neumann}

	\affil[1]{Department of Physics, Colorado College, Colorado Springs, Colorado, USA}
	\affil[2]{Department of Physics, Southern Methodist University, Texas, USA}

	\date{}
	\maketitle

	\vspace{0.5cm}

	\begin{onecolabstract}
		\vspace{0.5cm}
		Lattice \QCD{} determinations of the gluon helicity distribution match equal-time matrix elements onto light-cone helicity \PDF{}s. This matching depends on two independent choices: how $\gamma_5$ and the Levi-Civita tensor are continued in dimensional regularization, and which correlator component is measured. Matching kernels can be paired only with \PDF{}s defined in the same prescription, which global helicity fits fix to one specific \MSBAR{} convention. We compute the one-loop polarized quark and gluon quasi- and pseudo-distributions across all four parton channels in the 't~Hooft--Veltman--Breitenlohner--Maison (HVBM) scheme, together with the finite quark renormalization that converts to the global-fit \MSBAR{} convention. We decompose the non-dual gluon correlator into six Lorentz-invariant form factors plus a seventh evanescent form factor that decouples from every fixed-component dual operator, and derive their ultraviolet mixing matrix. The matching kernel of any gluon operator with a non-vanishing tree-level matrix element then follows as a linear combination of the six component kernels without another loop calculation. All kernels are supplied in a machine-readable ancillary file.

		In addition to computing one-loop matching kernels, we clarify the scope of the existing support proof for pseudo-distributions. That proof guarantees support on $x \in [-1, 1]$ for the Lorentz-invariant amplitudes (form factors) of a correlator, whereas lattice determinations measure a fixed correlator component divided by a kinematic factor---a combination weighted by Ioffe-time-dependent coefficients outside the proof's scope. In an $x$-space pseudo-distribution, a pole at zero Ioffe time produces a constant outside $[-1, 1]$ unless the accompanying amplitude vanishes there, while poles at imaginary Ioffe time, such as from $1/(P^0)^2$ for a massive hadron, produce an exponential tail. At one loop for massless partons, only a zero-Ioffe-time pole occurs, and only in the gluon-in-quark channel, with a residue proportional to the quark axial charge. This residue vanishes for the operator used in current lattice determinations. For a massive hadron, however, kinematic singularities appear already in the covariant decomposition, including a zero-Ioffe-time pole for that operator. Whether an $x$-space pseudo-distribution has support on $[-1, 1]$ is thus a property of the chosen component and kinematic factor, and matters only when an analysis assumes that it vanishes outside $[-1, 1]$.

		For the operator used in current lattice determinations, our polarized kernels reproduce those of Balitsky, Morris, and Radyushkin (BMR). In the ratio scheme, however, normalizing by the zero-momentum unpolarized gluon matrix element imports BMR's earlier unpolarized kernel, which differs from our \MSBAR{} unpolarized kernel by finite terms from an omitted evanescent operator and a transverse-count convention. Although this unpolarized kernel difference leaves the gluon momentum fraction unaffected in the unpolarized ratio, it suppresses the extracted gluon helicity distribution---and hence the total gluon helicity---by an $\mathcal{O}(\alphas)$ shift of roughly $20\text{--}40\%$ for representative lattice parameters.
		\vspace{0.5cm}
	\end{onecolabstract}

	\newpage
	\tableofcontents

	\pagestyle{scrheadings}

	\newpage
\section{Introduction}
\label{sec:intro}

The lowest moments of the quark and gluon helicity parton distribution functions (\PDF{}s) give their respective contributions to the proton spin, yet the polarized sea-quark and especially the gluon helicity distributions remain poorly constrained by scattering data~\cite{Cruz-Martinez:2025ahf}.
Lattice \QCD{} determinations of the gluon helicity \PDF{} have therefore begun to enter global analyses~\cite{Karpie:2023nyg,Hunt-Smith:2024khs,Cocuzza:2025qvf}.

Light-cone helicity distributions~\cite{Collins:1981uw} cannot be evaluated directly in Euclidean lattice \QCD{}.
Instead, lattice calculations access them through equal-time quasi- and pseudo-distributions~\cite{Ji:2013dva,Radyushkin:2017cyf,Ma:2017pxb,Izubuchi:2018srq}, matched perturbatively across all four parton channels (a quark or gluon operator in a quark or gluon target).
This matching depends on two independent choices: how $\gamma_5$ and the Levi-Civita tensor $\varepsilon^{\mu\nu\rho\sigma}$ are continued in dimensional regularization, and which fixed Lorentz component of the equal-time quark or gluon correlator is measured.

An anticommuting $\gamma_5$ (naive dimensional regularization, NDR) is consistent at one loop in the quark-in-quark channel, and $\gamma_5$ does not appear in the gluon-in-gluon channel.
In a cyclic $d$-dimensional trace, however, NDR breaks down in the off-diagonal gluon-in-quark and quark-in-gluon channels (\cref{sec:scheme}); moreover, NDR leaves the continuation of $\varepsilon^{\mu\nu\rho\sigma}$ unspecified across all gluon channels.
By contrast, the 't~Hooft--Veltman--Breitenlohner--Maison (HVBM) scheme~\cite{tHooft:1972tcz,Breitenlohner:1977hr} fixes both continuations consistently across all four channels.
Global analyses define their \MSBAR{} helicity \PDF{}s in HVBM supplemented by a finite renormalization $z_{qq}$ of the quark operator~\cite{Vogelsang:1995vh,Mertig:1995ny}, and matching kernels must adopt this same convention to be paired with those \PDF{}s.

Earlier one-loop \MSBAR{} calculations provide matching kernels for a single gluon operator each: $\widetilde{M}_{00}$ of Balitsky, Morris, and Radyushkin (BMR)~\cite{Balitsky:2021cwr} and $O_{g,h}$ of Yao, Ji, and Zhang (YJZ)~\cite{Yao:2022vtp} (\cref{sec:definitions,sec:basis}), while ref.~\cite{Wang:2019tgg} studies a single gluon operator in a momentum-subtraction scheme with off-shell external states.
All existing lattice determinations evaluate $\widetilde{M}_{00}$ in BMR's ratio scheme, normalizing by the zero-momentum unpolarized gluon correlator~\cite{HadStruc:2022yaw,Khan:2022vot,Karpie:2023nyg,Chowdhury:2024ymm}.
Meanwhile, for $O_{g,h}$ in a quark target, Ji, Pang, Yao, and Zhang obtained a contribution proportional to the quark axial charge and the inverse field separation, corresponding to a pole at zero Ioffe time $\nu = -P\cdot z$~\cite{Ji:2025cbb} that raises the broader question of when $x$-space pseudo-distributions stay confined to $[-1, 1]$.
Lattice calculations can choose alternative field-strength components to improve the signal or reduce discretization effects~\cite{Monahan:2026skv}.
Three things are therefore needed: a general matching framework covering arbitrary gluon components in one explicit scheme, a clear account of their $x$-space support properties, and an assessment of how the ratio-scheme unpolarized normalization affects current lattice extractions (see also the Note added at the end of \cref{sec:conclusions} regarding ref.~\cite{Ji:2026cpj}).

In this paper, we compute the one-loop helicity quasi- and pseudo-distributions in all four channels in the HVBM scheme, covering both quark operators $\gamma^0\gamma_5$ and $\gamma^z\gamma_5$ as well as general gluon operators.
We decompose the non-dual gluon correlator into six Lorentz-invariant form factors and a seventh evanescent form factor that drops out of every fixed-component dual lattice operator, and derive their $7\times 7$ ultraviolet mixing matrix.
Every fixed-component gluon operator is a linear combination of the six non-evanescent form factors, so the matching kernel of any gluon operator with a non-vanishing tree-level matrix element follows immediately from the component kernels without another loop calculation.
The finite renormalization $z_{qq}$ converts to the global-fit \MSBAR{} convention and at one loop affects only the quark-in-quark kernel.
All form factors, bare distributions, and matching kernels are supplied in a machine-readable ancillary file (\cref{app:ancillary}).

We provide two independent scheme cross-checks: an anticommuting $\gamma_5$ in the quark-in-quark channel gives the converted kernel directly, and a Larin-type prescription~\cite{Larin:1993tq} in the gluon-in-quark channel reproduces the HVBM pseudo-distribution kernels.
For $\widetilde{M}_{00}$ in HVBM, our calculation reproduces BMR's gluon-in-gluon kernel and the gluon-in-quark term of their matching relation~\cite{Balitsky:2021cwr}.
For YJZ~\cite{Yao:2022vtp}, our HVBM results match their gluon-in-gluon and coordinate-space gluon-in-quark kernels for $O_{g,h}$ together with their quark-in-gluon kernel, and their quark-in-quark kernel agrees with ours in the global-fit convention.

Our full form-factor decomposition clarifies when an $x$-space pseudo-distribution stays confined to $[-1, 1]$.
Radyushkin proved $[-1, 1]$ support for the Lorentz-invariant amplitudes (form factors) of a correlator~\cite{Radyushkin:2016hsy,Radyushkin:2017cyf}. Lattice extractions, however, divide a fixed correlator component by a kinematic factor, introducing Ioffe-time-dependent coefficients that are not covered by that proof.
Under an $x$-space Fourier transform at fixed separation, a $1/\nu$ pole yields a non-zero constant outside $[-1, 1]$ unless its residue vanishes, while poles at imaginary Ioffe time---such as from $1/(P^0)^2$ for a massive hadron---yield an exponential tail.
At one loop for massless partons, only a $1/\nu$ pole arises, and only in the gluon-in-quark channel, with a residue proportional to the quark axial charge (see \cref{sec:results-gq}). This contribution vanishes for $\widetilde{M}_{00}$, reproduces the pole of ref.~\cite{Ji:2025cbb} for $O_{g,h}$, and accounts for the constant offset between our gluon-in-quark kernel and YJZ's printed momentum-space kernel~\cite{Yao:2022vtp}.
For a massive hadron, both singularity types appear in the covariant decomposition, including a $1/\nu$ pole in $\widetilde{M}_{00}/(P^0 P^z)$.
Support outside $[-1, 1]$ is thus a property of the chosen operator component and kinematic factor. The light-cone helicity \PDF{}s and Ioffe-time matching are unaltered, and the question of support enters only when an $x$-space analysis assumes that the pseudo-distribution vanishes for $|x| > 1$.

Finally, our results bear directly on current lattice gluon helicity determinations~\cite{HadStruc:2022yaw,Khan:2022vot,Karpie:2023nyg,Chowdhury:2024ymm}, which apply BMR's ratio-normalized matching relation~\cite{Balitsky:2021cwr}.
Normalizing by the zero-momentum unpolarized gluon correlator imports BMR's earlier unpolarized $\nu = 0$ kernel~\cite{Balitsky:2019krf}, which differs from our \MSBAR{} unpolarized kernel~\cite{Monahan:2026skv} by finite terms from an omitted evanescent operator and a transverse-count convention.
In addition, BMR's printed relation contains a color-factor misprint ($N_c$ in place of $C_F$) on the logarithmic quark-singlet term.
Applied to the same lattice data at one loop, BMR's unpolarized coefficient alone suppresses the extracted gluon helicity distribution---including the total gluon helicity $\Delta G$---by roughly $20\text{--}40\%$ at $\mathcal{O}(\alphas)$ for representative lattice parameters; when the color-factor misprint is also retained, the $\mathcal{O}(\alphas)$ shift exceeds one half in magnitude starting at separations of three lattice spacings ($a \approx 0.094$~fm).

In the sections that follow, \cref{sec:calculation} sets up the HVBM scheme, seven-form-factor gluon basis, renormalization, and matching; \cref{sec:results} presents the one-loop kernels, literature comparisons, and first-moment tests; \cref{sec:support} analyzes $x$-space pseudo-distribution support; \cref{sec:results-ratio} evaluates the ratio-scheme rescaling of current lattice determinations; and \cref{sec:conclusions} concludes.
Technical details are collected in \cref{app:hvbm-feynman,app:fourier,app:components,app:ancillary}.
\section{Calculation}
\label{sec:calculation}

\subsection{The \texorpdfstring{$\gamma_5$}{gamma5} and \texorpdfstring{$\varepsilon$}{Levi-Civita} scheme}
\label{sec:scheme}

In dimensional regularization, $\gamma_5$ and the Levi-Civita tensor $\varepsilon^{\mu\nu\rho\sigma}$ have no unique continuation away from four dimensions, and the chosen prescription fixes finite parts of the matching kernels.
We evaluate all four channels in the 't~Hooft--Veltman--Breitenlohner--Maison (HVBM) scheme~\cite{tHooft:1972tcz,Breitenlohner:1977hr}, in which $\gamma_5$ and $\varepsilon^{\mu\nu\rho\sigma}$ remain purely four-dimensional while the metric tensor, Dirac matrices, and loop momenta split into four-dimensional and $(d-4)$-dimensional parts.
Each equal-time operator is continued to $d$ dimensions as the fixed four-dimensional components measured on the lattice: none of its Lorentz indices extend beyond the four physical directions, and any transverse sum within the operator runs over the two physical transverse directions.
Any index contracted into $\varepsilon^{\mu\nu\rho\sigma}$ is likewise four-dimensional, so a transverse contraction of this kind counts two directions.
Every remaining Lorentz index, including indices generated inside the loop, is $d$-dimensional.
It spans $d-2$ transverse directions only where contractions with the external momenta and fixed operator components project out the temporal and longitudinal directions.
These index counts affect the matching kernels directly: a $d$-dependent count multiplying the collinear pole leaves a finite term in the matching kernel, just as in the finite remainder of the unpolarized gluon kernel~\cite{Monahan:2026skv}.

A simpler alternative is naive dimensional regularization (NDR), in which $\gamma_5$ anticommutes with all $d$ Dirac matrices, but its consistency depends on how $\gamma_5$ enters each channel.
In the quark-in-quark channel, the target helicity projector closes the quark line into a trace containing two $\gamma_5$ matrices---one from the operator and one from the projector---which anticommute through the trace to meet and square to the identity, leaving no trace with a single $\gamma_5$.
NDR is therefore consistent there, and we compute it in parallel as a cross-check (\cref{sec:setup,sec:results-qq}).
In the gluon-in-quark channel, by contrast, the target projector supplies the sole $\gamma_5$, closing the quark line into a trace with one $\gamma_5$ and four Dirac matrices.
With a cyclic $d$-dimensional trace and a fully anticommuting $\gamma_5$, that trace vanishes for $d \neq 4$, rendering cyclic-trace NDR inconsistent~\cite{Jegerlehner:2000dz} (whereas an open-line anticommuting $\gamma_5$ avoids the cyclic trace, as in ref.~\cite{Ji:2026cpj}) and inducing HVBM-type mixing in gluon-in-quark subgraphs~\cite{Matiounine:1998re}.
In the quark-in-gluon channel, the operator places a single $\gamma_5$ inside a closed quark loop, where the same cyclic-trace argument rules out NDR~\cite{Jegerlehner:2000dz}.
In the gluon-in-gluon channel, $\gamma_5$ does not appear, and only the continuation of $\varepsilon^{\mu\nu\rho\sigma}$ enters.
NDR is thus available only for the quark-in-quark cross-check.

Among earlier one-loop calculations, BMR~\cite{Balitsky:2021cwr} state no prescription for $\gamma_5$ or $\varepsilon^{\mu\nu\rho\sigma}$.
YJZ~\cite{Yao:2022vtp} define $\gamma_5$ by its four-dimensional expression and take the transverse indices of their gluon operator $O_{g,h}$ (\cref{sec:basis}) to be $(d-2)$-dimensional, without stating how $\varepsilon^{\mu\nu\rho\sigma}$ is continued or specifying a finite renormalization.

\subsection{Definitions}
\label{sec:definitions}

Following ref.~\cite{Monahan:2026skv}, we use the mostly-minus Minkowski metric with hadron momentum $P = (P^0,0,0,P^z)$ and spacelike separation $z^\mu = (0,0,0,\zt)$ ($z^2 = -\zt^2$).
The bare equal-time (ET) quark helicity matrix element in a positive-helicity hadron state $\ket{H(P,+)}$ is
\begin{equation}\label{eq:pol-QmatelemET}
	\mathcal{Q}_{\Gamma,\text{ET}}^{\text{bare}}(\zt,P^z) = \braket{H(P,+) \mid \overline{\Psi}(z)\tau_f\Gamma W(z,0) \Psi(0) \mid H(P,+)}\,, \qquad \Gamma = \gamma^z\gamma_5,\, \gamma^0\gamma_5\,.
\end{equation}
Here $\tau_f$ is the quark flavor projector and $W(z,0)$ is the straight Wilson line from $0$ to $z$ (in the fundamental representation for quarks and the adjoint representation for gluons below).
For the massless on-shell partonic states of our calculation ($P = p$, $p^0 = p^z$), the open-index correlator with a fixed four-dimensional index $\alpha$ decomposes into two scalar helicity form factors of $\nu = -P\cdot z$ and $z^2$:
\begin{equation}\label{eq:pol-quarkFF}
	\mathcal{Q}_{\gamma^\alpha\gamma_5,\text{ET}}^{\text{bare}}(\zt,P^z) = \eta_{pp}P^\alpha \Delta\mathcal{M}_{pp}^{q,\text{bare}}(\nu,z^2) + z^\alpha \Delta\mathcal{M}_z^{q,\text{bare}}(\nu,z^2)\,.
\end{equation}
Here $\eta_{pp} = \frac{1}{2}\operatorname{Tr}\mathbf{1} = 2$ sets the tree-level normalization, giving $\Delta\mathcal{M}_{pp}^{q,(0)} = e^{ip\cdot z}$ and $\Delta\mathcal{M}_z^{q,(0)} = 0$ for an external quark of momentum $p$.
For a massive hadron, additional structures involving the hadron spin vector also enter (\cref{sec:support}).
We take $\operatorname{Tr}\mathbf{1} = 4$ throughout (whereas ref.~\cite{Monahan:2026skv} kept $\operatorname{Tr}\mathbf{1} = d$); the matching kernels are unchanged under either choice.
With $z^0 = 0$, $\Gamma = \gamma^0\gamma_5$ isolates $\Delta\mathcal{M}_{pp}^{q,\text{bare}}$ alone, whereas $\Gamma = \gamma^z\gamma_5$ also receives a contribution from the higher-twist form factor $\Delta\mathcal{M}_z^{q,\text{bare}}$.
Both operators are used on the lattice (\cref{sec:results-qq,sec:support}), so we evaluate both.

For the gluon helicity distributions, the bare equal-time correlator places $G_{\mu\nu}$ at $z$ and the dual field strength $\widetilde G_{\rho\sigma}$ at the origin,
\begin{equation}\label{eq:pol-matelemET}
	\widetilde{\mathcal{G}}_{\mu\nu\rho\sigma,\text{ET}}^{\text{bare}}(\zt,P^z) = \braket{H(P,+) \mid G_{\mu\nu}(z) W(z,0) \widetilde G_{\rho\sigma}(0) \mid H(P,+)}\,.
\end{equation}
For general Lorentz components, this single-helicity matrix element mixes the helicity difference with the helicity average (the dual of the unpolarized correlator), so we project onto the helicity difference in \cref{sec:basis}.
Following YJZ~\cite{Yao:2022vtp}, we define the dual field strength, $\gamma_5$, and the Levi-Civita sign convention as
\begin{equation}\label{eq:pol-dual}
	\widetilde G_{\rho\sigma} = \tfrac12\varepsilon_{\rho\sigma\kappa\lambda}G^{\kappa\lambda}\,, \qquad \gamma_5 = i\gamma^0\gamma^1\gamma^2\gamma^3\,, \qquad \varepsilon^{0123} = +1\,.
\end{equation}
The tree-normalized form factors, distributions, matching kernels in all four channels, and ancillary file are independent of the overall sign conventions for $\varepsilon^{0123}$ and $\gamma_5$ (when varied consistently with the physical helicity states), while the explicit factors of $i$ in the gluon definitions and operator relations below hold at $\varepsilon^{0123} = +1$.

The equal-time distributions match onto the light-cone helicity \PDF{}s, whose bare forms are
\begin{align}
	\Delta f_{q/H}^\text{bare}(x) & = \int_{-\infty}^{\infty}\frac{\mathrm{d}\xi^-}{4\pi} e^{-i\xi^- x P^+}\, \mathcal{Q}_{\gamma^+\gamma_5,\text{LC}}^{\text{bare}}(\xi^-)\,, \label{eq:pol-quarkPDF} \\
	x \Delta f_{g/H}^\text{bare}(x) & = i\int_{-\infty}^{\infty}\frac{\mathrm{d}\xi^-}{2\pi P^+} e^{-i\xi^- x P^+} g^{\nu\sigma} \widetilde{\mathcal{G}}^{\text{bare}}_{+\nu\sigma+,\text{LC}}(\xi^-)\,. \label{eq:pol-gluonPDF}
\end{align}
Here $\mathcal{Q}_{\gamma^+\gamma_5,\text{LC}}^{\text{bare}}$ and $\widetilde{\mathcal{G}}_{+\nu\sigma+,\text{LC}}^{\text{bare}}$ are the light-cone counterparts of \cref{eq:pol-QmatelemET,eq:pol-matelemET} at light-like separation $\xi^-$.
We follow Diehl~\cite{Diehl:2003ny} for the helicity definitions and refs.~\cite{Collins:1981uw,CTEQ:1993hwr,Collins:2011zzd} for the normalizations inherited from the unpolarized case (Diehl's $\varepsilon_{0123} = +1$ maps his prefactor $-i$ onto our $+i$ at $\varepsilon^{0123} = +1$).
In \cref{eq:pol-gluonPDF}, $g^{\nu\sigma}$ contracts an index of the four-dimensional Levi-Civita tensor of $\widetilde{G}_{\sigma+}$ (restricting the sum to four dimensions), while field-strength antisymmetry eliminates the $\pm$ directions, leaving a sum over the two physical transverse directions (\cref{sec:scheme}).

On the lattice side, Fourier transforming with respect to $\zt$ at fixed momentum $P^z$ yields the bare helicity quasi-distributions for massless on-shell partons ($P^0 = P^z$):
\begin{align}
	\Delta\tilde{f}^\text{quasi,bare}_{q/H}(x,P^z) & = \int_{-\infty}^{\infty}\frac{\mathrm{d}\zt}{4\pi} e^{i\zt x P^z} \mathcal{Q}_{\Gamma,\text{ET}}^{\text{bare}}(\zt,P^z)\,, \label{eq:pol-fqquasi} \\
	x \Delta\tilde{f}^\text{quasi,bare}_{g/H}(x,P^z) & = -i\int_{-\infty}^{\infty}\frac{\mathrm{d}\zt}{2\pi P^z} e^{i\zt x P^z} \widetilde{\mathcal{G}}_{\text{op}}^{\text{bare}}(\zt,P^z)\,. \label{eq:pol-fgquasi}
\end{align}
For a massive hadron, $\gamma^z\gamma_5$ carries an additional $P^z/P^0$ factor from the longitudinal spin vector (\cref{sec:support}).
Here $\widetilde{\mathcal{G}}_{\text{op}}^{\text{bare}}$ denotes any fixed-component gluon operator, formed as a linear combination of fixed four-dimensional components of the helicity difference of $G_{\mu\nu}(z)W(z,0)\widetilde{G}_{\rho\sigma}(0)$ (half the difference between \cref{eq:pol-matelemET} and its negative-helicity counterpart), which \cref{sec:basis} expresses in terms of form factors.
Current lattice determinations use the index pattern of the unpolarized gluon operator of ref.~\cite{Monahan:2026skv}, summed over the two transverse directions $i, j \in \{1,2\}$:
\begin{equation}\label{eq:pol-Gg-ET}
	-\widetilde{M}_{00}(\zt,P^z) = \sum_{i=1}^{2}\Big[\widetilde{\mathcal{G}}_{i00i,\text{ET}}^{\text{bare}}(\zt,P^z) + \sum_{j=1}^{2}\widetilde{\mathcal{G}}_{ijji,\text{ET}}^{\text{bare}}(\zt,P^z)\Big]\,.
\end{equation}
Here $\widetilde{M}_{00} = \widetilde{M}_{0i;0i} + \widetilde{M}_{ij;ij}$ (summed over $i, j \in \{1,2\}$) is the operator of BMR~\cite{Balitsky:2021cwr}, with $\widetilde{M}_{\mu\alpha;\nu\beta}$ the matrix element of $G_{\mu\alpha}(z) W(z,0) \widetilde{G}_{\nu\beta}(0)$; the minus sign in \cref{eq:pol-Gg-ET} follows from field-strength antisymmetry.

Fourier transforming instead with respect to the Ioffe time $\nu = \zt P^z = -P\cdot z$ at fixed $z^2$ (evaluated as a principal-value integral at $\nu = 0$, \cref{sec:support}) gives the bare helicity pseudo-distributions.
For the quark operators $\Gamma = \gamma^\alpha\gamma_5$ with $\alpha = 0$ or $z$ (no sum over $\alpha$) and massless on-shell partons ($P^0 = P^z$),
\begin{equation}\label{eq:pol-fqpseudo}
	\Delta\tilde{f}^\text{pseudo,bare}_{q/H}(x,z^2) = \int_{-\infty}^{\infty}\frac{\mathrm{d}\nu}{2\pi} e^{ix\nu} \frac{\mathcal{Q}_{\gamma^\alpha\gamma_5,\text{ET}}^{\text{bare}}(\zt,P^z)}{\eta_{pp}P^\alpha}\,, \qquad \alpha = 0, z\,.
\end{equation}
For a massive hadron, the spin vector swaps $P^0 \leftrightarrow P^z$, yielding normalizations $\gamma^0\gamma_5/(2P^z)$ and $\gamma^z\gamma_5/(2P^0)$ (\cref{sec:support}).
By \cref{eq:pol-quarkFF}, the integrand reduces to $\Delta\mathcal{M}_{pp}^{q,\text{bare}}$ for $\alpha = 0$ and adds $\tfrac{\zt}{2P^z}\Delta\mathcal{M}_z^{q,\text{bare}}$ for $\alpha = z$, separating the two quark matching kernels (\cref{sec:results-qq}).
For a fixed-component gluon operator $\widetilde{\mathcal{G}}_{\text{op}}^{\text{bare}}$, the bare pseudo-distribution is
\begin{equation}\label{eq:pol-fgpseudogen}
	x \Delta\tilde{f}^\text{pseudo,bare}_{g/H}(x,z^2) = -i\int_{-\infty}^{\infty}\frac{\mathrm{d}\nu}{2\pi (P^z)^2} e^{ix\nu} \widetilde{\mathcal{G}}_{\text{op}}^{\text{bare}}(\zt,P^z)\,.
\end{equation}

\subsection{Gluon form-factor basis}
\label{sec:basis}

The four Lorentz indices of the gluon correlator allow many fixed-component combinations on the lattice.
To handle all of them at once, we decompose the helicity difference of the non-dual gluon correlator for massless on-shell partonic states ($p^\mu = (p^z, 0, 0, p^z)$), following ref.~\cite{Monahan:2026skv}:
\begin{equation}\label{eq:pol-DeltaG-def}
	\begin{aligned}
	\Delta\mathcal{G}^{\mu\nu\rho\sigma,\text{bare}}(z,p) = \tfrac12\Big[ & \braket{p,+ \mid G^{\mu\nu}(z) W(z,0) G^{\rho\sigma}(0) \mid p,+} \\
	& - \braket{p,- \mid G^{\mu\nu}(z) W(z,0) G^{\rho\sigma}(0) \mid p,-}\Big]\,.
	\end{aligned}
\end{equation}
Splitting the metric in HVBM as $g^{\mu\nu} = \bar{g}^{\mu\nu} + \hat{g}^{\mu\nu}$ (into its four-dimensional part $\bar{g}^{\mu\nu}$ and $(d-4)$-dimensional part $\hat{g}^{\mu\nu}$) with a four-dimensional Levi-Civita tensor yields seven independent structures in $d$ dimensions and six at $d = 4$:
\begin{align}
	\Delta\mathcal{G}^{\mu\nu\rho\sigma,\text{bare}}(z,p) = {} & \frac{i}{2}\,\varepsilon^{\rho\sigma}{}_{\kappa\lambda}\Big[ \big( g^{\mu\kappa} p^\nu p^\lambda - g^{\mu\lambda} p^\nu p^\kappa - g^{\nu\kappa} p^\mu p^\lambda + g^{\nu\lambda} p^\mu p^\kappa \big) \Delta\mathcal{M}_{pp}^{g,\text{bare}}(\nu,z^2) \nonumber \\
	& \enspace + \big( g^{\mu\kappa} z^\nu z^\lambda - g^{\mu\lambda} z^\nu z^\kappa - g^{\nu\kappa} z^\mu z^\lambda + g^{\nu\lambda} z^\mu z^\kappa \big) \Delta\mathcal{M}_{zz}^{g,\text{bare}}(\nu,z^2) \nonumber \\
	& \enspace + \big( g^{\mu\kappa} z^\nu p^\lambda - g^{\mu\lambda} z^\nu p^\kappa - g^{\nu\kappa} z^\mu p^\lambda + g^{\nu\lambda} z^\mu p^\kappa \big) \Delta\mathcal{M}_{zp}^{g,\text{bare}}(\nu,z^2) \nonumber \\
	& \enspace + \big( g^{\mu\kappa} p^\nu z^\lambda - g^{\mu\lambda} p^\nu z^\kappa - g^{\nu\kappa} p^\mu z^\lambda + g^{\nu\lambda} p^\mu z^\kappa \big) \Delta\mathcal{M}_{pz}^{g,\text{bare}}(\nu,z^2) \nonumber \\
	& \enspace + \big( p^\mu z^\nu - p^\nu z^\mu \big) \big( p^\kappa z^\lambda - p^\lambda z^\kappa \big) \Delta\mathcal{M}_{ppzz}^{g,\text{bare}}(\nu,z^2) \nonumber \\
	& \enspace + \big( g^{\mu\kappa} g^{\nu\lambda} - g^{\mu\lambda} g^{\nu\kappa} \big) \Delta\mathcal{M}_{gg}^{g,\text{bare}}(\nu,z^2) \Big] \nonumber \\
	& + i\,\big( \hat g^{\mu\rho} \varepsilon^{pz\nu\sigma} - \hat g^{\nu\rho} \varepsilon^{pz\mu\sigma} - \hat g^{\mu\sigma} \varepsilon^{pz\nu\rho} + \hat g^{\nu\sigma} \varepsilon^{pz\mu\rho} \big) \Delta\mathcal{M}_{\text{ev}}^{g,\text{bare}}(\nu,z^2)\,. \label{eq:pol-Manb}
\end{align}
Here we use the shorthand $\varepsilon^{p z \nu\sigma} \equiv p_\alpha z_\beta \varepsilon^{\alpha\beta\nu\sigma}$ for vector contractions into $\varepsilon$.
The first six structures are the duals, on the second index pair, of the six unpolarized structures of ref.~\cite{Monahan:2026skv}.
The seventh structure carries the $(d-4)$-dimensional metric $\hat{g}^{\mu\nu}$ and is evanescent, with no unpolarized counterpart; we retain it because the one-loop correlator projects onto it in $d$ dimensions, so all seven structures are needed for a complete basis.

Since a polarized gluon lattice operator places the dual field strength at the origin, its matrix elements follow by applying the dual \eqref{eq:pol-dual} to the second index pair of \cref{eq:pol-Manb}:
\begin{align}
	\tfrac12\varepsilon^{\rho\sigma}{}_{\kappa\lambda}\,\Delta\mathcal{G}^{\mu\nu\kappa\lambda,\text{bare}}(z,p) = {} & -i\Big[ \big( g^{\mu\rho} p^\nu p^\sigma - g^{\mu\sigma} p^\nu p^\rho - g^{\nu\rho} p^\mu p^\sigma + g^{\nu\sigma} p^\mu p^\rho \big) \Delta\mathcal{M}_{pp}^{g,\text{bare}}(\nu,z^2) \nonumber \\
	& \enspace + \big( g^{\mu\rho} z^\nu z^\sigma - g^{\mu\sigma} z^\nu z^\rho - g^{\nu\rho} z^\mu z^\sigma + g^{\nu\sigma} z^\mu z^\rho \big) \Delta\mathcal{M}_{zz}^{g,\text{bare}}(\nu,z^2) \nonumber \\
	& \enspace + \big( g^{\mu\rho} z^\nu p^\sigma - g^{\mu\sigma} z^\nu p^\rho - g^{\nu\rho} z^\mu p^\sigma + g^{\nu\sigma} z^\mu p^\rho \big) \Delta\mathcal{M}_{zp}^{g,\text{bare}}(\nu,z^2) \nonumber \\
	& \enspace + \big( g^{\mu\rho} p^\nu z^\sigma - g^{\mu\sigma} p^\nu z^\rho - g^{\nu\rho} p^\mu z^\sigma + g^{\nu\sigma} p^\mu z^\rho \big) \Delta\mathcal{M}_{pz}^{g,\text{bare}}(\nu,z^2) \nonumber \\
	& \enspace + \big( p^\mu z^\nu - p^\nu z^\mu \big) \big( p^\rho z^\sigma - p^\sigma z^\rho \big) \Delta\mathcal{M}_{ppzz}^{g,\text{bare}}(\nu,z^2) \nonumber \\
	& \enspace + \big( g^{\mu\rho} g^{\nu\sigma} - g^{\mu\sigma} g^{\nu\rho} \big) \Delta\mathcal{M}_{gg}^{g,\text{bare}}(\nu,z^2) \Big]\,. \label{eq:pol-Manb-dual}
\end{align}
The four-dimensional Levi-Civita tensor on the left-hand side restricts $\rho, \sigma$ to four dimensions (so $g^{\mu\rho} = \bar{g}^{\mu\rho}$ on the right-hand side) and annihilates $\hat{g}^{\mu\nu}$, eliminating $\Delta\mathcal{M}_{\text{ev}}^{g,\text{bare}}$ from every fixed-component lattice operator.
In the single positive-helicity state $\ket{H(P,+)}$, the correlator \eqref{eq:pol-matelemET} adds the dual of the helicity difference \eqref{eq:pol-DeltaG-def}, given by \cref{eq:pol-Manb-dual}, to the helicity average (the dual of the unpolarized correlator).
For $\widetilde{M}_{00}$ this helicity average vanishes, so the single-state matrix element equals the helicity difference, whereas for an arbitrary component it can survive (\cref{sec:definitions}).

To make fixed-component operator coefficients dimensionless pure numbers (matching the rescaling of ref.~\cite{Monahan:2026skv}), we define tilde form factors, assigning $\nu$ to the evanescent structure since it carries one power of $p^\mu$ and one of $z^\mu$:
\begin{equation}\label{eq:pol-tildeformfactors}
	\begin{aligned}
	\Delta\mathcal{\widetilde M}_{pp}^{g,\text{bare}}(\nu,z^2) &= (p^z)^2 \Delta\mathcal{M}_{pp}^{g,\text{bare}}(\nu,z^2)\,, &
	\Delta\mathcal{\widetilde M}_{zz}^{g,\text{bare}}(\nu,z^2) &= \zt^2 \Delta\mathcal{M}_{zz}^{g,\text{bare}}(\nu,z^2)\,, \\
	\Delta\mathcal{\widetilde M}_{zp}^{g,\text{bare}}(\nu,z^2) &= \nu \Delta\mathcal{M}_{zp}^{g,\text{bare}}(\nu,z^2)\,, &
	\Delta\mathcal{\widetilde M}_{pz}^{g,\text{bare}}(\nu,z^2) &= \nu \Delta\mathcal{M}_{pz}^{g,\text{bare}}(\nu,z^2)\,, \\
	\Delta\mathcal{\widetilde M}_{ppzz}^{g,\text{bare}}(\nu,z^2) &= \nu^2 \Delta\mathcal{M}_{ppzz}^{g,\text{bare}}(\nu,z^2)\,, &
	\Delta\mathcal{\widetilde M}_{gg}^{g,\text{bare}}(\nu,z^2) &= \Delta\mathcal{M}_{gg}^{g,\text{bare}}(\nu,z^2)\,, \\
	\Delta\mathcal{\widetilde M}_{\text{ev}}^{g,\text{bare}}(\nu,z^2) &= \nu \Delta\mathcal{M}_{\text{ev}}^{g,\text{bare}}(\nu,z^2)\,.
	\end{aligned}
\end{equation}
With this rescaling, the coefficients of any fixed-component operator for massless on-shell partons ($p^0 = p^z$) become pure numbers independent of kinematics.
Exchange, hermiticity, and parity--time symmetries force every tilde form factor to be odd in $\nu$ to all orders, so the momentum-weighted gluon helicity distributions $x\Delta\tilde{f}_{g}$ are odd in $x$.

For massless on-shell partons, every fixed four-dimensional component of \cref{eq:pol-Manb-dual} reduces to $-i$ times a linear combination of the six non-evanescent tilde form factors with real, kinematics-independent coefficients $c_k$:
\begin{equation}\label{eq:pol-general-G}
	\widetilde{\mathcal{G}}_{\text{op}}^{\text{bare}} = -i\sum_k c_k\, \Delta\mathcal{\widetilde M}_k^{g,\text{bare}}\,.
\end{equation}
At $\varepsilon^{0123} = +1$, BMR's operator $\widetilde{M}_{00}$~\cite{Balitsky:2021cwr} enters \cref{eq:pol-Gg-ET} as $-\widetilde{M}_{00}$, with $c_{pp} = 2$ and all other $c_k = 0$, isolating the leading-twist form factor alone:
\begin{equation}\label{eq:pol-Gg-Mpp-tilde}
	-\widetilde{M}_{00} = -2i\,\Delta\mathcal{\widetilde M}_{pp}^{g,\text{bare}}\,.
\end{equation}
By contrast, YJZ's operator $O_{g,h} = i\varepsilon_\perp^{\mu\nu} F_{z\mu}(z)W(z,0)F_{\nu z}(0)$~\cite{Yao:2022vtp} combines $\Delta\mathcal{\widetilde M}_{pp}^{g,\text{bare}}$ and $\Delta\mathcal{\widetilde M}_{zp}^{g,\text{bare}}$; here $F$ is the field strength, $\varepsilon_\perp^{\mu\nu}$ is the transverse Levi-Civita tensor, and YJZ's definition carries an additional overall $\zt^2$ factor that cancels in tree normalization.
For any operator with $c_{pp} \neq 0$, tree normalization divides out the full tree-level coefficient of $\Delta\mathcal{\widetilde M}_{pp}^{g,\text{bare}}$---both the factor $-i c_{pp}$ in \cref{eq:pol-general-G} and any overall prefactor in the operator's definition---yielding $\Delta\mathcal{\widetilde M}_{pp}^{g,\text{bare}} + \sum_{k\neq pp} (c_k/c_{pp})\,\Delta\mathcal{\widetilde M}_k^{g,\text{bare}}$.
Tree-normalized at fixed four-dimensional components, $\widetilde{M}_{00}$ is $\Delta\mathcal{\widetilde M}_{pp}^{g,\text{bare}}$ and $O_{g,h}$ is $\Delta\mathcal{\widetilde M}_{pp}^{g,\text{bare}} + \Delta\mathcal{\widetilde M}_{zp}^{g,\text{bare}}$.
Components with $c_{pp} = 0$ have no tree-level matrix element and cannot be tree-normalized; their one-loop distribution is simply the $\sum_k (c_k/2)$ sum of the tree-normalized component distributions defined below.
Computing the matching kernel once per form factor thus fixes the kernel of any fixed-component gluon operator with $c_{pp} \neq 0$ (\cref{sec:matching}).

Substituting \cref{eq:pol-general-G} into \cref{eq:pol-fgpseudogen} separates the operator coefficients $c_k$ from the Fourier integrals:
\begin{equation}\label{eq:pol-pseudo-tilde-expansion}
	\begin{aligned}
	x \Delta\tilde{f}^\text{pseudo,bare}_{g/H}(x,z^2) &= -\sum_k c_k \int_{-\infty}^{\infty}\frac{\mathrm{d}\nu}{2\pi (P^z)^2}\, e^{ix\nu}\, \Delta\mathcal{\widetilde M}_k^{g,\text{bare}}(\nu,z^2) \\
	& \equiv \sum_k \frac{c_k}{2}\, x \Delta\tilde{f}^\text{pseudo,bare}_{g/H,\Delta\mathcal{M}_k}(x,z^2)\,.
	\end{aligned}
\end{equation}
Each bare component pseudo-distribution $x\Delta\tilde{f}^\text{pseudo,bare}_{g/H,\Delta\mathcal{M}_k}$ is thereby normalized with the factor $-2$ corresponding to $c_{pp} = 2$, matching the unit-tree-normalized displays in \cref{app:components} and the ancillary file.
The bare quasi-distributions admit an analogous expansion.
For $\widetilde{\mathcal{G}}_{\text{op}}^{\text{bare}} = -\widetilde{M}_{00}$ ($c_{pp} = 2$), \cref{eq:pol-pseudo-tilde-expansion} reduces to
\begin{equation}\label{eq:pol-fgpseudo}
	x \Delta\tilde{f}^\text{pseudo,bare}_{g/H}(x,z^2) = {-}2\int_{-\infty}^{\infty}\frac{\mathrm{d}\nu}{2\pi} e^{ix\nu} \Delta\mathcal{M}_{pp}^{g,\text{bare}}(\nu,z^2)\,.
\end{equation}

At tree level, only the leading-twist form factors $\Delta\mathcal{M}_{pp}^{q}$ and $\Delta\mathcal{M}_{pp}^{g}$ are non-zero, so for any tree-normalized gluon operator ($c_{pp} = 2$ in \cref{eq:pol-fgquasi,eq:pol-fgpseudogen}, such as $-\widetilde{M}_{00}$) both quasi- and pseudo-distributions reduce to
\begin{equation}\label{eq:pol-ftree}
	\begin{aligned}
	\Delta\tilde{f}_{q/q}^{\text{quasi},(0)}(x) &= \Delta\tilde{f}_{q/q}^{\text{pseudo},(0)}(x) = \delta(1-x)\,, \\
	x\Delta\tilde{f}_{g/g}^{\text{quasi},(0)}(x) &= x\Delta\tilde{f}_{g/g}^{\text{pseudo},(0)}(x) = \delta(1-x) - \delta(1+x)\,.
	\end{aligned}
\end{equation}
The one-loop counterterm column of \cref{sec:renormalization} and the matching relations of \cref{sec:matching} normalize against these tree-level distributions.

\subsection{Renormalization}
\label{sec:renormalization}

At fixed spacelike separation $\zt \neq 0$ in dimensional regularization ($d = 4 - 2\epsilon$), the quark bilocal operator renormalizes multiplicatively in \MSBAR{} with the same one-loop ultraviolet (\UV{}) pole $(\alphas/(2\pi)) C_F (3/2)/\epsilon$ in HVBM and NDR, corresponding to a momentum-space counterterm $-(\alphas/(2\pi)) C_F (3/2)\delta(1-x)/\epsilon$.
At fixed separation, the \UV{} divergences are local to the endpoints and the Wilson line~\cite{Ji:2017oey,Zhang:2018diq,Balitsky:2019krf}.
Any counterterm mixing quark and gluon bilocals would therefore have to alter the field content at a single endpoint, which fermion-number conservation forbids, and would require a dimensionful coefficient absent in \MSBAR{}~\cite{Monahan:2026skv}.
Quark and gluon operators thus do not mix under renormalization at fixed separation, and no \UV{} operator counterterms enter the off-diagonal gluon-in-quark or quark-in-gluon channels at one loop.

For the gluon operator, each field strength decomposes into two multiplicatively renormalizable sectors~\cite{Braun:2020ymy,Monahan:2026skv}: the $\perp\perp$ component (both indices transverse to $z^\mu$, including time) and the $\parallel\perp$ component (one index parallel and one transverse to $z^\mu$).
The renormalization operator $\hat{Z}$ multiplies the $\perp\perp$ and $\parallel\perp$ projections by the vacuum constants $Z_{\perp\perp}$ and $Z_{\parallel\perp}$, acting once on each field strength~\cite{Monahan:2026skv}.
Writing $Z = 1 + (\alphas/(4\pi\epsilon)) Z^{(1)}$, their one-loop values are $Z_{\perp\perp}^{(1)} = C_A - \beta_0/2$ and $Z_{\parallel\perp}^{(1)} = -\beta_0/2$, where $\beta_0 = 11C_A/3 - 4T_R n_f/3$ for $n_f$ massless quark flavors.
In HVBM, the Levi-Civita tensor is purely four-dimensional, so taking the dual of the renormalized field strength is identical in $d$ dimensions to applying $\hat{Z}$ to the bare dual field strength with $Z_{\perp\perp}$ and $Z_{\parallel\perp}$ interchanged.
A Larin-type continuation that contracts pairs of Levi-Civita tensors into $d$-dimensional metrics departs from this interchange at $\mathcal{O}(d-4)$, whereas in HVBM the polarized gluon mixing follows directly from the vacuum constants.

Applying $\hat{Z}$ to \cref{eq:pol-Manb} yields a $7\times 7$ mixing matrix relating the renormalized and bare tilde form factors in $d$ dimensions.
On the six non-evanescent form factors, it is the unpolarized mixing matrix of ref.~\cite{Monahan:2026skv} with $Z_{\perp\perp}$ and $Z_{\parallel\perp}$ interchanged on the dual index pair; writing $\Delta Z = Z_{\parallel\perp} - Z_{\perp\perp}$, the full matrix is
\begingroup\footnotesize %
\begin{equation}\label{eq:pol-Ztilde-general}
	\setlength{\arraycolsep}{2.5pt}
	\begin{pmatrix}
		\Delta\mathcal{\widetilde M}_{pp}^{g,\text{ren}}\\ \Delta\mathcal{\widetilde M}_{zz}^{g,\text{ren}}\\ \Delta\mathcal{\widetilde M}_{zp}^{g,\text{ren}}\\ \Delta\mathcal{\widetilde M}_{pz}^{g,\text{ren}}\\ \Delta\mathcal{\widetilde M}_{ppzz}^{g,\text{ren}}\\ \Delta\mathcal{\widetilde M}_{gg}^{g,\text{ren}}\\ \Delta\mathcal{\widetilde M}_{\text{ev}}^{g,\text{ren}}
	\end{pmatrix} =
	\begin{pmatrix}
		Z_{\parallel\perp}Z_{\perp\perp} & 0 & 0 & 0 & 0 & 0 & 0 \\
		-(\Delta Z)^2 & Z_{\parallel\perp}Z_{\perp\perp} & -Z_{\parallel\perp}\Delta Z & Z_{\perp\perp}\Delta Z & 0 & 0 & 0 \\
		Z_{\parallel\perp}\Delta Z & 0 & Z_{\parallel\perp}^2 & 0 & 0 & 0 & 0 \\
		-Z_{\perp\perp}\Delta Z & 0 & 0 & Z_{\perp\perp}^2 & 0 & 0 & 0 \\
		0 & 0 & 0 & 0 & Z_{\parallel\perp}Z_{\perp\perp} & 0 & 0 \\
		0 & 0 & 0 & 0 & 0 & Z_{\parallel\perp}Z_{\perp\perp} & 0 \\
		0 & 0 & 0 & 0 & 0 & 0 & Z_{\perp\perp}^2
	\end{pmatrix}
	\begin{pmatrix}
		\Delta\mathcal{\widetilde M}_{pp}^{g,\text{bare}}\\ \Delta\mathcal{\widetilde M}_{zz}^{g,\text{bare}}\\ \Delta\mathcal{\widetilde M}_{zp}^{g,\text{bare}}\\ \Delta\mathcal{\widetilde M}_{pz}^{g,\text{bare}}\\ \Delta\mathcal{\widetilde M}_{ppzz}^{g,\text{bare}}\\ \Delta\mathcal{\widetilde M}_{gg}^{g,\text{bare}}\\ \Delta\mathcal{\widetilde M}_{\text{ev}}^{g,\text{bare}}
	\end{pmatrix}\,.
\end{equation}
\endgroup
Expanding \cref{eq:pol-Ztilde-general} to one loop---where the tree matrix element populates $\Delta\mathcal{\widetilde M}_{pp}^{g}$ alone (\cref{sec:basis})---gives the \UV{} counterterms $\delta\Delta\mathcal{\widetilde M}_k^g$ added to the bare form factors as the first column of the one-loop mixing matrix:
\begin{equation}\label{eq:pol-counterterm}
	\begin{pmatrix}
		\delta\Delta\mathcal{\widetilde M}_{pp}^g\\ \delta\Delta\mathcal{\widetilde M}_{zz}^g\\ \delta\Delta\mathcal{\widetilde M}_{zp}^g\\ \delta\Delta\mathcal{\widetilde M}_{pz}^g\\ \delta\Delta\mathcal{\widetilde M}_{ppzz}^g\\ \delta\Delta\mathcal{\widetilde M}_{gg}^g\\ \delta\Delta\mathcal{\widetilde M}_{\text{ev}}^g
	\end{pmatrix} = \frac{\alphas}{4\pi\epsilon}
	\begin{pmatrix}
		C_A - \beta_0\\ 0\\ -C_A\\ C_A\\ 0\\ 0\\ 0
	\end{pmatrix} \Delta\mathcal{\widetilde M}_{pp}^{g,(0)}\,.
\end{equation}
Here the counterterms are written in units of $\alphas/(4\pi\epsilon)$ following ref.~\cite{Monahan:2026skv}.

The $7\times 7$ mixing matrix is diagonalizable in $d$ dimensions.
A linear combination $\sum_k c_k\,\Delta\mathcal{\widetilde M}_k^g$ renormalizes multiplicatively whenever $(c_k)$ is a left eigenvector, partitioning the operator space into three eigenvalue sectors:
\begin{equation}\label{eq:pol-eigenspaces}
	\begin{aligned}
	Z_{\perp\perp}^2 &:\quad \Delta\mathcal{\widetilde M}_{\text{ev}}^g\,, \quad \Delta\mathcal{\widetilde M}_{pp}^g + \Delta\mathcal{\widetilde M}_{pz}^g\,, \\
	Z_{\perp\perp}Z_{\parallel\perp} &:\quad \Delta\mathcal{\widetilde M}_{pp}^g\,, \quad \Delta\mathcal{\widetilde M}_{gg}^g\,, \quad \Delta\mathcal{\widetilde M}_{ppzz}^g\,, \quad \Delta\mathcal{\widetilde M}_{zz}^g + \Delta\mathcal{\widetilde M}_{zp}^g + \Delta\mathcal{\widetilde M}_{pz}^g\,, \\
	Z_{\parallel\perp}^2 &:\quad \Delta\mathcal{\widetilde M}_{pp}^g + \Delta\mathcal{\widetilde M}_{zp}^g\,.
	\end{aligned}
\end{equation}
The evanescent form factor $\Delta\mathcal{\widetilde M}_{\text{ev}}^g$ decouples from the other six and renormalizes alone with $Z_{\perp\perp}^2$.
All three published gluon operators discussed in \cref{sec:results} are multiplicative: BMR's $\widetilde{M}_{00} = 2i\,\Delta\mathcal{\widetilde M}_{pp}^g$ (at $\varepsilon^{0123} = +1$) lies in the $Z_{\perp\perp}Z_{\parallel\perp}$ sector, YJZ's tree-normalized $O_{g,h} = \Delta\mathcal{\widetilde M}_{pp}^g + \Delta\mathcal{\widetilde M}_{zp}^g$ lies in the $Z_{\parallel\perp}^2$ sector, and the second operator $m^{0\mu;3\mu}$ of ref.~\cite{Pang:2024sdl} (\cref{sec:results-cross}) lies in the $Z_{\perp\perp}^2$ sector.

\subsection{Matching}
\label{sec:matching}

Global analyses define their \MSBAR{} helicity \PDF{}s from the HVBM light-cone distributions through a finite renormalization $z_{qq}$ of the quark operator, applied to non-singlet and singlet distributions alike at one loop~\cite{Vogelsang:1995vh,Mertig:1995ny}.
At one loop, $z_{qq}(x) = -(\alphas/(2\pi))\,4C_F(1-x)$ on $0 < x < 1$, with no $\delta(1-x)$ or plus-prescription term.
Writing $\Delta f^\text{HVBM}$ for the HVBM light-cone distributions and leaving the global-fit \PDF{}s unmarked throughout, the two sets are related by
\begin{equation}\label{eq:pol-fit-conversion}
	\begin{gathered}
	\Delta f_{q/H}(x,\mu^2) = \Delta f^\text{HVBM}_{q/H}(x,\mu^2) + \int_x^1\frac{\mathrm{d}y}{y}\, z_{qq}\left(\frac{x}{y}\right)\Delta f^\text{HVBM}_{q/H}(y,\mu^2)\,, \\
	\Delta f_{g/H}(x,\mu^2) = \Delta f^\text{HVBM}_{g/H}(x,\mu^2)\,.
	\end{gathered}
\end{equation}
Expressing the same equal-time quark distribution in terms of either set converts the quark-in-quark matching kernel (\cref{eq:pol-matching} below) as $C^\text{fit}_{qq,\Gamma} = C^\text{HVBM}_{qq,\Gamma} - z_{qq}$ at one loop, while the gluon-in-gluon, gluon-in-quark, and quark-in-gluon channels require no finite conversion.
In \cref{sec:results-qq} we display $C^\text{HVBM}_{qq,\Gamma}$ alongside $z_{qq}$.

Paired with the global-fit \PDF{}s, the renormalized helicity quasi- and pseudo-distributions connect to the light-cone helicity \PDF{}s at leading power through factorization relations analogous to ref.~\cite{Monahan:2026skv} (with the polarized antiquark crossing sign $+\Delta f_{\bar{q}/H}$):
\begin{equation}\label{eq:pol-matching}
	\begin{aligned}
	\Delta\tilde{f}^\text{quasi}_{q/H}(x,P^z,\mu^2) ={} & \int_0^1\frac{\mathrm{d}y}{y}\bigg[ C^\text{fit}_{qq,\Gamma}\left(\frac{x}{y},\frac{\mu}{|x|P^z}\right)\Delta f_{q/H}(y,\mu^2) \\
	& + C^\text{fit}_{qq,\Gamma}\left(-\frac{x}{y},\frac{\mu}{|x|P^z}\right)\Delta f_{\bar{q}/H}(y,\mu^2) \\
	& + C_{qg}\left(\frac{x}{y},\frac{\mu}{|x|P^z}\right)\Delta f_{g/H}(y,\mu^2)\bigg]\,, \\
	x\Delta\tilde{f}^\text{quasi}_{g/H}(x,P^z,\mu^2) ={} & \int_0^1\frac{\mathrm{d}y}{y}\bigg[ C_{gg}\left(\frac{x}{y},\frac{\mu}{|x|P^z}\right)\, y\Delta f_{g/H}(y,\mu^2) \\
	& + \sum_q C_{gq}\left(\frac{x}{y},\frac{\mu}{|x|P^z}\right)\, y\big[\Delta f_{q/H}(y,\mu^2) + \Delta f_{\bar{q}/H}(y,\mu^2)\big]\bigg]\,, \\
	\Delta\tilde{f}^\text{pseudo}_{q/H}(x,z^2,\mu^2) ={} & \int_0^1\frac{\mathrm{d}y}{y}\bigg[ C^\text{fit}_{qq,\Gamma}\left(\frac{x}{y},z^2,\mu^2\right)\Delta f_{q/H}(y,\mu^2) \\
	& + C^\text{fit}_{qq,\Gamma}\left(-\frac{x}{y},z^2,\mu^2\right)\Delta f_{\bar{q}/H}(y,\mu^2) \\
	& + C_{qg}\left(\frac{x}{y},z^2,\mu^2\right)\Delta f_{g/H}(y,\mu^2)\bigg]\,, \\
	x\Delta\tilde{f}^\text{pseudo}_{g/H}(x,z^2,\mu^2) ={} & \int_0^1\frac{\mathrm{d}y}{y}\bigg[ C_{gg}\left(\frac{x}{y},z^2,\mu^2\right)\, y\Delta f_{g/H}(y,\mu^2) \\
	& + \sum_q C_{gq}\left(\frac{x}{y},z^2,\mu^2\right)\, y\big[\Delta f_{q/H}(y,\mu^2) + \Delta f_{\bar{q}/H}(y,\mu^2)\big]\bigg]\,.
	\end{aligned}
\end{equation}
In each kernel $C_{ij}$, the first subscript labels the parton probed by the operator and the second the target parton (so $C_{gq}$ is a gluon operator in a quark target).
For massless on-shell partons, where the coefficients $c_k$ of \cref{eq:pol-general-G} are kinematics-independent real numbers, any tree-normalized fixed-component gluon operator ($c_{pp} \neq 0$) has matching kernel $C_{gj} = \sum_k (c_k/c_{pp})\, C_{gj,k}$, built from the kernels of the component distributions in \cref{eq:pol-pseudo-tilde-expansion}.

We present all kernels in dimensional regularization with $d = 4 - 2\epsilon$, identifying $\epsilon_\UV = \epsilon_\IR \equiv \epsilon$.
The renormalization scale enters via $\LmuP = \log(e^{2\gamma_\text{E}}\zt^2 \mu^2 / 4)$ for pseudo-distributions and $\LmuQ = \log(\mu^2 / (4 (p^z)^2))$ for quasi-distributions~\cite{Monahan:2026skv}; when inserting a partonic quasi kernel $C_{ij}(\xi, \LmuQ)$ with $\xi = x/y$ into the hadronic convolution \eqref{eq:pol-matching}, the parton momentum is $p^z = y P^z$ (so $\LmuQ = \log(\mu^2/(4 y^2 (P^z)^2))$, while the accompanying $\log|\xi|$ dependence is displayed explicitly to match the $\mu/(|x|P^z)$ argument of \cref{eq:pol-matching}).
Singularities at finite $x$ are regulated by the single-subtraction plus prescription~\cite{Monahan:2026skv}
\begin{equation}\label{eq:pol-plusdef}
	\int_a^b \mathrm{d}x\, \left[g(x)\right]_{(+c)}^{[a,b]} f(x) = \int_a^b\mathrm{d}x\,g(x)\left(f(x) - f(c)\right)\,,
\end{equation}
while at $x = \pm\infty$, growing tails are regulated by analogous order-$m$ moment subtractions $[g(x)]_{(+\infty,m)}^{[a,\infty)}$ (with $m = 0$ written simply as $(+\infty)$), accompanied by boundary delta distributions $(\delta^\pm)^{(n)}(1/x)/x^2$ that pick out the $x^{-n}$ asymptotic coefficients of the test function; their explicit definitions are collected in \cref{app:fourier,tab:anc-heads}.
For uniformity across the quark and quasi-distribution displays (\cref{sec:results,app:components}), the $[\cdot]_{(+1)}^{[0,1]}$ representation is kept on $[0, 1]$ (and $[-1, 0]$) even where a term is regular at $x = \pm 1$, accompanied by the compensating $\delta(1\mp x)$ contact term so that the full distribution is unchanged.
We call $|x| \le 1$ and $|x| > 1$ the interior and exterior regions, respectively.

Expanding \cref{eq:pol-matching} perturbatively on massless external partons of species $j$, the tree-level kernels are
\begin{equation}\label{eq:pol-matching1loop}
	\begin{aligned}
	C^{(0)}_{qq}(\xi) ={} & \delta(1-\xi)\,, \\
	C^{(0)}_{gg}(\xi) ={} & \delta(1-\xi) - \delta(1+\xi)\,, \\
	C^{(0)}_{qg}(\xi) ={} & C^{(0)}_{gq}(\xi) = 0\,.
	\end{aligned}
\end{equation}
At one loop, the bare distributions obey relations generalizing ref.~\cite{Monahan:2026skv} to include the finite quark conversion $z_{qq}$:
\begin{align}
	\Delta\tilde{f}^{(1),\text{bare}}_{q/j} - \Delta f^{(1),\text{bare}}_{q/j} ={} & \big[ C^{(1)}_{qj} + Z^{(1)}_{\text{LC},qj} + \delta_{qj}\, z_{qq} - Z^{(1)}_{qj} \big] \otimes \Delta f^{(0),\text{bare}}_{j/j}\,, \label{eq:pol-matching1loop-q} \\
	x\Delta\tilde{f}^{(1),\text{bare}}_{g/j} - x\Delta f^{(1),\text{bare}}_{g/j} ={} & \big[ C^{(1)}_{gj} + Z^{(1)}_{\text{LC},gj} - Z^{(1)}_{gj} \big] \otimes y\Delta f^{(0),\text{bare}}_{j/j}\,. \label{eq:pol-matching1loop-g}
\end{align}
Here $Z^{(1)}_{ij}$ is the \UV{} operator counterterm kernel of \cref{sec:renormalization} added to the bare distribution: $-(\alphas/(2\pi))C_F(3/2)\delta(1-x)/\epsilon$ on the quark diagonal, the $k$-th entry of \cref{eq:pol-counterterm} for gluon component $k$ (or the $\sum_k (c_k/c_{pp})$ sum for a tree-normalized operator), and zero off the diagonal.
The light-cone counterterm subtracts the collinear pole minimally: $Z^{(1)}_{\text{LC},qj}(\xi) = -(\alphas/(2\pi))\,\Delta P_{qj}(\xi)/\epsilon$ on the quark row and $Z^{(1)}_{\text{LC},gj}(\xi) = -(\alphas/(2\pi))\,\xi\,\Delta P_{gj}(\xi)/\epsilon$ on the gluon row.
Here $\Delta P_{ij}$ denotes the complete four-dimensional polarized splitting function---including the plus prescription at $\xi = 1$ and $\delta(1-\xi)$ terms---with the counterterm $Z^{(1)}_{\text{LC},ij}(\xi)$ mirrored odd onto $-1 < \xi < 0$ for gluon operators (so $\Delta P_{gj}$ itself is even) and even for quark in gluon.
In \cref{eq:pol-matching1loop-q}, $C^{(1)}_{qq}$ denotes $C^\text{fit}_{qq,\Gamma}$, with $\delta_{qj}\,z_{qq}$ accounting for the conversion from $C^\text{HVBM}_{qq,\Gamma}$.
Before identifying $\epsilon_\UV$ and $\epsilon_\IR$, the collinear \IR{} pole of the bare light-cone \PDF{} matches the twist-2 pole of the equal-time distribution and cancels in the difference, soft divergences cancel between real and virtual diagrams in each distribution separately, and $Z^{(1)}_{ij}$ removes the \UV{} operator poles, leaving matching kernels free of poles at every finite $x$.
Our light-cone verification of the $d$-dimensional HVBM splitting functions on $0 < x < 1$ reproduces eq.~(19) of Vogelsang~\cite{Vogelsang:1995vh}:
\begin{equation}\label{eq:pol-DeltaP-d}
	\begin{aligned}
	\Delta P_{qq}(x,\epsilon) & = C_F\bigg[\frac{1+x^2}{1-x} + 3\epsilon(1-x)\bigg] + \mathcal{O}(\epsilon^2)\,, \\
	\Delta P_{qg}(x,\epsilon) & = T_R\big[2x - 1 - 2\epsilon(1-x)\big] + \mathcal{O}(\epsilon^2)\,, \\
	\Delta P_{gq}(x,\epsilon) & = C_F\big[2 - x + 2\epsilon(1-x)\big] + \mathcal{O}(\epsilon^2)\,, \\
	\Delta P_{gg}(x,\epsilon) & = 2C_A\bigg[\frac{1}{1-x} - 2x + 1 + 2\epsilon(1-x)\bigg] + \mathcal{O}(\epsilon^2)\,,
	\end{aligned}
	\qquad 0 < x < 1\,.
\end{equation}
Here $\Delta P_{qg}$ is given per quark flavor.
The $\epsilon \to 0$ limits of \cref{eq:pol-DeltaP-d} give the residues of $Z^{(1)}_{\text{LC},ij}$ on $0 < x < 1$, and in \cref{sec:results-gq,sec:results-qg} we compare the $\mathcal{O}(\epsilon)$ terms against the equal-time collinear pole coefficients.

For the quasi-distributions, one further ingredient enters the matching: the boundary distributions at $x = \pm\infty$.
In the quark-in-quark channel, these follow the boundary rule of ref.~\cite{Monahan:2026skv}: each bare coefficient of $\delta^\pm(1/x)/x^2$ equals $-1/2$ times the first moment of the corresponding bare pseudo-distribution with $\LmuP$ replaced by $\LmuQ$.
In the gluon-in-quark channel, boundary terms appear only for specific form-factor components (\cref{sec:results-gq}), and not for $\widetilde{M}_{00}$.
Inside the convolution~\eqref{eq:pol-matching}, both boundaries sample the light-cone \PDF{}s at $y \to 0$.
For brevity, we write $\Delta q(y) \equiv \Delta f_{q/H}(y)$, $\Delta\bar{q}(y) \equiv \Delta f_{\bar{q}/H}(y)$, and $\Delta g(y) \equiv \Delta f_{g/H}(y)$.
Crossing symmetry relates quark and antiquark helicity distributions as $\Delta q(-y) = +\Delta\bar{q}(y)$---opposite in sign to the unpolarized case---so the two boundaries combine into $\lim_{y\to 0} y[\Delta q(y) + \Delta\bar{q}(y)]$, where sea quarks add rather than canceling as in the unpolarized valence difference.
The boundary terms drop out of matching only if this limit vanishes.
In practice, we adopt the stronger integrability condition that the axial charge is finite for each flavor, which is also required in \cref{sec:results-gq} and is imposed in the global helicity fits of NNPDF~\cite{Ball:2013lla,Cruz-Martinez:2025ahf}, DSSV~\cite{DeFlorian:2019xxt}, and JAM~\cite{Zhou:2022wzm}.

\subsection{Setup and checks}
\label{sec:setup}

\begin{figure}[tbp]
	\centering
	\begin{subfigure}[b]{0.19\textwidth}
		\centering\includegraphics[width=\linewidth]{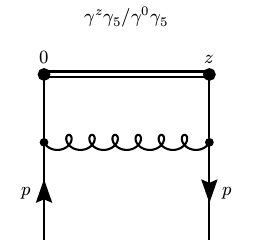}
		\caption{vertex}\label{fig:qq-vertex}
	\end{subfigure}
	\hfill
	\begin{subfigure}[b]{0.19\textwidth}
		\centering\includegraphics[width=\linewidth]{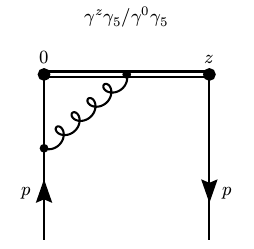}
		\caption{sail}\label{fig:qq-sail1}
	\end{subfigure}
	\hfill
	\begin{subfigure}[b]{0.19\textwidth}
		\centering\includegraphics[width=\linewidth]{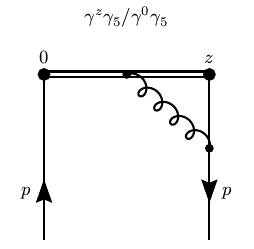}
		\caption{sail}\label{fig:qq-sail2}
	\end{subfigure}
	\hfill
	\begin{subfigure}[b]{0.19\textwidth}
		\centering\includegraphics[width=\linewidth]{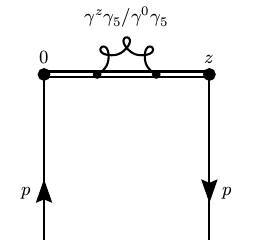}
		\caption{Wilson-line self-energy}\label{fig:qq-tadpole}
	\end{subfigure}
	\hfill
	\begin{subfigure}[b]{0.19\textwidth}
		\centering\includegraphics[width=\linewidth]{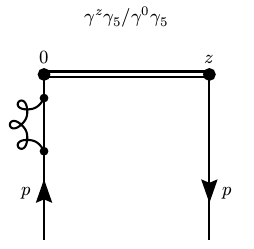}
		\caption{self-energy}\label{fig:qq-selfenergy}
	\end{subfigure}

	\medskip
	\begin{subfigure}[b]{0.19\textwidth}
		\centering\includegraphics[width=\linewidth]{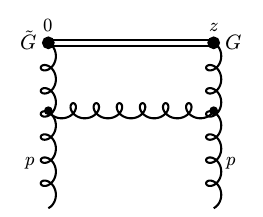}
		\caption{vertex}\label{fig:gg-vertex}
	\end{subfigure}
	\hfill
	\begin{subfigure}[b]{0.19\textwidth}
		\centering\includegraphics[width=\linewidth]{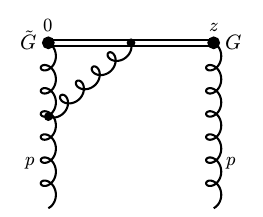}
		\caption{sail}\label{fig:gg-sail}
	\end{subfigure}
	\hfill
	\begin{subfigure}[b]{0.19\textwidth}
		\centering\includegraphics[width=\linewidth]{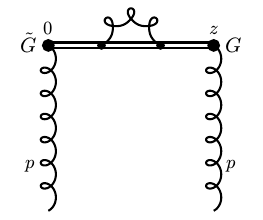}
		\caption{Wilson-line self-energy}\label{fig:gg-tadpole}
	\end{subfigure}
	\hfill
	\begin{subfigure}[b]{0.19\textwidth}
		\centering\includegraphics[width=\linewidth]{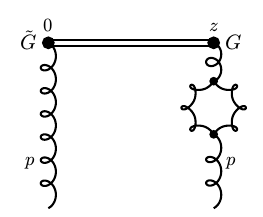}
		\caption{self-energy}\label{fig:gg-selfenergy}
	\end{subfigure}
	\hfill
	\begin{subfigure}[b]{0.19\textwidth}
		\centering\includegraphics[width=\linewidth]{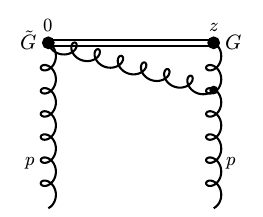}
		\caption{operator vertex}\label{fig:gg-opvertex}
	\end{subfigure}

	\medskip
	\begin{subfigure}[b]{0.2\textwidth}
		\centering\includegraphics[width=\linewidth]{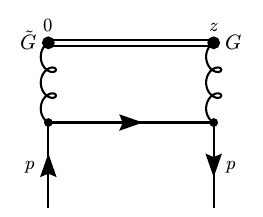}
		\caption{uncrossed}\label{fig:gq-direct}
	\end{subfigure}
	\hfill
	\begin{subfigure}[b]{0.2\textwidth}
		\centering\includegraphics[width=\linewidth]{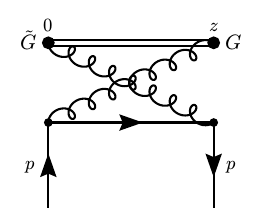}
		\caption{crossed}\label{fig:gq-crossed}
	\end{subfigure}
	\hfill
	\begin{subfigure}[b]{0.2\textwidth}
		\centering\includegraphics[width=\linewidth]{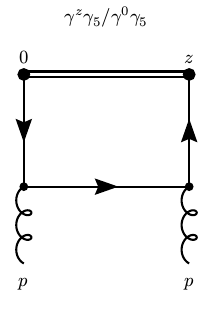}
		\caption{uncrossed}\label{fig:qg-direct}
	\end{subfigure}
	\hfill
	\begin{subfigure}[b]{0.2\textwidth}
		\centering\includegraphics[width=\linewidth]{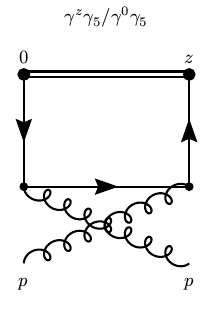}
		\caption{crossed}\label{fig:qg-crossed}
	\end{subfigure}
	\caption{One-loop diagram classes for the equal-time matrix elements in all four channels, ordered as in \cref{sec:results}: quark in quark (a--e), representative gluon-in-gluon classes (f--j; tadpole, ghost, and quark-loop self-energies omitted), gluon in quark (k, l), and quark in gluon (m, n).
	External lines carry momentum $p$, and the double line represents the gauge link $W(z,0)$ between $0$ and $z$.
	Labels at the operator insertions name the operator: $\gamma^z\gamma_5$ or $\gamma^0\gamma_5$ for the quark bilocal, and $G$ at $z$ with $\widetilde G$ at $0$ for $G_{\mu\nu}(z)\,W\,\widetilde G_{\rho\sigma}(0)$.}
	\label{fig:diagrams}
\end{figure}

We evaluate all four channels in the HVBM scheme in a general covariant $R_\xi$ gauge, using the setup of ref.~\cite{Monahan:2026skv} together with the polarized operator vertices of \cref{app:hvbm-feynman}.
The gauge parameter $\xi_G$ cancels in the sum of diagrams in quark in quark, gluon in quark, and gluon in gluon (\cref{fig:diagrams}), while the quark-in-gluon diagrams carry no internal gluon propagator.
For gluon in gluon, we generate all 68 one-loop diagrams with \qgraf{}~\cite{Nogueira:1991ex}, project them onto the seven structures of \cref{eq:pol-Manb}, and reduce the integrals with \texttt{Kira}~\cite{Maierhofer:2017gsa,Klappert:2020nbg} to the three master integrals defined in \cref{app:components-gg} (ref.~\cite{Monahan:2026skv}).

For the external gluon states in the gluon-in-gluon and quark-in-gluon channels, we construct the helicity projector from explicit polarization vectors $e_h^\mu(p)$ ($h = \pm 1$ along $p^\mu$) in the gauge $r\cdot e_h(p) = 0$ for a general gauge vector $r^\mu$:
\begin{equation}\label{eq:pol-projector}
	\frac{1}{2}\sum_{h=\pm1} h\, e_h^\mu(p)\, e_h^{\nu*}(p) = -\frac{i}{2}\,\frac{\varepsilon^{\mu\nu p r}}{p\cdot r}\,.
\end{equation}
We derive the overall sign directly from the explicit helicity vectors at $\varepsilon^{0123} = +1$ and evaluate the loop diagrams at $r^\mu = z^\mu$.
Any $r^\mu$ in the $p^\mu$--$z^\mu$ plane not collinear with $p^\mu$ leaves \cref{eq:pol-projector} unchanged, while a transverse component adds a pure-gauge piece proportional to $p^\mu$ that cancels in the sum of diagrams by the Ward identity, leaving the one-loop matrix elements independent of $r^\mu$.

Three internal checks test the remaining stages of the calculation.
In gluon in gluon, the one-loop form factors satisfy all-orders exchange, hermiticity, and parity--time symmetry relations, checking both tensor projection and integral reduction (\cref{sec:results-gg}).
On the light-cone side, the $d$-dimensional splitting functions of \cref{eq:pol-DeltaP-d} reproduce Vogelsang~\cite{Vogelsang:1995vh} through $\mathcal{O}(\epsilon)$ and match the equal-time collinear pole residues across all four channels.
In quark in gluon, the vanishing of the $x$-space first moment to all orders in $\epsilon$ matches the $\mathcal{O}(\nu^2)$ small-$\nu$ behavior of the Ioffe-time correlator, testing the Fourier transforms (\cref{sec:results-qg}).

Finally, we cross-check the $\gamma_5/\varepsilon$ continuation in two channels.
In quark in quark, a parallel NDR calculation reproduces $C^\text{fit}_{qq,\Gamma} = C^\text{HVBM}_{qq,\Gamma} - z_{qq}$ identically for the pseudo kernel and at every finite $x$ for the quasi kernel (differing only in boundary terms at $x = \pm\infty$, \cref{sec:results-qq}).
In gluon in quark, a Larin-type continuation~\cite{Larin:1993tq}---contracting pairs of Levi-Civita tensors from both the quark projector and the gluon operator into $d$-dimensional metrics---reproduces the HVBM pseudo kernels for all six non-evanescent form factors (\cref{sec:results-gq}).
No analogous check is applied in the remaining two channels.
In gluon in gluon, the Larin-type rule deviates from the HVBM interchange of $Z_{\perp\perp}$ and $Z_{\parallel\perp}$ at $\mathcal{O}(d-4)$ (\cref{sec:renormalization}), allowing a finite renormalization to separate the schemes; in quark in gluon, NDR is ruled out by the closed quark loop and no Larin-type calculation was performed.
\section{Results}
\label{sec:results}

We present the one-loop matching kernels channel by channel in the HVBM scheme (\cref{sec:scheme}), with parallel scheme cross-checks noted where they apply; we refer to the six non-$pp$ gluon form factors ($zz, zp, pz, ppzz, gg, \text{ev}$) as the auxiliary components.
Across all four channels, the bare one-loop distributions contain no $1/\epsilon^2$ poles, and the bare pseudo-distributions are confined to $|x| \le 1$ identically in $\epsilon$, except for the auxiliary gluon-in-quark components carrying a $1/\nu$ pole (\cref{sec:results-gq}).
The bare tilde form factors, bare pseudo- and quasi-distributions, and auxiliary gluon component kernels are collected in \cref{app:components}; the ancillary file (\cref{app:ancillary}) supplies all expressions in this paper together with the renormalized quark distributions and the NDR check.

\subsection{Quark in quark}
\label{sec:results-qq}

For the quark-in-quark channel we evaluate both $\gamma^0\gamma_5$ and $\gamma^z\gamma_5$ in HVBM and, in parallel, with an anticommuting $\gamma_5$ (NDR) as a known-answer check (\cref{sec:scheme}).
Five diagram classes contribute (\cref{fig:qq-vertex,fig:qq-sail1,fig:qq-sail2,fig:qq-tadpole,fig:qq-selfenergy}): the vertex, two sails, the Wilson-line self-energy, and the quark self-energy.
In $R_\xi$ gauge, the sails, Wilson-line self-energy, and quark self-energy coincide in HVBM and NDR, and both prescriptions produce identical \UV{} and collinear poles; the entire difference between them is a finite contribution from the vertex diagram (\cref{fig:qq-vertex}).
Throughout this subsection, the displayed matching kernels carry the explicit label $C^\text{HVBM}_{qq,\Gamma}$, while the bare distributions appear in \cref{app:components-qq} and the NDR expressions are provided in the ancillary file.

Inserting the master integrals into \cref{eq:pol-quarkFF} yields the bare one-loop form factors $\Delta\mathcal{M}_{pp}^{q,\text{bare}}$ and $\Delta\mathcal{M}_z^{q,\text{bare}}$ of \cref{eq:pol-qq-itd-pp-hvbm,eq:pol-qq-itd-z-hvbm}.
As in the unpolarized channel~\cite{Monahan:2026skv}, the linear-propagator master integrals enter only in an $i\eta$-independent combination, so the matrix elements do not depend on the $\pm i\eta$ eikonal prescription.
The kinematic singularities at $\nu = 0$ also cancel in $d$ dimensions, leaving the correlator regular at $\nu = 0$ with a Taylor expansion in $\nu$.
The leading short-distance term at $\nu = 0$ isolates the forward matrix element of the local axial current $\overline{\Psi}\gamma^\alpha\gamma_5\Psi$ ($\alpha = 0, z$) times a perturbative coefficient carrying the $\zt^2$ dependence.

The bare pseudo-distributions follow from Fourier transforming with respect to Ioffe time.
In units of $\alphas/(2\pi)$, their $1/\epsilon$ poles consist of the \UV{} pole $C_F (3/2)\delta(1-x)/\epsilon$, removed by multiplicative operator renormalization (\cref{sec:renormalization}), and the collinear pole $-\Delta P_{qq}(x)/\epsilon$ with four-dimensional residue, removed by matching (\cref{sec:matching}).
Subtracting both poles gives the HVBM pseudo matching kernels:
\begin{align}
\label{eq:pol-qq-pseudo-kernel-g0g5-hvbm}
C^\text{HVBM}_{qq,\gamma^0\gamma_5}(x,z^2,\mu^2) = {} & \frac{\alphas}{2\pi}\,C_F\,\Bigg\{ \Big[ \frac{(1 + x^{2})\,\LmuP}{x - 1} + \frac{3 - 4x + 3x^{2}}{x - 1} + \frac{4\,\log(1 - x)}{x - 1} \Big]^{[0,1]}_{(+1)} \nonumber \\
& + \Big( \frac{1}{2} + \frac{3\,\LmuP}{2} \Big)\delta(1-x) \Bigg\} \,.
\end{align}%
\begin{align}
\label{eq:pol-qq-pseudo-kernel-gzg5-hvbm}
C^\text{HVBM}_{qq,\gamma^z\gamma_5}(x,z^2,\mu^2) = {} & \frac{\alphas}{2\pi}\,C_F\,\Bigg\{ \Big[ \frac{1 + x^{2}}{x - 1} + \frac{(1 + x^{2})\,\LmuP}{x - 1} + \frac{4\,\log(1 - x)}{x - 1} \Big]^{[0,1]}_{(+1)} \nonumber \\
& + \Big( \frac{3}{2} + \frac{3\,\LmuP}{2} \Big)\delta(1-x) \Bigg\} \,.
\end{align}

For the quasi-distributions, transforming with respect to $\zt$ at fixed $p^z$ and subtracting the \UV{} and collinear poles yields the HVBM matching kernels:
\begin{align}
\label{eq:pol-qq-quasi-kernel-g0g5-hvbm}
C^\text{HVBM}_{qq,\gamma^0\gamma_5}\left(x,\frac{\mu}{|x|p^z}\right) = {} & \frac{\alphas}{2\pi}\,C_F\,\Bigg\{ \frac{1}{\epsilon}\bigg[ -\frac{3}{4}\,\frac{\delta^+(1/x)}{x^2} - \frac{3}{4}\,\frac{\delta^-(1/x)}{x^2} \bigg] \nonumber \\
& + \Big[ \frac{3 + 2x}{2x} + \frac{(1 + x^{2})\,\log(x - 1)}{x - 1} - \frac{(1 + x^{2})\,\log(x)}{x - 1} \Big]^{[1,\infty)}_{(+1)} \nonumber \\
& + \Big[ -\frac{3}{2x} \Big]^{[1,\infty)}_{(+\infty)} + \Big[ \frac{(1 + x^{2})\,\LmuQ}{x - 1} + \frac{4 - 7x + 5x^{2}}{x - 1} \nonumber \\
& \qquad - \frac{(1 + x^{2})\,\log(1 - x)}{x - 1} - \frac{(1 + x^{2})\,\log(x)}{x - 1} \Big]^{[0,1]}_{(+1)} \nonumber \\
& + \Big[ -1 - \frac{(1 + x^{2})\,\log(1 - x)}{x - 1} + \frac{(1 + x^{2})\,\log(-x)}{x - 1} \Big]^{[-1,0]}_{(+(-1))} \nonumber \\
& + \Big[ -\frac{3 + 2x}{2x} - \frac{(1 + x^{2})\,\log(1 - x)}{x - 1} \nonumber \\
& \qquad + \frac{(1 + x^{2})\,\log(-x)}{x - 1} \Big]^{(-\infty,-1]}_{(+(-1))} + \Big[ \frac{3}{2x} \Big]^{(-\infty,-1]}_{(+(-\infty))} \nonumber \\
& + \Big( \frac{7}{4} + \frac{3\,\LmuQ}{2} - \frac{\pi^{2}}{3} \Big)\delta(1-x) + \Big( -\frac{5}{4} + \frac{\pi^{2}}{3} \Big)\delta(1+x) \nonumber \\
& + \Big( -\frac{1}{4} - \frac{3\,\LmuQ}{4} \Big)\frac{\delta^+(1/x)}{x^2} + \Big( -\frac{1}{4} - \frac{3\,\LmuQ}{4} \Big)\frac{\delta^-(1/x)}{x^2} \Bigg\} \,.
\end{align}%
\begin{align}
\label{eq:pol-qq-quasi-kernel-gzg5-hvbm}
C^\text{HVBM}_{qq,\gamma^z\gamma_5}\left(x,\frac{\mu}{|x|p^z}\right) = {} & \frac{\alphas}{2\pi}\,C_F\,\Bigg\{ \frac{1}{\epsilon}\bigg[ -\frac{3}{4}\,\frac{\delta^+(1/x)}{x^2} - \frac{3}{4}\,\frac{\delta^-(1/x)}{x^2} \bigg] \nonumber \\
& + \Big[ \frac{3 + 2x}{2x} + \frac{(1 + x^{2})\,\log(x - 1)}{x - 1} - \frac{(1 + x^{2})\,\log(x)}{x - 1} \Big]^{[1,\infty)}_{(+1)} \nonumber \\
& + \Big[ -\frac{3}{2x} \Big]^{[1,\infty)}_{(+\infty)} + \Big[ \frac{(1 + x^{2})\,\LmuQ}{x - 1} + \frac{2 - 3x + 3x^{2}}{x - 1} \nonumber \\
& \qquad - \frac{(1 + x^{2})\,\log(1 - x)}{x - 1} - \frac{(1 + x^{2})\,\log(x)}{x - 1} \Big]^{[0,1]}_{(+1)} \nonumber \\
& + \Big[ -1 - \frac{(1 + x^{2})\,\log(1 - x)}{x - 1} + \frac{(1 + x^{2})\,\log(-x)}{x - 1} \Big]^{[-1,0]}_{(+(-1))} \nonumber \\
& + \Big[ -\frac{3 + 2x}{2x} - \frac{(1 + x^{2})\,\log(1 - x)}{x - 1} \nonumber \\
& \qquad + \frac{(1 + x^{2})\,\log(-x)}{x - 1} \Big]^{(-\infty,-1]}_{(+(-1))} + \Big[ \frac{3}{2x} \Big]^{(-\infty,-1]}_{(+(-\infty))} \nonumber \\
& + \Big( \frac{11}{4} + \frac{3\,\LmuQ}{2} - \frac{\pi^{2}}{3} \Big)\delta(1-x) + \Big( -\frac{5}{4} + \frac{\pi^{2}}{3} \Big)\delta(1+x) \nonumber \\
& + \Big( -\frac{3}{4} - \frac{3\,\LmuQ}{4} \Big)\frac{\delta^+(1/x)}{x^2} + \Big( -\frac{3}{4} - \frac{3\,\LmuQ}{4} \Big)\frac{\delta^-(1/x)}{x^2} \Bigg\} \,.
\end{align}
Unlike the pseudo kernels, these quasi kernels extend over the entire real line and carry boundary distributions $\delta^\pm(1/x)/x^2$ at $x = \pm\infty$, whose $1/\epsilon$ poles and finite weights are fixed by the boundary rule of ref.~\cite{Monahan:2026skv} (\cref{sec:matching}).
As in ref.~\cite{Monahan:2026skv}, we retain the complete boundary terms in $C^\text{HVBM}_{qq,\gamma^0\gamma_5}$ and $C^\text{HVBM}_{qq,\gamma^z\gamma_5}$.
Renormalization and matching cancel the interior \UV{} and collinear poles while leaving the boundary poles intact; the boundary terms drop out of the matching convolution under the finite-axial-charge assumption on $\Delta q + \Delta\bar{q}$ in \cref{sec:matching}.

The parallel NDR computation tests both the HVBM vertex diagram and the finite renormalization $z_{qq}$ onto the global-fit \MSBAR{} helicity \PDF{}s:
\begin{align}
\label{eq:pol-qq-zqq-hvbm}
z_{qq}(x) = {} & \frac{\alphas}{2\pi}\,C_F\,4\,(x - 1)\,\theta(0<x<1) \,.
\end{align}
For both $\gamma^0\gamma_5$ and $\gamma^z\gamma_5$, the difference $C^\text{NDR}_{qq,\Gamma} - C^\text{HVBM}_{qq,\Gamma}$ is pole-free and equals $-z_{qq}(x)$ at every finite $x$, for pseudo and quasi kernels alike.
Consequently, the converted kernel $C^\text{fit}_{qq,\Gamma} = C^\text{HVBM}_{qq,\Gamma} - z_{qq}$ reproduces $C^\text{NDR}_{qq,\Gamma}$ identically for the pseudo-distributions and at every finite $x$ for the quasi-distributions; the quasi kernels differ only at $x = \pm\infty$ through boundary terms governed by the boundary rule, which drop out of the convolution (\cref{sec:matching}).

Ref.~\cite{Yao:2022vtp} prints only the region densities, omitting endpoint contact terms at $x = \pm 1$ and boundary terms at $x = \pm\infty$.
On those densities, YJZ's forward quark-in-quark quasi kernel $F_{qq,h}$ agrees pointwise in all four regions ($x > 1$, $0 < x < 1$, $-1 < x < 0$, and $x < -1$) with our converted kernel $C^\text{fit}_{qq,\gamma^z\gamma_5}$ rather than with $C^\text{HVBM}_{qq,\gamma^z\gamma_5}$.
Combined with the HVBM agreement in the other three channels below, this shows that YJZ's kernels are already expressed in the global-fit \MSBAR{} convention (modulo the gluon-in-quark offset identified in \cref{sec:results-gq}).

The difference between the $\gamma^z\gamma_5$ and $\gamma^0\gamma_5$ kernels provides a direct conversion between the two lattice operators:
\begin{align}
\label{eq:pol-qq-pseudo-shift}
C_{qq,\gamma^z\gamma_5}(x,z^2,\mu^2) - C_{qq,\gamma^0\gamma_5}(x,z^2,\mu^2) = {} & \frac{\alphas}{2\pi}\,C_F\,2\,(1 - x)\,\theta(0<x<1) \,.
\end{align}%
\begin{align}
\label{eq:pol-qq-quasi-shift}
C_{qq,\gamma^z\gamma_5}\left(x,\frac{\mu}{|x|p^z}\right) - C_{qq,\gamma^0\gamma_5}\left(x,\frac{\mu}{|x|p^z}\right) = {} & \frac{\alphas}{2\pi}\,C_F\,\Bigg\{ 2\,(1 - x)\,\theta(0<x<1) \nonumber \\
& - \frac{1}{2}\,\frac{\delta^+(1/x)}{x^2} - \frac{1}{2}\,\frac{\delta^-(1/x)}{x^2} \Bigg\} \,.
\end{align}
This shift is finite, free of scale logarithms, and identical in HVBM and NDR because $z_{qq}$ cancels in the difference.
Its density is supported on $0 < x < 1$ alone, and the boundary terms fixed by the boundary rule ensure that the quasi shift integrates to zero over the real line.\footnote{On $0 < x < 1$, this shift coincides with the unpolarized kernel shift $\Delta C_{\gamma^z}$ of ref.~\cite{Izubuchi:2018srq}; they omit the boundary terms at $x = \pm\infty$, which drop out of the matching under the assumption on the input \PDF{}s in \cref{sec:matching}.}

\subsection{Gluon in gluon}
\label{sec:results-gg}

Evaluating the 68 one-loop gluon-in-gluon diagrams (\cref{sec:setup}) gives tilde form factors that are all odd under $\nu \to -\nu$.
Exchange symmetry, hermiticity, and parity--time invariance enforce $\Delta\mathcal{\widetilde M}_{ppzz}^g = 0$ and $2\Delta\mathcal{\widetilde M}_{gg}^g = \Delta\mathcal{\widetilde M}_{zz}^g + \Delta\mathcal{\widetilde M}_{zp}^g + \Delta\mathcal{\widetilde M}_{pz}^g$ to all orders, and our one-loop results satisfy both relations identically.
Independently of these discrete symmetries, $\Delta\mathcal{\widetilde M}_{zz}^g$ also vanishes at one loop---identically in $d$ dimensions, for every value of $\xi_G$, and within each Wilson-line emission class separately---whereas the unpolarized $\mathcal{\widetilde M}_{zz}$ is non-zero.\footnote{In the doubly $p$-contracted component, $\Delta\mathcal{\widetilde M}_{zz}^g$ isolates the antisymmetric transfer of a transverse operator index to the external gluon polarization, whereas $\mathcal{\widetilde M}_{zz}$ is the contribution without index transfer.}
The evanescent form factor $\Delta\mathcal{\widetilde M}_{\text{ev}}^{g}$ (\cref{eq:pol-gg-itd-ev-hvbm}) is non-zero in $d$ dimensions, though it drops out of every fixed-component operator (\cref{sec:basis}).

The pseudo matching kernel of the leading-twist component $\Delta\mathcal{M}_{pp}^g$ is
\begin{align}
\label{eq:pol-gg-pseudo-kernel-pp-hvbm}
C_{gg,pp}(x,z^2,\mu^2) = {} & \frac{\alphas}{2\pi}\,C_A\,\Bigg\{ \Big( 3 - x + 2x^{2} + 2\,(1 - x + 2x^{2})\,\LmuP \Big)\theta(0<x<1) \nonumber \\
& + \Big[ \frac{3}{x - 1} + \frac{2\,\LmuP}{x - 1} + \frac{4\,\log(1 - x)}{x - 1} \Big]^{[0,1]}_{(+1)} \nonumber \\
& + \Big( -3 - x - 2x^{2} - 2\,(1 + x + 2x^{2})\,\LmuP \Big)\theta(-1<x<0) \nonumber \\
& + \Big[ \frac{3}{1 + x} + \frac{2\,\LmuP}{1 + x} + \frac{4\,\log(1 + x)}{1 + x} \Big]^{[-1,0]}_{(+(-1))} + \Big( -\frac{3}{2} - \frac{\LmuP}{2} \Big)\delta(1-x) \nonumber \\
& + \Big( \frac{3}{2} + \frac{\LmuP}{2} \Big)\delta(1+x) \Bigg\} \,.
\end{align}
The bare pseudo-distributions are odd in $x$; $\Delta\mathcal{M}_{zz}^g$ and $\Delta\mathcal{M}_{ppzz}^g$ vanish at one loop and are stored as explicit zeros in the ancillary file.
Only $\Delta\mathcal{M}_{pp}^g$ carries a collinear pole, $-x\Delta P_{gg}(x)/\epsilon$ (with $\Delta P_{gg}$ the four-dimensional splitting function~\cite{Vogelsang:1995vh}), in addition to the \UV{} contact pole of the $Z_{\perp\perp}Z_{\parallel\perp}$ sector.
Under the $7\times 7$ mixing of \cref{eq:pol-Ztilde-general} (one-loop counterterms in \cref{eq:pol-counterterm}), the off-diagonal counterterms cancel the \UV{} contact poles of $\Delta\mathcal{M}_{zp}^g$ and $\Delta\mathcal{M}_{pz}^g$, while $\Delta\mathcal{M}_{gg}^g$ and $\Delta\mathcal{M}_{\text{ev}}^g$ are finite without counterterms.
Together with these \UV{} counterterms, minimal subtraction of the collinear pole renders every component kernel $C_{gg,k}$ finite, and any tree-normalized fixed-component operator has pseudo kernel $\sum_k (c_k/c_{pp})\, C_{gg,k}$ (\cref{sec:matching}).

The corresponding quasi matching kernel for $\Delta\mathcal{M}_{pp}^g$ is
\begin{align}
\label{eq:pol-gg-quasi-kernel-pp-hvbm}
C_{gg,pp}\left(x,\frac{\mu}{|x|p^z}\right) = {} & \frac{\alphas}{2\pi}\,C_A\,\Bigg\{ \Big[ \frac{1}{(x - 1)\,(1 + x)} + \frac{2x\,(2 - 3x + 2x^{2})\,\log(x - 1)}{x - 1} \nonumber \\
& \qquad - \frac{4x^{2}\,(2x^{2} - 1)\,\log(x)}{(x - 1)\,(1 + x)} \nonumber \\
& \qquad + \frac{2x\,(2 + 3x + 2x^{2})\,\log(1 + x)}{1 + x} \Big]^{[1,\infty)}_{(+1)} \nonumber \\
& + \Big[ \frac{2x\,(2 - 3x + 2x^{2})\,\LmuQ}{x - 1} + \frac{x\,(15 - 11x - 13x^{2} + 14x^{3})}{(x - 1)\,(1 + x)} \nonumber \\
& \qquad - \frac{2x\,(2 - 3x + 2x^{2})\,\log(1 - x)}{x - 1} - \frac{4x^{2}\,(2x^{2} - 1)\,\log(x)}{(x - 1)\,(1 + x)} \nonumber \\
& \qquad + \frac{2x\,(2 + 3x + 2x^{2})\,\log(1 + x)}{1 + x} \Big]^{[0,1]}_{(+1)} \nonumber \\
& + \Big[ -\frac{2x\,(2 + 3x + 2x^{2})\,\LmuQ}{1 + x} - \frac{x\,(14x^{3} + 13x^{2} - 11x - 15)}{(x - 1)\,(1 + x)} \nonumber \\
& \qquad - \frac{2x\,(2 - 3x + 2x^{2})\,\log(1 - x)}{x - 1} + \frac{4x^{2}\,(2x^{2} - 1)\,\log(-x)}{(x - 1)\,(1 + x)} \nonumber \\
& \qquad + \frac{2x\,(2 + 3x + 2x^{2})\,\log(1 + x)}{1 + x} \Big]^{[-1,0]}_{(+(-1))} + \Big[ -\frac{1}{(x - 1)\,(1 + x)} \nonumber \\
& \qquad - \frac{2x\,(2 + 3x + 2x^{2})\,\log(-x - 1)}{1 + x} \nonumber \\
& \qquad - \frac{2x\,(2 - 3x + 2x^{2})\,\log(1 - x)}{x - 1} \nonumber \\
& \qquad + \frac{4x^{2}\,(2x^{2} - 1)\,\log(-x)}{(x - 1)\,(1 + x)} \Big]^{(-\infty,-1]}_{(+(-1))} \nonumber \\
& + \Big( \frac{50}{9} + \frac{11\,\LmuQ}{6} - \frac{2\,\pi^{2}}{3} \Big)\delta(1-x) \nonumber \\
& + \Big( -\frac{50}{9} - \frac{11\,\LmuQ}{6} + \frac{2\,\pi^{2}}{3} \Big)\delta(1+x) \Bigg\} \,.
\end{align}
Unlike the unpolarized gluon quasi-distributions, these helicity distributions carry no boundary terms $\delta^\pm(1/x)/x^2$ at $x = \pm\infty$: every non-vanishing tilde form factor is odd in $\nu$ and regular at $\nu = 0$, so the equal-time correlator vanishes at $\nu = 0$ and generates no $1/|x|$ tail or boundary delta at $x = \pm\infty$.
Subtracting the interior \UV{} and collinear poles therefore leaves every $C_{gg,k}$ pole-free on the entire real line.

For BMR's recommended operator $\widetilde{M}_{00} \equiv \widetilde{M}_{0i;0i} + \widetilde{M}_{ij;ij}$, which isolates $2i\,\Delta\mathcal{\widetilde M}_{pp}^g$ (\cref{sec:basis}), the $0 \le x \le 1$ branch of our HVBM pseudo matching kernel $C_{gg,pp}$ (at $x = u$) reproduces eq.~(4.3) of ref.~\cite{Balitsky:2021cwr} identically as a distribution on $0 \le u \le 1$.\footnote{Eq.~(4.3) of ref.~\cite{Balitsky:2021cwr} is presented for gluodynamics ($n_f=0$); in \QCD{} the $n_f$ gluon self-energy cancels between the \UV{} and \IR{} poles, leaving $C_{gg,pp}$ $n_f$-independent and in exact agreement.}
This agreement holds in the gauge-invariant sum of diagrams (individual diagram classes being gauge dependent), with every index not contracted into $\varepsilon$ kept in $d$ dimensions.
No discrepancy analogous to the unpolarized gluon channel arises here.
In the unpolarized case, summing a loop-generated index between the two field strengths over two rather than $d-2$ directions in the vertex (``box'') diagram (\cref{fig:gg-vertex}) produced the finite remainder of ref.~\cite{Monahan:2026skv}.
In BMR's polarized box diagram, however, the corresponding loop-index contractions vanish identically at $\widetilde{M}_{00}$ by $\varepsilon$ antisymmetry (though they survive for other components such as $\widetilde{M}_{0i;3i}$ and $\widetilde{M}_{3i;0i}$), so their count does not enter.
We analyze BMR's ratio-normalized matching relation separately in \cref{sec:results-ratio}.

YJZ's gluon operator $O_{g,h} = i\varepsilon_\perp^{\mu\nu} F_{z\mu}(z)W(z,0)F_{\nu z}(0)$~\cite{Yao:2022vtp}, read at fixed four-dimensional components, equals $\Delta\mathcal{\widetilde M}_{pp}^g + \Delta\mathcal{\widetilde M}_{zp}^g$ after tree normalization, exact in $d$ dimensions and free of $\Delta\mathcal{\widetilde M}_{\text{ev}}^g$.
Our HVBM quasi kernel $C_{gg,pp} + C_{gg,zp}$ reproduces their forward kernel $F_{gg,h}(x,1) - F_{gg,h}(x,-1)$ identically in all four regions of $x$ on the printed densities, which are all that ref.~\cite{Yao:2022vtp} displays (omitting the endpoint contact terms at $x = \pm 1$).

\subsection{Gluon in quark}
\label{sec:results-gq}

Two diagrams contribute to the gluon-in-quark matrix element (\cref{fig:gq-direct,fig:gq-crossed}), evaluated in $R_\xi$ gauge with the $(d-4)$-dimensional loop-momentum components retained and the external quark projected onto its physical helicity density; the gauge parameter $\xi_G$ cancels in their sum.
Projecting onto \cref{eq:pol-Manb} and factoring out $(1/2) g_s^2 C_F I_z(1,0,0,0)$ yields the six non-vanishing tilde form factors in \cref{app:components-gq}, all odd in $\nu$, while $\Delta\mathcal{\widetilde M}_{ppzz}^g$ vanishes identically.

The pseudo matching kernel of the leading-twist component $\Delta\mathcal{M}_{pp}^g$ is
\begin{align}
\label{eq:pol-gq-pseudo-kernel-pp-hvbm}
C_{gq,pp}(x,z^2,\mu^2) = {} & \frac{\alphas}{2\pi}\,C_F\,\Bigg\{ \Big( (x - 2)\,x\,\LmuP + 2\,(x - 1)\,x \Big)\theta(0<x<1) \nonumber \\
& + \Big( -x\,(2 + x)\,\LmuP - 2x\,(1 + x) \Big)\theta(-1<x<0) \Bigg\} \,.
\end{align}
The bare pseudo-distributions are odd in $x$ identically in $\epsilon$, and only $\Delta\mathcal{M}_{pp}^g$ carries a $1/\epsilon$ pole: the collinear singularity $-x\Delta P_{gq}(x)/\epsilon$ on $0 < x < 1$ (mirrored odd onto $-1 < x < 0$), with $\Delta P_{gq}$ the four-dimensional splitting function.
The $\mathcal{O}(\epsilon)$ part of its coefficient reproduces the $d$-dimensional HVBM splitting function of \cref{eq:pol-DeltaP-d}~\cite{Vogelsang:1995vh}, generating the non-logarithmic finite term of $C_{gq,pp}$.
Since the auxiliary components carry no poles, minimal subtraction of this collinear pole makes every component kernel $C_{gq,k}$ finite.
Only $C_{gq,pp}$ is confined to $[-1, 1]$, however; the five non-vanishing auxiliary kernels have non-vanishing support outside $[-1, 1]$.

This exterior support originates from a $K/\nu$ term in the Ioffe-time integrand $\Delta\mathcal{\widetilde M}_k^g/(P^z)^2$ of \cref{eq:pol-pseudo-tilde-expansion}.
Its Fourier transform shifts the pseudo-distribution by a constant $\pm K_{\infty,k}$ for $x \gtrless \pm 1$ (in units of $\alphas C_F/(2\pi)$), free of both $1/\epsilon$ poles and scale logarithms:
\begin{equation}\label{eq:pol-Kinf}
	K_{\infty,pp} = K_{\infty,ppzz} = 0\,, \quad K_{\infty,zz} = K_{\infty,gg} = 2\,, \quad K_{\infty,zp} = 3\,, \quad K_{\infty,pz} = K_{\infty,\text{ev}} = -1\,,
\end{equation}
giving $K_\infty = 0$ for $\widetilde{M}_{00}$ and $K_\infty = 3$ for the tree-normalized operator $O_{g,h} = \Delta\mathcal{\widetilde M}_{pp}^g + \Delta\mathcal{\widetilde M}_{zp}^g$.
The $\nu$-parity of the diagrams explains why this pole survives here whereas it canceled in the unpolarized case: in the helicity correlator, the crossed diagram is the odd mirror of the uncrossed diagram in $\nu$, so their $1/\nu$ coefficients add to twice the uncrossed value, whereas in the unpolarized correlator the mirror is even and the two diagrams cancel~\cite{Monahan:2026skv}.
For massless partons, the untilded form factors are regular at $\nu = 0$ by locality, so the $1/\nu$ pole enters solely through the inverse powers of $\nu$ generated when the tilde prefactors of \cref{eq:pol-tildeformfactors} are divided by $(P^z)^2$; this excludes it from the two components carrying two powers of $p$ ($pp$ and $ppzz$).
Under the Larin-type continuation of \cref{sec:setup}, all six non-evanescent pseudo matching kernels---and hence their $K_\infty$ values---agree identically with HVBM, while $\Delta\mathcal{M}_{\text{ev}}^g$ exists only in HVBM.
Any fixed-component gluon operator with $\sum_k c_k K_{\infty,k} \ne 0$ therefore acquires this constant exterior, whereas operators built from $pp$ and $ppzz$ alone (such as $\widetilde{M}_{00}$) or combinations in which $K_{\infty,k}$ cancels stay confined to $[-1, 1]$ at one loop (\cref{sec:support}).

In coordinate space, the corresponding piece of $\Delta\mathcal{\widetilde M}_k^g$ scales as $p^z(\zt^2\mu^2)^\epsilon/\zt$.
We identify it as the forward matrix element of the local axial current $\overline{\Psi}\gamma^\mu\gamma_5\Psi$, the only $C$-even dimension-three quark operator with one Lorentz index (the vector current being $C$-odd).
In a hadron target, this contribution adds a $1/\nu$ pole to the tree-normalized Ioffe-time integrand $-(2/c_{pp})\sum_k c_k \Delta\mathcal{\widetilde M}_k^g/(P^z)^2$ of \cref{eq:pol-pseudo-tilde-expansion}, whose Fourier transform (left-hand side below) shifts $x\Delta\tilde{f}_{g/H}(x)$ by a constant of opposite sign on the two half-lines (right-hand side):
\begin{align}
\label{eq:pol-gq-hadron-K}
\int_{-\infty}^{\infty}\frac{\mathrm{d}\nu}{2\pi}\,e^{ix\nu}\,\frac{\alphas}{2\pi}\,C_F\,\frac{-2i K_\infty}{\nu}\,\sum_q M_q(0) = {} & \frac{\alphas}{2\pi}\,C_F\,K_\infty\,\Delta\Sigma\,\operatorname{sign}(x) \,.
\end{align}
Here $K_\infty = \sum_k (c_k/c_{pp})K_{\infty,k}$ is the tree-normalized exterior coefficient of the operator, $M_q(0) = \int_0^1 \mathrm{d}y\,[\Delta q(y) + \Delta\bar{q}(y)]$ is the axial charge of quark flavor $q$, and $\Delta\Sigma = \sum_q M_q(0)$ is the singlet axial charge.
No $\nu$-independent normalization---including the ratio with the zero-momentum unpolarized matrix element $M_{00}(\zt,P^z=0)$ (\cref{sec:results-ratio})---can remove a term that diverges as $1/\nu$ at $\nu = 0$.
Both this $x$-independent shift and the dropping out of the quasi boundary terms below rely on the finite-axial-charge assumption of \cref{sec:matching}.

The quasi matching kernel for $\Delta\mathcal{M}_{pp}^g$ is
\begin{align}
\label{eq:pol-gq-quasi-kernel-pp-hvbm}
C_{gq,pp}\left(x,\frac{\mu}{|x|p^z}\right) = {} & \frac{\alphas}{2\pi}\,C_F\,\Bigg\{ \Big[ -3 + (x - 2)\,x\,\log(x - 1) - 2x^{2}\,\log(x) \nonumber \\
& \qquad + x\,(2 + x)\,\log(1 + x) \Big]^{[1,\infty)}_{(+1)} + \Big[ -8x + 5x^{2} + (x - 2)\,x\,\LmuQ \nonumber \\
& \qquad - (x - 2)\,x\,\log(1 - x) - 2x^{2}\,\log(x) \nonumber \\
& \qquad + x\,(2 + x)\,\log(1 + x) \Big]^{[0,1]}_{(+1)} + \Big[ -8x - 5x^{2} - x\,(2 + x)\,\LmuQ \nonumber \\
& \qquad - (x - 2)\,x\,\log(1 - x) + 2x^{2}\,\log(-x) \nonumber \\
& \qquad + x\,(2 + x)\,\log(1 + x) \Big]^{[-1,0]}_{(+(-1))} + \Big[ 3 - x\,(2 + x)\,\log(-x - 1) \nonumber \\
& \qquad - (x - 2)\,x\,\log(1 - x) + 2x^{2}\,\log(-x) \Big]^{(-\infty,-1]}_{(+(-1))} \nonumber \\
& + \Big( -\frac{10}{9} - \frac{2\,\LmuQ}{3} \Big)\delta(1-x) + \Big( \frac{10}{9} + \frac{2\,\LmuQ}{3} \Big)\delta(1+x) \Bigg\} \,.
\end{align}
For every component with $K_\infty \ne 0$, the $K/\nu$ pole produces a $\operatorname{sign}(x)$ piece in the quasi-distribution approaching $\pm K_\infty$ as $x \to \pm\infty$.
At $x = +\infty$, the auxiliary quasi kernels (\cref{app:components-gq}) also acquire a finite value delta of weight $-K_\infty$ and a derivative delta carrying a $1/\epsilon$ pole of weight $-K_\infty/2$.
At $x = -\infty$, the value delta enters with the opposite sign ($+K_\infty$), while the derivative delta enters with the same sign ($-K_\infty/2$), since $(\delta^-)'(1/x)/x^2$ is itself odd under $x \to -x$ (\cref{app:fourier}).
No one-loop \UV{} operator counterterm exists in this channel (\cref{sec:renormalization}) to cancel that derivative-delta pole; instead, inside the matching convolution it multiplies $-\lim_{y\to 0} y[\Delta q(y) + \Delta\bar{q}(y)]$ and vanishes under the small-$y$ assumption of \cref{sec:matching}.
The leading-twist component $\Delta\mathcal{M}_{pp}^g$, and thus $\widetilde{M}_{00}$, has $K_\infty = 0$ and carries no boundary terms at $x = \pm\infty$.

For BMR's operator $\widetilde{M}_{00}$, the renormalized pseudo kernel multiplying the quark-singlet helicity Ioffe-time distribution in BMR's matching relation (normalized to the gluon-in-gluon tree) is the $0 < x < 1$ branch of $C_{gq,pp}$ in \cref{eq:pol-gq-pseudo-kernel-pp-hvbm} at $x = u$.
In units of $\alphas C_F/(2\pi)$, its $\LmuP$ coefficient is $-u\Delta P_{gq}(u)/C_F$, while its non-logarithmic term comes from $-u/C_F$ times the $\mathcal{O}(\epsilon)$ part of $\Delta P_{gq}$ on the collinear pole and would disappear if the loop transverse space were two-dimensional.
This kernel reproduces the $gq$ term of eq.~(4.11) of ref.~\cite{Balitsky:2021cwr} identically on $0 \le u \le 1$.\footnote{Their intermediate eq.~(4.9) carries the opposite overall sign, which we take to be a misprint.}
As a further check under the Larin-type continuation~\cite{Larin:1993tq} of \cref{sec:setup}, the pseudo kernel for $\widetilde{M}_{00}$ matches the HVBM result whether the operator's transverse index sums run over $d-2$ or two dimensions.

For YJZ's operator $O_{g,h} = \Delta\mathcal{\widetilde M}_{pp}^g + \Delta\mathcal{\widetilde M}_{zp}^g$, our coefficient $K_\infty = 3$ (in units of $\alphas C_F/(2\pi)$) reproduces the local axial-charge term $(6i a_s C_F (\mathbf{z}_{12}^2)^\epsilon/\mathbf{z}_{12}) g_A$ (with $a_s = \alphas/(4\pi)$, spatial separation $\mathbf{z}_{12} = \zt$, and quark axial charge $g_A$) printed by Ji, Pang, Yao, and Zhang~\cite{Ji:2025cbb}.
Our tensor decomposition extends their result across all seven form factors, establishing its value per component, its vanishing for $\widetilde{M}_{00}$, the accompanying quasi boundary distributions, and the small-$y$ condition required for those boundaries to drop out of matching.
We return to the $x^{-1}$ moment of its quasi kernel and to Pang, Yao, and Zhang~\cite{Pang:2024sdl} in \cref{sec:results-cross}.

Comparing our quasi kernel $C_{gq,pp} + C_{gq,zp}$ for $O_{g,h}$ against the printed forward kernel $(1/2)[F_{gq,h}(x,1) + F_{gq,h}(x,-1)]$ of YJZ~\cite{Yao:2022vtp} on the region densities, the $\LmuQ$ coefficients agree in all four regions ($x > 1$, $0 < x < 1$, $-1 < x < 0$, and $x < -1$), whereas our scale-independent part exceeds theirs by $+(\alphas C_F/2\pi)\, 3\operatorname{sign}(x)$ everywhere.
This offset is precisely $K_\infty(O_{g,h}) = 3$, carried entirely by $\Delta\mathcal{\widetilde M}_{zp}^g$.
Its origin lies in the coordinate-space $1/z_{12}$ term: Fourier transforming YJZ's own coordinate-space kernel $C_{gq}$ at fixed $p^z$ reproduces our quasi kernel in all four regions, while dropping only its $1/z_{12}$ term reproduces their printed $F_{gq,h}$.
Ref.~\cite{Yao:2022vtp} remarks that Fourier transforming $1/z_{12}$ involves an ambiguity resolved by matching Mellin moments for $j \ge 1$; a moment condition restricted to $j \ge 1$ would leave the $j = 0$ axial-current term undetermined.

\subsection{Quark in gluon}
\label{sec:results-qg}

In the quark-in-gluon channel, $\gamma_5$ sits inside the closed quark loop of the uncrossed and crossed topologies (\cref{fig:qg-direct,fig:qg-crossed}), which carry no internal gluon propagator and are evaluated in HVBM with the $(d-4)$-dimensional loop-momentum components retained, the external gluon helicity projector of \cref{eq:pol-projector}, and color average $1/(N_c^2 - 1)$.
The $\gamma^z\gamma_5$ and $\gamma^0\gamma_5$ matrix elements coincide identically, giving the bare one-loop matrix element $\Delta\mathcal{Q}^{(1)}_{qg} \equiv \mathcal{Q}_{\gamma^\alpha\gamma_5,\text{ET}}^{(1),\text{bare}}$ in \cref{eq:pol-qg-itd-hvbm} for $\alpha = 0, z$ (where $p^0 = p^z = -\pz/\zt$, before dividing by the quark tree $\eta_{pp}p^\alpha = 2p^\alpha$), with $I_z(1,0,0,0)$ kept explicit.
Summing the Fourier transforms of the uncrossed and crossed diagrams yields distributions that are even in $x$---a parity derived from the diagrams rather than imposed, opposite to the odd unpolarized quark-in-gluon distribution.

The pseudo matching kernel is
\begin{align}
\label{eq:pol-qg-pseudo-kernel-hvbm}
C_{qg}(x,z^2,\mu^2) = {} & \frac{\alphas}{2\pi}\,T_R\,\Bigg\{ \Big[ -(2x - 1)\,\LmuP \Big]^{[0,1]}_{(+1)} + \Big[ (1 + 2x)\,\LmuP \Big]^{[-1,0]}_{(+(-1))} \Bigg\} \,.
\end{align}
The uncrossed diagram alone develops a constant exterior outside $[-1, 1]$, which the crossed diagram cancels---the mirror image of the gluon-in-quark channel, where the two diagrams add (\cref{sec:results-gq}).
On $|x| < 1$, the collinear pole per quark flavor is $-\Delta P_{qg}(|x|)/\epsilon$ with four-dimensional residue, and unlike the gluon-in-quark channel its equal-time coefficient has no $\mathcal{O}(\epsilon)$ part.
With no one-loop \UV{} operator counterterm in this channel (\cref{sec:renormalization}), minimal subtraction of the collinear pole leaves a pure-logarithm pseudo matching kernel $C_{qg}$.

The quasi matching kernel is
\begin{align}
\label{eq:pol-qg-quasi-kernel-hvbm}
C_{qg}\left(x,\frac{\mu}{|x|p^z}\right) = {} & \frac{\alphas}{2\pi}\,T_R\,\Bigg\{ \Big[ -(2x - 1)\,\log(x - 1) + 4x\,\log(x) \nonumber \\
& \qquad - (1 + 2x)\,\log(1 + x) \Big]^{[1,\infty)}_{(+1)} + \Big[ -(2x - 1)\,\LmuQ - 4\,(x - 1) \nonumber \\
& \qquad + (2x - 1)\,\log(1 - x) + 4x\,\log(x) - (1 + 2x)\,\log(1 + x) \Big]^{[0,1]}_{(+1)} \nonumber \\
& + \Big[ 4\,(1 + x) + (1 + 2x)\,\LmuQ + (2x - 1)\,\log(1 - x) - 4x\,\log(-x) \nonumber \\
& \qquad - (1 + 2x)\,\log(1 + x) \Big]^{[-1,0]}_{(+(-1))} + \Big[ (1 + 2x)\,\log(-x - 1) \nonumber \\
& \qquad + (2x - 1)\,\log(1 - x) - 4x\,\log(-x) \Big]^{(-\infty,-1]}_{(+(-1))} \Bigg\} \,.
\end{align}
At $x = \pm\infty$, the quasi-distribution carries neither value nor derivative boundary deltas at any order in $\epsilon$.
Matching in the quark-in-gluon channel therefore requires no small-$y$ boundary-term condition on the input \PDF{}s (\cref{sec:matching}).

Our quasi matching kernel $C_{qg}$ per flavor reproduces the forward kernel $F_{qg,h}(x,1) - F_{qg,h}(x,-1)$ of YJZ~\cite{Yao:2022vtp} identically across all regions of $x$.
Our kernel has neither endpoint contact terms at $x = \pm 1$ nor boundary terms at $x = \pm\infty$, so the agreement with their printed region densities is complete.
Although the quark-in-gluon distributions are even in $x$, their first moment vanishes identically in $\epsilon$ for both the bare distributions and the matching kernels (pseudo and quasi alike), so the quark-in-gluon Ioffe-time distribution starts at $\mathcal{O}(\nu^2)$.

\subsection{First moments and operator summary}
\label{sec:results-cross}

In the gluon channels, dividing \cref{eq:pol-matching} by $x$ and integrating over $x$ relates the integrated equal-time distribution $\Delta\widetilde{G}$ to the total gluon helicity $\Delta G = \int_0^1 \mathrm{d}x\,\Delta g(x)$ via the $x^{-1}$ moments of the matching kernels for $x\Delta\tilde{f}$.
For $O_{g,h}$ in HVBM, the gluon-in-gluon quasi $x^{-1}$ moment per side ($x > 0$) vanishes identically.
In the gluon-in-quark channel, the bare quasi $x^{-1}$ moment per side also vanishes, as the $\zt\to 0$ \UV{} pole and the collinear \IR{} pole cancel at $\epsilon_\UV = \epsilon_\IR$.
The matching kernel's $x^{-1}$ moment per side therefore reduces to the pure pole $+3/(2\epsilon)$ in units of $\alphas C_F/(2\pi)$---activated by the $x^{-1}$ weight acting on the derivative boundary delta of \cref{eq:pol-gq-quasi-bare-zp-hvbm}---with vanishing finite part and $\LmuQ$ coefficient.
This pole is the \UV{} divergence of the $\zt$-integral at $\zt \to 0$ generated by the $1/\zt$ axial-current term (\cref{sec:results-gq}); it is absent at fixed $\zt \neq 0$, and its residue is $\int_0^1 \mathrm{d}x\,\Delta P_{gq}(x)/C_F = 3/2$.
Once this \UV{} divergence of the $\zt$-integrated operator is subtracted minimally in \MSBAR{}, including its mixing with the singlet axial charge $\Delta\Sigma$, the one-loop $\Delta\widetilde{G}$ equals $\Delta G$ with no $P^z$ dependence in either gluon channel, consistent with Pang, Yao, and Zhang (PYZ)~\cite{Pang:2024sdl} under this renormalization.
The remaining $x^{-1}$ kernel moments, including the pseudo-distribution moments, are stored in the ancillary file (\cref{app:ancillary}).

PYZ also examine a second operator, $m^{0\mu;3\mu} = G^{0\mu}(z)W(z,0)\widetilde{G}^{3}{}_{\mu}(0)$, and conclude that it likewise requires no matching~\cite{Pang:2024sdl}.
After tree normalization, however, $m^{0\mu;3\mu}$ reduces to $\Delta\mathcal{\widetilde M}_{pp}^g + \Delta\mathcal{\widetilde M}_{pz}^g$, replacing the $\Delta\mathcal{\widetilde M}_{zp}^g$ component of $O_{g,h}$ with $\Delta\mathcal{\widetilde M}_{pz}^g$.
In HVBM, subtracting its $\zt \to 0$ \UV{} pole minimally in \MSBAR{} and matching onto the \MSBAR{} $\Delta G$ leaves a non-vanishing quasi $x^{-1}$ moment per side ($x > 0$): $-5 - 2\LmuQ$ in units of $\alphas C_F/(2\pi)$ in the gluon-in-quark channel and $-3 - \LmuQ$ in units of $\alphas C_A/(2\pi)$ in the gluon-in-gluon channel.
In the gluon-in-quark channel, the $\zt \to 0$ pole of $m^{0\mu;3\mu}$ carries residue $-1/2$ per side rather than the $3/2$ needed to cancel the scale logarithm from the mixing of $\Delta G$ with $\Delta\Sigma$, so that logarithm survives.
At one loop under this renormalization, $\Delta\widetilde{G} = \Delta G$ therefore holds for $O_{g,h}$ but fails for $m^{0\mu;3\mu}$, which requires a $P^z$-dependent matching.

\Cref{tab:operator-summary} summarizes how the choice of fixed-component operator governs \UV{} renormalization, the gluon-in-quark exterior coefficient $K_\infty$, and the quasi-distribution boundary terms at $x = \pm\infty$ across all four channels in the HVBM scheme.
Among the three published gluon operators in \cref{tab:operator-summary}, only $\widetilde{M}_{00}$ is both multiplicatively renormalizable and free of $K_\infty$ and quasi boundary terms, so matching in both gluon channels requires no small-$y$ condition on the input \PDF{}s (\cref{sec:matching}).
For a general gluon combination (\cref{eq:pol-general-G}), \UV{} renormalization mixes the form factors via \cref{eq:pol-Ztilde-general}.
While the gluon-in-gluon quasi kernel never has boundary terms, $K_\infty = 0$ alone does not remove the gluon-in-quark boundary deltas unless the underlying $K/\nu$ terms cancel identically in $\epsilon$, because their $\mathcal{O}(\epsilon)$ pieces multiply the $1/\epsilon$ derivative-delta pole.

\begin{table}[tbp]
	\centering
	\footnotesize
	\renewcommand{\arraystretch}{1.25}
	\setlength{\tabcolsep}{3.2pt}
	\begin{tabular}{@{}lllll@{}}
		\hline
		operator & tree-normalized form & \UV{} sector & $K_\infty$ ($g/q$) & quasi boundaries ($x = \pm\infty$) \\
		\hline
		$\widetilde{M}_{00}$ (BMR) & $\Delta\mathcal{\widetilde M}_{pp}^g$ & $Z_{\perp\perp}Z_{\parallel\perp}$ & $0$ & none ($g/g$, $g/q$) \\
		$O_{g,h}$ (YJZ) & $\Delta\mathcal{\widetilde M}_{pp}^g + \Delta\mathcal{\widetilde M}_{zp}^g$ & $Z_{\parallel\perp}^2$ & $3$ & $g/q$ only (small-$y$ cond.) \\
		$m^{0\mu;3\mu}$ (PYZ) & $\Delta\mathcal{\widetilde M}_{pp}^g + \Delta\mathcal{\widetilde M}_{pz}^g$ & $Z_{\perp\perp}^2$ & $-1$ & $g/q$ only (small-$y$ cond.) \\
		general gluon & $\sum_k (c_k/c_{pp})\,\Delta\mathcal{\widetilde M}_k^g$ & mixes (\cref{eq:pol-Ztilde-general}) & $\sum_k (c_k/c_{pp})\,K_{\infty,k}$ & $g/q$ unless $K/\nu$ cancels \\
		$\gamma^0\gamma_5$, $\gamma^z\gamma_5$ & $\Delta\mathcal{M}_{pp}^q$,\; $\Delta\mathcal{M}_{pp}^q + \tfrac{\zt}{2P^z}\Delta\mathcal{M}_z^q$ & multiplicative & --- & $q/q$ only ($q/g$ none) \\
		\hline
	\end{tabular}
	\caption{One-loop operator properties across all four channels in the HVBM scheme: form-factor composition (\cref{sec:basis}), \UV{} renormalization sector (\cref{sec:renormalization}), gluon-in-quark exterior coefficient $K_\infty$ (\cref{eq:pol-Kinf}), and presence of quasi-distribution boundary deltas at $x = \pm\infty$ requiring the small-$y$ condition of \cref{sec:matching}.}
	\label{tab:operator-summary}
\end{table}
\section{Support of pseudo-distributions}
\label{sec:support}

Whether an $x$-space pseudo-distribution vanishes outside $[-1, 1]$ hinges on the distinction between the Lorentz-invariant amplitudes (form factors) of a correlator and the equal-time matrix element built from them.
In the spectral analysis of refs.~\cite{Radyushkin:2016hsy,Radyushkin:2017cyf,Radyushkin:2019mye}, support on $[-1, 1]$ is established diagram by diagram for a scalar correlator in the Schwinger $\alpha$-representation, where the propagator denominators fix the allowed range of $x$.
In our reading of ref.~\cite{Radyushkin:2019mye}, numerator momenta in a correlator with spin act as derivatives with respect to $z$ on the same representation; they generate the tensor decomposition while preserving $[-1, 1]$ support for each invariant amplitude.
A lattice extraction, however, works with a fixed-component matrix element divided by a kinematic factor.
Expressed in the covariant decomposition of the correlator---either the massless partonic form in \cref{eq:pol-quarkFF,eq:pol-Manb-dual} or its massive-hadron generalization with spin-vector structures---this normalized matrix element is a sum of invariant amplitudes weighted by $\nu$-dependent kinematic coefficients.
This spectral analysis does not extend to these $\nu$-dependent combinations.

Two types of kinematic singularity in $\nu$ generate support outside $[-1, 1]$ under the Fourier transforms of \cref{eq:pol-fqpseudo,eq:pol-fgpseudogen}, evaluated as principal-value integrals at $\nu = 0$~\cite{Monahan:2026skv}.
First, a $1/\nu$ pole multiplying an amplitude $A(\nu,z^2)$ whose own transform lies within $[-1, 1]$ produces a constant exterior of opposite sign on the two half-lines,
\begin{equation}
	\int_{-\infty}^{\infty}\frac{\mathrm{d}\nu}{2\pi}\, e^{ix\nu}\, \frac{A(\nu,z^2)}{\nu} = \frac{i}{2}\,\mathrm{sgn}(x)\, A(0,z^2)\,, \qquad |x| > 1\,,
	\label{eq:support-pole}
\end{equation}
where $A(0,z^2)$ is the first moment of the Fourier transform of $A(\nu,z^2)$.
The transformed matrix element therefore remains confined to $[-1, 1]$ if and only if that moment vanishes.
Second, a kinematic factor with poles at purely imaginary Ioffe time $\nu = \pm ia$ ($a > 0$), such as the energy normalization $1/(P^0)^2$ at fixed $\zt$, yields an exponential tail across the entire real line,
\begin{equation}
	\int_{-\infty}^{\infty}\frac{\mathrm{d}\nu}{2\pi}\, e^{ix\nu}\, \frac{\nu}{\nu^2 + a^2} = \frac{i}{2}\,\mathrm{sgn}(x)\, e^{-a|x|}\,.
	\label{eq:support-tail}
\end{equation}
This transform is non-zero for all $|x| > 1$ and reduces as $a \to 0$ to the constant exterior of \cref{eq:support-pole} with $A(0,z^2) = 1$.
The exterior of a pseudo-distribution is thus controlled by the poles of its kinematic coefficients in the $\nu$ plane and by the values of the invariant amplitudes at those poles.

For a massless partonic target, only kinematic poles at $\nu = 0$ can occur, and among the four polarized channels at one loop in the HVBM scheme only the gluon-in-quark pseudo-distribution extends outside $[-1, 1]$ (\cref{sec:results-qq,sec:results-gg,sec:results-gq,sec:results-qg}).
As shown in \cref{sec:results-gq}, the difference from the unpolarized gluon-in-quark channel stems from charge conjugation: the $C$-odd local vector current cancels between uncrossed and crossed diagrams in the unpolarized correlator, whereas the $C$-even local axial current survives in the polarized correlator with residue proportional to the quark axial charge.

For a hadron of mass $M_H$, both types of kinematic singularity already appear in the covariant decomposition.
The relativistic energy $P^0 = M_H\sqrt{1 + \nu^2/(M_H\zt)^2}$ at fixed $\zt$, trace subtractions of local operators, and the longitudinal hadron spin vector $S^\mu = (P^z, 0, 0, P^0)/M_H$ all introduce $\nu$-dependent coefficients in front of invariant amplitudes that are generically non-zero at $\nu = 0$.
In the gluon operator $\widetilde{M}_{00}/(P^0 P^z)$ analyzed by BMR~\cite{Balitsky:2021cwr} and HadStruc~\cite{HadStruc:2022yaw}, the $P^0$ factor from $S^z$ cancels the denominator $P^0$, leaving a $1/\nu$ pole proportional to $M_H^2\zt^2$ times an amplitude at $\nu = 0$ that HadStruc treats as a contamination.
By \cref{eq:support-pole}, this pole transforms into a constant outside $[-1, 1]$.
Dividing $O_{g,h}$ by $(P^0)^2$ removes the pole at $\nu = 0$, but the factor $1/(P^0)^2$ introduces poles at $\nu = \pm iM_H\zt$.
By \cref{eq:support-tail}, these imaginary poles produce an exponential tail proportional to $e^{-M_H\zt|x|}$, which reduces to the massless constant exterior as $M_H \to 0$ when evaluated on the one-loop $g/q$ amplitude.

The same contrast appears in the massive-hadron quark correlator $\mathcal{Q}_{\gamma^\alpha\gamma_5,\text{ET}}$~\cite{HadStruc:2022nay}, where the leading-twist matrix element scales with $2M_H S^\alpha$ (so $P^0$ and $P^z$ swap relative to the massless formula \eqref{eq:pol-fqpseudo}).
Normalizing $\gamma^0\gamma_5$ by $2P^z$ cancels $S^0 = P^z/M_H$ and produces a $1/\nu$ term proportional to $M_H^2\zt^2$ times an amplitude at $\nu = 0$, whereas normalizing $\gamma^z\gamma_5$ by $2P^0$ cancels $S^z = P^0/M_H$, leaves kinematic coefficients polynomial in $\nu$, and preserves support on $[-1, 1]$.
These target-mass contributions scale with $M_H\zt$ rather than $M_H/P^z$, since the pseudo-distribution Fourier transform integrates over $\nu$ at fixed $\zt$; they are suppressed as $M_H^2/(P^z)^2$ only when $\nu = P^z\zt$ is held fixed.

These exterior terms originate in the equal-time component and its kinematic normalization, so they do not alter the light-cone helicity \PDF{}s or matching performed in Ioffe time; they enter only when an analysis assumes that the $x$-space pseudo-distribution vanishes for $|x| > 1$.
Support on $[-1, 1]$ is therefore a property of the chosen component and normalization factor rather than of pseudo-distributions as a class, and the same kinematic mechanism acts on unpolarized components such as $\gamma^z/(2P^z)$.
\section{Ratio-normalized matching and lattice determinations}
\label{sec:results-ratio}

At leading twist, the polarized matrix element $\widetilde{M}_{00}$ is odd in $\nu$ and scales linearly with $P^z$ at small momentum, so its leading-twist part vanishes at $P^z = 0$ and cannot normalize itself.
The linear divergence from the Wilson-line self-energy, however, multiplies $\widetilde{M}_{00}(\zt,P^z)$ and the zero-momentum unpolarized correlator $M_{00}(\zt,P^z=0)$ by the same factor.
To cancel this linear divergence, BMR~\cite{Balitsky:2021cwr} normalize $\widetilde{M}_{00}$ by $M_{00}(\zt,P^z=0)$, the unpolarized matrix element of ref.~\cite{Monahan:2026skv} with the same Lorentz indices and no dual.
Following the JAM+HadStruc analysis~\cite{Karpie:2023nyg} (without an overall factor of $i$), BMR's reduced Ioffe-time distribution is
\begin{equation}\label{eq:pol-reduced-itd}
	\widetilde{\mathfrak{M}}(\nu,z^2) = \frac{\widetilde{M}_{00}(\zt,P^z)\big/\big[P^0 P^z Z_L\big]}{M_{00}(\zt,P^z=0)/M_H^2}\,.
\end{equation}
Here $M_H$ is the hadron mass, $P^0$ is the hadron energy, and $Z_L$ is BMR's lattice factor~\cite{Balitsky:2021cwr}, introduced ``to cancel the UV logarithmic vertex'' anomalous dimension of $\widetilde{M}_{00}$.
In the HVBM scheme, $\widetilde{M}_{00}$ renormalizes with $Z_{\perp\perp}Z_{\parallel\perp}$ (\cref{sec:renormalization}) whereas the unpolarized $M_{00}$ renormalizes with $Z_{\perp\perp}^2$~\cite{Monahan:2026skv}, so the ratio alone still requires $Z_L$ to cancel all \UV{} divergences.
At tree level and leading power (for $\varepsilon^{0123} = +1$), $\widetilde{\mathfrak{M}}(\nu,z^2)\langle x_g\rangle$ equals BMR's twist-2 helicity Ioffe-time distribution $\mathcal{I}_p(\nu) = \int_0^1 \mathrm{d}x\, x\sin(x\nu)\,\Delta g(x)$, where $\langle x_g\rangle$ is the gluon momentum fraction.

All four lattice determinations~\cite{HadStruc:2022yaw,Khan:2022vot,Karpie:2023nyg,Chowdhury:2024ymm} print BMR's one-loop matching relation, eq.~(4.11) of ref.~\cite{Balitsky:2021cwr}, with $\langle x_g\rangle$ on the left-hand side.
Written in our notation, that relation reads
\begin{equation}\label{eq:pol-bmr-matching}
	\begin{aligned}
	& \widetilde{\mathfrak{M}}(\nu,z^2)\,\langle x_g\rangle = \mathcal{I}_p(\nu) + \frac{\alphas C_F}{2\pi}\,\frac{4}{3}\, r\,\LmuP\,\mathcal{I}_p(\nu) \\
	& \qquad - \frac{\alphas N_c}{2\pi}\int_0^1 \mathrm{d}u\, \mathcal{I}_p(u\nu)\Big\{\LmuP\Big[\widetilde{\mathcal{B}}_{gg}(u) - \frac{1}{2}\,\delta(1-u)\Big] + \widetilde{\mathcal{D}}_{gg}(u) - \frac{1}{2}\,\delta(1-u)\Big\} \\
	& \qquad - \frac{\alphas C_F}{2\pi}\int_0^1 \mathrm{d}u\, \Delta\mathcal{I}_S(u\nu)\Big[\LmuP\,\widetilde{\mathcal{B}}_{gq}(u) + \widetilde{\mathcal{D}}_{gq}(u)\Big]\,.
	\end{aligned}
\end{equation}
Here $u$ is the convolution variable, $r = \langle x_S\rangle/\langle x_g\rangle$ is the ratio of quark-singlet and gluon momentum fractions, and $\Delta\mathcal{I}_S(\nu) = \int_0^1 \mathrm{d}x\, x\sin(x\nu)\,\Delta f_S(x)$ is the quark-singlet helicity Ioffe-time distribution with $\Delta f_S = \sum_q(\Delta q + \Delta\bar{q})$.
The $u$-dependent kernels $\widetilde{\mathcal{B}}_{gg}, \widetilde{\mathcal{D}}_{gg}$ and $\widetilde{\mathcal{B}}_{gq}, \widetilde{\mathcal{D}}_{gq}$ are those of eq.~(4.11) of ref.~\cite{Balitsky:2021cwr}, which correspond directly to the logarithmic and finite parts of our HVBM pseudo kernels $C_{gg,pp}$ (\cref{eq:pol-gg-pseudo-kernel-pp-hvbm}) and $C_{gq,pp}$ (\cref{eq:pol-gq-pseudo-kernel-pp-hvbm}) on $0 \le u \le 1$ (\cref{sec:results-gg,sec:results-gq}).
Every term in \cref{eq:pol-bmr-matching} matches BMR's eq.~(4.11) as printed except the logarithmic singlet term proportional to $r\,\LmuP\,\mathcal{I}_p(\nu)$.
We display it separately with $C_F$, as required by the renormalization group and by both BMR's unpolarized matching and ours; eq.~(4.11) as printed carries $N_c$ there.

Normalizing by a different correlator in the ratio~\eqref{eq:pol-reduced-itd} brings the unpolarized one-loop $\nu = 0$ short-distance coefficient into \cref{eq:pol-bmr-matching} through the $\delta(1-u)$ terms.
Although our HVBM polarized kernels agree with BMR's, our \MSBAR{} unpolarized $\nu = 0$ coefficient~\cite{Monahan:2026skv} differs from theirs by two terms, in units of $\alphas/(2\pi)$.
The first is $\tfrac{7}{6}N_c$, arising from summing the unpolarized gluon box loop index over $d-2$ directions rather than BMR's two.
The second is $\tfrac{4}{3}C_F r$, entering in the unpolarized gluon-in-quark channel: matching onto the unpolarized \MSBAR{} light-cone gluon \PDF{}---where no Levi-Civita tensor restricts the contraction to two dimensions---continues the unpolarized light-cone gluon operator's transverse sum to $d-2$ rather than two.
As shown in ref.~\cite{Monahan:2026skv}, BMR's unpolarized kernel matches onto a distribution separated from the \MSBAR{} gluon \PDF{} by an omitted evanescent operator, and no conversion between the two is currently applied.
At first order in $\alphas$ (for the same $\langle x_g\rangle$ and $r$), extracting $\mathcal{I}_p(\nu)$ with BMR's unpolarized coefficient from data obeying our \MSBAR{} kernels multiplies the \MSBAR{} $\mathcal{I}_p(\nu)$ by $1 - (\alphas/(2\pi))(\tfrac{7}{6}N_c + \tfrac{4}{3}C_F r)$.
This factor is below unity and independent of $\nu$ (and of $z^2$ at fixed $\mu$), so it suppresses every moment of $\Delta g$, including the total gluon helicity $\Delta G$.
In the unpolarized ratio, by contrast, dividing $M_{00}(\nu)$ by $M_{00}(0)$ normalizes the correlator to unity at $\nu = 0$ so that $\nu$-independent multiplicative factors cancel, leaving the gluon momentum fraction unaffected~\cite{Monahan:2026skv}.

Independently of this kernel difference, correcting the color factor on the logarithmic $r$ term in eq.~(4.11) from $N_c$ to $C_F$ adds a $\zt$-dependent shift proportional to $(N_c - C_F)\,r\,\LmuP\,\mathcal{I}_p(\nu)$, which vanishes at $\LmuP = 0$ and reinforces the kernel terms for $\LmuP > 0$.
Combining both effects to first order in $\alphas$, an $\mathcal{I}_p(\nu)$ extracted from data obeying our kernels by applying eq.~(4.11) as printed (with BMR's unpolarized coefficient) is rescaled by
\begin{equation}\label{eq:pol-rescale-F}
	F = 1 - \frac{\alphas}{2\pi}\Big[\frac{7}{6}\,N_c + \frac{4}{3}\,C_F\, r + \frac{4}{3}\,(N_c - C_F)\, r\, \LmuP\Big]\,, \qquad r = \frac{\langle x_S\rangle}{\langle x_g\rangle}\,.
\end{equation}
The factor $Z_L$ is common to both relations and drops out of $F$.
To gauge the size of this shift, we evaluate $F$ illustratively using two-loop running from $\alphas(M_Z) = 0.118$ and the ETMC lattice momentum fractions at $2$~GeV~\cite{Alexandrou:2020sml} ($\langle x_g\rangle = 0.427$ and $r \approx 1.45$, evolved at leading order) as stand-in inputs for the fits' own values.
We take the HadStruc lattice spacing $a \approx 0.094$~fm~\cite{HadStruc:2022yaw,Karpie:2023nyg} and the JAM+HadStruc scale choice $\mu^2 = \max[m_c^2, 4/(e^{2\gamma_\text{E}}\zt^2)]$~\cite{Karpie:2023nyg} with $m_c = 1.28$~GeV~\cite{Hunt-Smith:2024khs,Cocuzza:2025qvf}.
At $\zt = a$, $\mu \approx 2.36$~GeV and $\LmuP = 0$, giving $F \approx 0.74$ from the $\zt$-independent kernel shift alone.
For $\zt \ge 2a$, the scale saturates at $\mu = m_c$, where $\alphas(m_c) \approx 0.373$ and $r(m_c) \approx 1.61$.
The $\zt$-independent kernel piece is then $-0.21$ for $r = 0$ and $-0.38$ for $r = 1.61$ (a suppression of roughly $20\text{--}40\%$), while the color-factor piece adds $-0.04$ at $\zt = 2a$ ($F \approx 0.59$) and $-0.21$ at $\zt = 3a$ ($F \approx 0.42$).
Since $F < 1$, updating to our \MSBAR{} kernels increases the extracted $\Delta G$ wherever the first-order expansion remains controlled; starting at $\zt = 3a$, however, the $\mathcal{O}(\alphas)$ piece of $F$ exceeds one half in magnitude, so the first-order expansion is no longer a controlled correction there.

How $F$ affects individual lattice determinations depends on the matching relation each analysis uses.
The main extraction of HadStruc~\cite{HadStruc:2022yaw} works at leading order and is unaffected by either term.
Khan et al.~\cite{Khan:2022vot}, Chowdhury et al.~\cite{Chowdhury:2024ymm}, and the one-loop appendix demonstration of ref.~\cite{HadStruc:2022yaw} omit the quark-singlet term ($r = 0$), leaving only the $\tfrac{7}{6}N_c$ shift.
The JAM+HadStruc analysis~\cite{Karpie:2023nyg} and two subsequent JAM global analyses~\cite{Hunt-Smith:2024khs,Cocuzza:2025qvf} retain the singlet term in eq.~(4.11) as printed, so the full factor $F$ applies across the HadStruc separation range $\zt = 2a, \ldots, 8a$ where $\LmuP > 0$.
\section{Conclusions}
\label{sec:conclusions}

We have computed the one-loop polarized quark and gluon quasi- and pseudo-distributions across all four parton channels in the 't~Hooft--Veltman--Breitenlohner--Maison (HVBM) scheme, keeping $\gamma_5$ and $\varepsilon^{\mu\nu\rho\sigma}$ four-dimensional and continuing every equal-time operator as its fixed four-dimensional lattice components.
Matching onto the \MSBAR{} helicity \PDF{}s of global fits adds the finite renormalization $C^\text{fit}_{qq,\Gamma} = C^\text{HVBM}_{qq,\Gamma} - z_{qq}$ (\cref{eq:pol-qq-zqq-hvbm}) to the quark-in-quark kernel alone, for non-singlet and singlet operators alike.
Decomposing the helicity difference of the non-dual gluon correlator into six Lorentz-invariant form factors plus one decoupled evanescent structure, together with their $7\times 7$ \UV{} mixing matrix, gives the matching kernel of any tree-normalizable ($c_{pp} \neq 0$) fixed-component dual gluon operator without another loop calculation.
All expressions are supplied in a machine-readable ancillary file (\cref{app:ancillary}).

In HVBM, our results reproduce the published polarized kernels for BMR's $\widetilde{M}_{00}$ and YJZ's $O_{g,h}$ (\cref{sec:results}): for $\widetilde{M}_{00}$, our gluon-in-gluon and gluon-in-quark pseudo kernels match the polarized kernels in BMR's matching relation~(4.11)~\cite{Balitsky:2021cwr} identically, while for YJZ~\cite{Yao:2022vtp} we agree with their gluon-in-gluon and quark-in-gluon quasi kernels in HVBM and with their quark-in-quark kernel in the global-fit convention $C^\text{fit}_{qq,\gamma^z\gamma_5}$.
The full form-factor decomposition isolates a $1/\nu$ pole in the one-loop gluon-in-quark channel whose residue is proportional to the quark axial charge (\cref{sec:results-gq}); it vanishes for $\widetilde{M}_{00}$, reproduces the axial-charge term of ref.~\cite{Ji:2025cbb} for $O_{g,h}$ ($K_\infty = 3$), and accounts for the $+3\operatorname{sign}(x)$ offset in YJZ's printed momentum-space kernel $F_{gq,h}$.
Taking $x^{-1}$ moments of the quasi kernels (\cref{sec:results-cross}) confirms that, after minimal \MSBAR{} subtraction of the $\zt \to 0$ \UV{} divergence of the $\zt$-integrated operator, the first-moment relation $\Delta\widetilde{G} = \Delta G$ of ref.~\cite{Pang:2024sdl} holds at one loop without $P^z$ dependence for $O_{g,h}$, whereas their second operator $m^{0\mu;3\mu}$ retains a $P^z$-dependent matching.

In \cref{sec:support} we showed that whether an $x$-space pseudo-distribution stays confined to $[-1, 1]$ is a property of the chosen correlator component and kinematic normalization rather than of pseudo-distributions as a class.
Spectral analysis confines the Lorentz-invariant form factors to $[-1, 1]$~\cite{Radyushkin:2016hsy,Radyushkin:2017cyf,Radyushkin:2019mye}, whereas fixed-component normalizations introduce $\nu$-dependent kinematic coefficients: a $1/\nu$ pole yields a constant exterior unless its residue vanishes, and poles at $\nu = \pm i M_H \zt$ (such as from $1/(P^0)^2$) yield an exponential tail $e^{-M_H\zt|x|}$.
At one loop for massless partons, only the gluon-in-quark correlator develops a $1/\nu$ exterior, whereas for a massive hadron both singularity types appear already in the covariant decomposition---including in $\widetilde{M}_{00}/(P^0 P^z)$, $\gamma^0\gamma_5/(2P^z)$, and $O_{g,h}/(P^0)^2$, though not in $\gamma^z\gamma_5/(2P^0)$.
These exterior terms leave the light-cone \PDF{}s and Ioffe-time matching unchanged and enter only when an $x$-space reconstruction assumes vanishing support for $|x| > 1$.

Our findings carry two direct consequences for lattice determinations of the proton spin.
First, in BMR's ratio-normalized matching relation (\cref{sec:results-ratio}), normalizing $\widetilde{M}_{00}$ by the zero-momentum unpolarized correlator $M_{00}(\zt,P^z=0)$ imports BMR's unpolarized $\nu = 0$ kernel~\cite{Balitsky:2019krf}.
Relative to our \MSBAR{} unpolarized kernel~\cite{Monahan:2026skv}, applying BMR's eq.~(4.11) as printed rescales the extracted $\mathcal{I}_p(\nu)$ at first order in $\alphas$ by the factor $F < 1$ of \cref{eq:pol-rescale-F}, suppressing $\Delta G$ by roughly $20\text{--}40\%$ from the unpolarized kernel difference alone and by more than one half in magnitude starting at $\zt = 3a$ under the JAM+HadStruc scale choice when the $N_c$-for-$C_F$ misprint on the $\langle x_S\rangle$ logarithm is also retained.
Second, with all four channels evaluated in one explicit scheme (where the quasi boundary terms at $x = \pm\infty$ drop out under the standard finite-axial-charge condition of global fits~\cite{Ball:2013lla,Cruz-Martinez:2025ahf,DeFlorian:2019xxt,Zhou:2022wzm}, \cref{sec:matching}) and supplied in machine-readable form, lattice \QCD{} analyses can update current ratio-scheme determinations and adopt whichever fixed-component gluon operator offers the cleanest signal and smallest discretization effects, matching directly onto global-fit \MSBAR{} helicity \PDF{}s without another loop calculation.

\section*{Note added}

While this manuscript was being finalized, ref.~\cite{Ji:2026cpj} presented one-loop matching kernels for off-forward quark and gluon quasi- and pseudo-\GPD{}s with arbitrary Lorentz indices.
Their calculation uses an anticommuting $\gamma_5$ on open quark lines, Larin's prescription in the closed quark loop, and $(d-2)$-dimensional antisymmetric transverse projections on the non-dual gluon operator.
We have verified that the forward (zero-skewness) limits of their polarized matching kernels (app.~B of ref.~\cite{Ji:2026cpj}) agree identically with our global-fit \MSBAR{} kernels across all four parton channels and all independent fixed-component gluon operators, including the constant $|x| > 1$ gluon-in-quark exterior residues: their quark-in-quark kernel matches $C^\text{fit}_{qq,\Gamma} = C^\text{HVBM}_{qq,\Gamma} - z_{qq}$, their gluon-in-gluon kernel matches our HVBM kernel, and the off-diagonal gluon-in-quark and quark-in-gluon kernels match our HVBM results up to their opposite overall sign convention for the light-cone gluon helicity distribution.
This agreement confirms that their mixed continuation and our uniform HVBM calculation with fixed four-dimensional dual operators yield identical one-loop forward matching kernels once paired with the same global-fit quark \PDF{} and gluon helicity sign convention.
Complementing their off-forward kernels, our work provides the seven-form-factor HVBM basis and $7\times 7$ ultraviolet mixing matrix, the quasi-distribution boundary terms and first-moment test of ref.~\cite{Pang:2024sdl}, the massive-hadron support analysis of \cref{sec:support}, the ratio-scheme impact on current lattice determinations (\cref{sec:results-ratio}), and a machine-readable ancillary file of all one-loop expressions (\cref{app:ancillary}).

\section*{Acknowledgments}

C.J.M.~is supported in part by USDOE Grant No.~\mbox{DE-SC0025908}. This work has benefited from the collaboration enabled by the Quark-Gluon Tomography
(QGT) Topical Collaboration, U.S. DOE Award No.~\mbox{DE-SC0023646}. Computational resources for this research were provided by SMU's O'Donnell Data Science and Research Computing Institute.
This research used resources of the National Energy Research Scientific Computing Center (NERSC), a U.S. Department of Energy Office of Science User Facility located at Lawrence Berkeley National Laboratory, operated under Contract No.~DE-AC02-05CH11231 using NERSC award HEP-ERCAP0036607 \enquote{Higher-order calculations for precision collider phenomenology}.

Tobias Neumann acknowledges assistance from Anthropic's Claude and Google's Gemini models with the checks of the calculation, the literature comparisons and the preparation of the manuscript.
All results were verified by the authors, who take full responsibility for the content.

\appendix

\crefalias{section}{appendix}
\crefalias{subsection}{appendix}
\crefalias{subsubsection}{appendix}

\section{Feynman rules: the HVBM additions}
\label{app:hvbm-feynman}

\begin{figure}[htbp]
	\centering
	\begin{subfigure}[b]{0.22\textwidth}
		\centering\includegraphics[height=17mm]{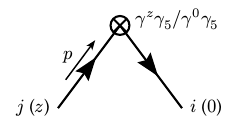}
		\caption{quark operator}\label{fig:hvbm-qop}
	\end{subfigure}
	\hfill
	\begin{subfigure}[b]{0.22\textwidth}
		\centering\includegraphics[height=17mm]{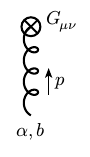}
		\caption{one gluon, $G_{\mu\nu}$}\label{fig:hvbm-op1}
	\end{subfigure}
	\hfill
	\begin{subfigure}[b]{0.22\textwidth}
		\centering\includegraphics[height=17mm]{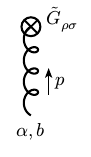}
		\caption{one gluon, $\widetilde G_{\rho\sigma}$}\label{fig:hvbm-op1-dual}
	\end{subfigure}

	\medskip
	\centering
	\begin{subfigure}[b]{0.22\textwidth}
		\centering\includegraphics[height=17mm]{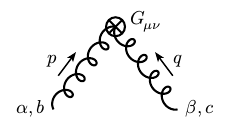}
		\caption{two gluons, $G_{\mu\nu}$}\label{fig:hvbm-op2}
	\end{subfigure}
	\hspace{0.06\textwidth}
	\begin{subfigure}[b]{0.22\textwidth}
		\centering\includegraphics[height=17mm]{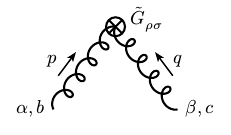}
		\caption{two gluons, $\widetilde G_{\rho\sigma}$}\label{fig:hvbm-op2-dual}
	\end{subfigure}
	\caption{Operator vertices in the HVBM scheme, where $\gamma_5$ and the $\varepsilon$ of $\widetilde G$ are four-dimensional and operator indices are fixed components: (a)~the quark vertex ($\gamma^z\gamma_5$ or $\gamma^0\gamma_5$), (b, c)~the abelian one-gluon vertices of $G$ at $z$ and $\widetilde G$ at $0$, and (d, e)~their non-abelian two-gluon vertices.
	Gluon legs carry Lorentz and color indices $\alpha,b$ and $\beta,c$; quark legs carry color $i,j$.}
	\label{fig:hvbm-vertices}
\end{figure}

Here we collect the operator Feynman rules required for the polarized equal-time matrix elements of \cref{sec:setup}.
All \QCD{} propagators and vertices, the Wilson-line eikonal rules, the covariant-derivative sign convention $\eta_s = \pm 1$ ($D_\mu = \partial_\mu + i\eta_s g_s A_\mu$, with $\eta_s$ canceling from every physical matrix element), and the covariant $R_\xi$ gauge fixing are taken unchanged from ref.~\cite{Monahan:2026skv}.
Only the composite operators change: the quark bilocal (\cref{eq:pol-QmatelemET}) carries $\Gamma = \gamma^z\gamma_5$ or $\gamma^0\gamma_5$, while the gluon bilocal $G_{\mu\nu}(z)\,W(z,0)\,\widetilde G_{\rho\sigma}(0)$ (\cref{eq:pol-matelemET}) replaces the field strength at the origin with its dual $\widetilde G_{\rho\sigma} = \tfrac12\varepsilon_{\rho\sigma\kappa\lambda}G^{\kappa\lambda}$.
In the HVBM scheme (\cref{sec:scheme}), $\gamma_5$ and $\varepsilon_{\rho\sigma\kappa\lambda}$ are four-dimensional and the open operator indices $\mu,\nu,\rho,\sigma$ are fixed components.
The five resulting operator vertices are shown in \cref{fig:hvbm-vertices}.

The analytic expressions for the vertices in \cref{fig:hvbm-vertices} are listed below, with all external momenta incoming (flowing into the vertex) as in ref.~\cite{Monahan:2026skv}.
In the quark-operator rule (\cref{fig:hvbm-qop}), the phase $e^{-ip\cdot z}$ carries the momentum $p$ entering on the quark leg at $z$, so an outgoing quark of momentum $k$ corresponds to $p = -k$.
The one- and two-gluon vertices $V_{\cal O}$ of $G_{\mu\nu}(z)$ (\cref{fig:hvbm-op1,fig:hvbm-op2}) coincide with ref.~\cite{Monahan:2026skv}; contracting $V_{\cal O}$ with $\tfrac12\varepsilon_{\rho\sigma\kappa\lambda}$ and setting the phase to unity at the origin gives the dual vertices of $\widetilde G_{\rho\sigma}(0)$ (\cref{fig:hvbm-op1-dual,fig:hvbm-op2-dual}).

\begin{center}
\setlength{\extrarowheight}{6pt}
\begin{tabular}{@{}>{\raggedright\arraybackslash}m{0.22\linewidth}@{\hspace{1em}}m{0.70\linewidth}@{}}
	\cref{fig:hvbm-qop} & $\displaystyle \Gamma\,\delta_{ij}\,e^{-ip\cdot z}$ \\
	\cref{fig:hvbm-op1} & $\displaystyle V_{\cal O,\mu\nu\alpha}^{ab}(p)=-i(p_\mu g_{\nu\alpha}-p_\nu g_{\mu\alpha})\,e^{-ip\cdot z}\delta^{ab}$ \\
	\cref{fig:hvbm-op1-dual} & $\displaystyle \tfrac12\varepsilon_{\rho\sigma\kappa\lambda}V_{{\cal O},\alpha}^{ab,\kappa\lambda}(p)=-i\varepsilon_{\rho\sigma\kappa\alpha}p^\kappa\,\delta^{ab}$ \\
	\cref{fig:hvbm-op2} & $\displaystyle V_{\cal O,\mu\nu\alpha\beta}^{abc}(p,q)=-\eta_s g_s f^{abc}(g_{\mu\alpha}g_{\nu\beta}-g_{\mu\beta}g_{\nu\alpha})\,e^{-i(p+q)\cdot z}$ \\
	\cref{fig:hvbm-op2-dual} & $\displaystyle \tfrac12\varepsilon_{\rho\sigma\kappa\lambda}V_{{\cal O},\alpha\beta}^{abc,\kappa\lambda}(p,q)=-\eta_s g_s f^{abc}\varepsilon_{\rho\sigma\alpha\beta}$ \\
\end{tabular}
\end{center}
\section{Fourier transforms and boundary subtractions}
\label{app:fourier}

The power-law Fourier transforms of $1/\nu^n$ and the moment subtractions regulating growing tails at $x \to +\infty$ follow apps.~B.1 and B.2 of ref.~\cite{Monahan:2026skv}.
For a test function with asymptotic expansion $\Phi(x) = \sum_{j\ge 0} \Phi^+_j x^{-j}$ as $x \to +\infty$, an order-$m$ subtraction acts as $\int_a^\infty \mathrm{d}x\,[g(x)]_{(+\infty,m)}^{[a,\infty)}\Phi(x) = \int_a^\infty \mathrm{d}x\,g(x)[\Phi(x) - \sum_{j=0}^{m}\Phi^+_j x^{-j}]$, and the boundary deltas act as $\langle (\delta^+)^{(n)}(1/x)/x^2, \Phi\rangle = (-1)^n n!\,\Phi^+_n$.
In particular, $x^{-2\epsilon}\theta(x-1) = [x^{-2\epsilon}]_{(+\infty,1)}^{[1,\infty)} - \tfrac{1}{1-2\epsilon}\,\delta^+(1/x)/x^2 - \tfrac{1}{2\epsilon}\,(\delta^+)'(1/x)/x^2$.
An odd kernel such as $\operatorname{sign}(x)\,|x|^{-2\epsilon}$ in the gluon-in-quark channel (\cref{sec:results-gq}) carries a tail at both ends of the real line and requires the mirrored subtraction on $(-\infty,-1]$ as well as $[1,\infty)$.
Expanding a test function as $\Phi(x) = \Phi^-_0 + \Phi^-_1/x + \mathcal{O}(1/x^2)$ for $x \to -\infty$, with $\delta^-(1/x)$ supported at $x = -\infty$, gives the $x^{-1}$-coefficient pairing and the mirrored subtraction on $(-\infty,-1]$:
\begin{equation}\label{eq:pol-boundaryDeltaMinus}
	\begin{aligned}
	\left\langle \frac{(\delta^-)'(1/x)}{x^2},\,\Phi\right\rangle &= -\Phi^-_1\,,\\
	(-x)^{-2\epsilon}\,\theta(-x-1) &= \left[(-x)^{-2\epsilon}\right]_{(+(-\infty),1)}^{(-\infty,-1]}
	- \frac{1}{1-2\epsilon}\,\frac{\delta^-(1/x)}{x^2}
	+ \frac{1}{2\epsilon}\,\frac{(\delta^-)'(1/x)}{x^2}\,.
	\end{aligned}
\end{equation}
Because the kernel is odd, the value delta enters at $x = \pm\infty$ with opposite signs, whereas its derivative enters at both ends with the same sign.
The two boundaries therefore weight the same $C$-even quark combination in the matching convolution (\cref{sec:matching}).

In the unpolarized correlator of ref.~\cite{Monahan:2026skv}, $1/\nu^n$ terms present in individual diagrams cancel in the full sum, removing all growing tails and derivative boundary deltas.
In the polarized gluon-in-quark channel in the HVBM scheme, by contrast, a $K/\nu$ term survives in every tilde form factor except $\Delta\mathcal{\widetilde M}_{pp}^g$ and $\Delta\mathcal{\widetilde M}_{ppzz}^g$---contributing to $O_{g,h}$ while vanishing for $\widetilde{M}_{00}$.
Its transforms follow from the $n = 1$, $c = 0$ case of the unpolarized power-law formulas~\cite{Monahan:2026skv}.
In the pseudo-distribution, it produces a constant $\pm K_\infty$ for $|x| > 1$.
In the quasi-distribution, it produces $A(\epsilon)\operatorname{sign}(x)\,|x|^{-2\epsilon}$ with $A(0) = K_\infty$; subtracting this tail on $[1,\infty)$ and, via \cref{eq:pol-boundaryDeltaMinus}, on $(-\infty,-1]$ leaves a finite weight on the value delta and puts the $1/\epsilon$ pole on its derivative.
Aside from this $K/\nu$ piece, the polarized quasi- and pseudo-distributions in all four channels follow term by term from the unpolarized transform tables of ref.~\cite{Monahan:2026skv}, with the $\nu$-parity of each helicity correlator accounted for via $x \to -x$.
The diagram-level parity behind $K/\nu$, the coefficients $K_\infty$, and the local axial-current interpretation appear in \cref{sec:results-gq}, and the impact on pseudo-distribution support is analyzed in \cref{sec:support}.
\section{One-loop results by component}
\label{app:components}

\Cref{sec:results} presents the matching kernels of the quark operators and of the leading-twist gluon form factor $\Delta\mathcal{M}_{pp}^g$ entering $\widetilde{M}_{00}$.
For lattice calculations using other fixed-component gluon operators or requiring intermediate results, this appendix collects, channel by channel, the one-loop Ioffe-time form factors, the bare component pseudo- and quasi-distributions, and the auxiliary gluon matching kernels.
Every expression below is given in the HVBM scheme (\cref{sec:scheme}), with its normalization shown in the display prefactor; the ancillary file (\cref{app:ancillary}) supplies all of these expressions together with the NDR cross-check and the renormalized quark-in-quark distributions.

\subsection{Quark in quark}
\label{app:components-qq}

Inserting the master integrals into \cref{eq:pol-quarkFF} yields the bare one-loop quark form factors $\Delta\mathcal{M}_{pp}^{q,\text{bare}}$ and $\Delta\mathcal{M}_z^{q,\text{bare}}$:
\begin{align}
\label{eq:pol-qq-itd-pp-hvbm}
\Delta\mathcal{M}_{pp}^{q,\text{bare}}(\nu,z^2) = {} & e^{i\pz} + \frac{\alphas}{2\pi}\,\frac{1}{2}C_F\,2^{d-2}e^{\epsilon\gamma_\text{E}}(\zt^2)^{2-d/2}\Gamma(d/2-1)\,\mu^{2\epsilon} \nonumber \\
& \times \bigg[ \frac{(d-6)(d-5)}{2(d-4)(\pz)^{2}}\,\big(1 + i\,\pz\big) \nonumber \\
& \quad + e^{i\pz}\Big( -\frac{d-2}{(d-4)(\pz)^{4}}\,(i\pz)^d\big(\Gamma(3-d)-\Gamma(3-d,i\pz)\big) \nonumber \\
& \qquad - \frac{(d-6)(d-5)}{2(d-4)(\pz)^{2}} + \frac{i\,(d-2)}{(d-4)(d-3)\,\pz} \nonumber \\
& \qquad + \frac{d-2}{(d-4)^2(d-3)} \Big) \bigg] \,.
\end{align}%
\begin{align}
\label{eq:pol-qq-itd-z-hvbm}
\Delta\mathcal{M}_z^{q,\text{bare}}(\nu,z^2) = {} & \frac{\alphas}{2\pi}\,\frac{1}{2}C_F\,2^{d-2}e^{\epsilon\gamma_\text{E}}(\zt^2)^{1-d/2}\Gamma(d/2-1)\,\mu^{2\epsilon} \nonumber \\
& \times \bigg[ \frac{d-6}{\pz}\,\big(1 + i\,\pz\big) - \frac{d-6}{\pz}\,e^{i\pz} \bigg] \,.
\end{align}

Their Ioffe-time and spatial Fourier transforms give the bare quark-in-quark distributions for $\Gamma = \gamma^0\gamma_5$ and $\gamma^z\gamma_5$, from which the matching kernels of \cref{sec:results-qq} follow:
\begin{align}
\label{eq:pol-qq-pseudo-bare-g0g5-hvbm}
\Delta\tilde{f}^{(1),\text{pseudo,bare}}_{q/q,\gamma^0\gamma_5}(x,z^2) = {} & \frac{\alphas}{2\pi}\,C_F\,\Bigg\{ \frac{1}{\epsilon}\bigg[ \Big[ \frac{1 + x^{2}}{x - 1} \Big]^{[0,1]}_{(+1)} + \frac{3}{2}\,\delta(1-x) \bigg] \nonumber \\
& + \Big[ \frac{(1 + x^{2})\,\LmuP}{x - 1} + \frac{3 - 4x + 3x^{2}}{x - 1} + \frac{4\,\log(1 - x)}{x - 1} \Big]^{[0,1]}_{(+1)} \nonumber \\
& + \Big( \frac{1}{2} + \frac{3\,\LmuP}{2} \Big)\delta(1-x) \Bigg\} \,.
\end{align}%
\begin{align}
\label{eq:pol-qq-pseudo-bare-gzg5-hvbm}
\Delta\tilde{f}^{(1),\text{pseudo,bare}}_{q/q,\gamma^z\gamma_5}(x,z^2) = {} & \frac{\alphas}{2\pi}\,C_F\,\Bigg\{ \frac{1}{\epsilon}\bigg[ \Big[ \frac{1 + x^{2}}{x - 1} \Big]^{[0,1]}_{(+1)} + \frac{3}{2}\,\delta(1-x) \bigg] \nonumber \\
& + \Big[ \frac{1 + x^{2}}{x - 1} + \frac{(1 + x^{2})\,\LmuP}{x - 1} + \frac{4\,\log(1 - x)}{x - 1} \Big]^{[0,1]}_{(+1)} \nonumber \\
& + \Big( \frac{3}{2} + \frac{3\,\LmuP}{2} \Big)\delta(1-x) \Bigg\} \,.
\end{align}%
\begin{align}
\label{eq:pol-qq-quasi-bare-g0g5-hvbm}
\Delta\tilde{f}^{(1),\text{quasi,bare}}_{q/q,\gamma^0\gamma_5}(x,p^z) = {} & \frac{\alphas}{2\pi}\,C_F\,\Bigg\{ \frac{1}{\epsilon}\bigg[ \Big[ \frac{1 + x^{2}}{x - 1} \Big]^{[0,1]}_{(+1)} + \frac{3}{2}\,\delta(1-x) - \frac{3}{4}\,\frac{\delta^+(1/x)}{x^2} \nonumber \\
& \quad - \frac{3}{4}\,\frac{\delta^-(1/x)}{x^2} \bigg] \nonumber \\
& + \Big[ \frac{3 + 2x}{2x} + \frac{(1 + x^{2})\,\log(x - 1)}{x - 1} - \frac{(1 + x^{2})\,\log(x)}{x - 1} \Big]^{[1,\infty)}_{(+1)} \nonumber \\
& + \Big[ -\frac{3}{2x} \Big]^{[1,\infty)}_{(+\infty)} + \Big[ \frac{(1 + x^{2})\,\LmuQ}{x - 1} + \frac{4 - 7x + 5x^{2}}{x - 1} \nonumber \\
& \qquad - \frac{(1 + x^{2})\,\log(1 - x)}{x - 1} - \frac{(1 + x^{2})\,\log(x)}{x - 1} \Big]^{[0,1]}_{(+1)} \nonumber \\
& + \Big[ -1 - \frac{(1 + x^{2})\,\log(1 - x)}{x - 1} + \frac{(1 + x^{2})\,\log(-x)}{x - 1} \Big]^{[-1,0]}_{(+(-1))} \nonumber \\
& + \Big[ -\frac{3 + 2x}{2x} - \frac{(1 + x^{2})\,\log(1 - x)}{x - 1} \nonumber \\
& \qquad + \frac{(1 + x^{2})\,\log(-x)}{x - 1} \Big]^{(-\infty,-1]}_{(+(-1))} + \Big[ \frac{3}{2x} \Big]^{(-\infty,-1]}_{(+(-\infty))} \nonumber \\
& + \Big( \frac{7}{4} + \frac{3\,\LmuQ}{2} - \frac{\pi^{2}}{3} \Big)\delta(1-x) + \Big( -\frac{5}{4} + \frac{\pi^{2}}{3} \Big)\delta(1+x) \nonumber \\
& + \Big( -\frac{1}{4} - \frac{3\,\LmuQ}{4} \Big)\frac{\delta^+(1/x)}{x^2} + \Big( -\frac{1}{4} - \frac{3\,\LmuQ}{4} \Big)\frac{\delta^-(1/x)}{x^2} \Bigg\} \,.
\end{align}%
\begin{align}
\label{eq:pol-qq-quasi-bare-gzg5-hvbm}
\Delta\tilde{f}^{(1),\text{quasi,bare}}_{q/q,\gamma^z\gamma_5}(x,p^z) = {} & \frac{\alphas}{2\pi}\,C_F\,\Bigg\{ \frac{1}{\epsilon}\bigg[ \Big[ \frac{1 + x^{2}}{x - 1} \Big]^{[0,1]}_{(+1)} + \frac{3}{2}\,\delta(1-x) - \frac{3}{4}\,\frac{\delta^+(1/x)}{x^2} \nonumber \\
& \quad - \frac{3}{4}\,\frac{\delta^-(1/x)}{x^2} \bigg] \nonumber \\
& + \Big[ \frac{3 + 2x}{2x} + \frac{(1 + x^{2})\,\log(x - 1)}{x - 1} - \frac{(1 + x^{2})\,\log(x)}{x - 1} \Big]^{[1,\infty)}_{(+1)} \nonumber \\
& + \Big[ -\frac{3}{2x} \Big]^{[1,\infty)}_{(+\infty)} + \Big[ \frac{(1 + x^{2})\,\LmuQ}{x - 1} + \frac{2 - 3x + 3x^{2}}{x - 1} \nonumber \\
& \qquad - \frac{(1 + x^{2})\,\log(1 - x)}{x - 1} - \frac{(1 + x^{2})\,\log(x)}{x - 1} \Big]^{[0,1]}_{(+1)} \nonumber \\
& + \Big[ -1 - \frac{(1 + x^{2})\,\log(1 - x)}{x - 1} + \frac{(1 + x^{2})\,\log(-x)}{x - 1} \Big]^{[-1,0]}_{(+(-1))} \nonumber \\
& + \Big[ -\frac{3 + 2x}{2x} - \frac{(1 + x^{2})\,\log(1 - x)}{x - 1} \nonumber \\
& \qquad + \frac{(1 + x^{2})\,\log(-x)}{x - 1} \Big]^{(-\infty,-1]}_{(+(-1))} + \Big[ \frac{3}{2x} \Big]^{(-\infty,-1]}_{(+(-\infty))} \nonumber \\
& + \Big( \frac{11}{4} + \frac{3\,\LmuQ}{2} - \frac{\pi^{2}}{3} \Big)\delta(1-x) + \Big( -\frac{5}{4} + \frac{\pi^{2}}{3} \Big)\delta(1+x) \nonumber \\
& + \Big( -\frac{3}{4} - \frac{3\,\LmuQ}{4} \Big)\frac{\delta^+(1/x)}{x^2} + \Big( -\frac{3}{4} - \frac{3\,\LmuQ}{4} \Big)\frac{\delta^-(1/x)}{x^2} \Bigg\} \,.
\end{align}

\subsection{Gluon in gluon}
\label{app:components-gg}

At tree level, only the leading-twist gluon form factor is non-zero (\cref{sec:basis}):
\begin{align}
\label{eq:pol-gg-itd-tree-hvbm}
\Delta\mathcal{M}_{pp}^{g,(0)}(\nu,z^2) = {} & -\frac{1}{2}\,\big(e^{i\pz} - e^{-i\pz}\big) \,.
\end{align}
At one loop, we expand the bare tilde form factors of \cref{eq:pol-tildeformfactors} as
\begin{equation}\label{eq:pol-gg-itd-def}
	\Delta\mathcal{\widetilde M}_k^{g,\text{bare}}(\nu,z^2) = \Delta\mathcal{\widetilde M}_k^{g,(0)}(\nu,z^2) + \frac{1}{2}\, g_s^2\, C_A\, \Delta\mathcal{\widetilde M}_k^{g,*}(\nu,z^2) + \mathcal{O}(g_s^4)\,,
\end{equation}
where $I_z(a_1,a_2,a_3,a_4) = \int_k e^{ik\cdot z}/(D_1^{a_1}D_2^{a_2}D_3^{a_3}D_4^{a_4})$, and $I(a_1,a_2,a_3,a_4)$ is the same integral without the phase $e^{ik\cdot z}$, with $\int_k = \int \mathrm{d}^dk/(2\pi)^d$ (evaluated at $\mu^2=1$ as in ref.~\cite{Monahan:2026skv}) and propagators $D_1 = k^2+i0$, $D_2 = (k-p)^2+i0$, $D_3 = k\cdot z\pm i\eta$, and $D_4 = (k-p)\cdot z\pm i\eta$.
In these conventions, $I_z(1,0,0,0) = -\tfrac{i}{4}\pi^{-d/2}(\zt^2)^{1-d/2}\Gamma(d/2-1)$, while $\diffmaster{} = e^{ip\cdot z}I(1,0,0,1) - I_z(1,0,0,1)$ and $\diffmastertwo{} = I(0,1,1,0) - I_z(0,1,1,0)$ denote their $i\eta$-independent combinations.
Five of the seven one-loop coefficients $\Delta\mathcal{\widetilde M}_k^{g,*}$ are non-zero and are printed below; $\Delta\mathcal{\widetilde M}_{zz}^g$ and $\Delta\mathcal{\widetilde M}_{ppzz}^g$ vanish at one loop and are stored as explicit zeros in the ancillary file so that sums over $k$ require no special case:
\begin{align}
\label{eq:pol-gg-itd-pp-hvbm}
\Delta\mathcal{\widetilde M}_{pp}^{g,*} = {} & -\frac{i\,(d^2-5d+8)\,\nu}{(d-4)(d-2)}\,\big(\diffmaster{} + e^{i\nu}\,\diffmastertwo{}\big) \nonumber \\
& + I_z(1,0,0,0)\,\Big[ -\frac{2(d-8)}{(d-4)\,\nu}\,\big(e^{i\nu} + e^{-i\nu} - 2\big) \nonumber \\
& \qquad + \frac{i\,(d^2-11d+16)}{(d-4)(d-2)}\,\big(e^{i\nu} - e^{-i\nu}\big) - \frac{2(d-2)\,\nu}{(d-4)(d-3)}\,\big(e^{i\nu} + e^{-i\nu}\big) \nonumber \\
& \qquad + \frac{i\,(d-2)\,\nu^2}{(d-4)^2(d-3)}\,\big(e^{i\nu} - e^{-i\nu}\big) \Big] \,.
\end{align}%
\begin{align}
\label{eq:pol-gg-itd-zp-hvbm}
\Delta\mathcal{\widetilde M}_{zp}^{g,*} = {} & -\frac{i\,(d-3)\,\nu}{d-2}\,\big(\diffmaster{} + e^{i\nu}\,\diffmastertwo{}\big) \nonumber \\
& + I_z(1,0,0,0)\,\Big[ \frac{4}{\nu}\,\big(e^{i\nu} + e^{-i\nu} - 2\big) - \frac{i\,(2d-5)}{d-2}\,\big(e^{i\nu} - e^{-i\nu}\big) \Big] \,.
\end{align}%
\begin{align}
\label{eq:pol-gg-itd-pz-hvbm}
\Delta\mathcal{\widetilde M}_{pz}^{g,*} = {} & \frac{i\,(d-3)\,\nu}{d-2}\,\big(\diffmaster{} + e^{i\nu}\,\diffmastertwo{}\big) \nonumber \\
& + I_z(1,0,0,0)\,\Big[ \frac{4}{\nu}\,\big(e^{i\nu} + e^{-i\nu} - 2\big) - \frac{i\,(2d-3)}{d-2}\,\big(e^{i\nu} - e^{-i\nu}\big) \Big] \,.
\end{align}%
\begin{align}
\label{eq:pol-gg-itd-gg-hvbm}
\Delta\mathcal{\widetilde M}_{gg}^{g,*} = {} & I_z(1,0,0,0)\,\Big[ \frac{4}{\nu}\,\big(e^{i\nu} + e^{-i\nu} - 2\big) - 2i\,\big(e^{i\nu} - e^{-i\nu}\big) \Big] \,.
\end{align}%
\begin{align}
\label{eq:pol-gg-itd-ev-hvbm}
\Delta\mathcal{\widetilde M}_{\text{ev}}^{g,*} = {} & I_z(1,0,0,0)\,\Big[ \frac{2}{\nu}\,\big(e^{i\nu} + e^{-i\nu} - 2\big) - i\,\big(e^{i\nu} - e^{-i\nu}\big) \Big] \,.
\end{align}

Below we list the bare one-loop pseudo-distributions of the five non-vanishing components, followed by the matching kernels $C_{gg,zp}$ and $C_{gg,pz}$ needed to assemble $\sum_k (c_k/c_{pp})\,C_{gg,k}$ (\cref{sec:results-gg}).
The components $\Delta\mathcal{\widetilde M}_{gg}^g$ and $\Delta\mathcal{\widetilde M}_{\text{ev}}^g$ carry neither a collinear pole nor a \UV{} counterterm at one loop, so their matching kernels $C_{gg,gg}$ and $C_{gg,\text{ev}}$ coincide with their bare distributions (pseudo and quasi alike) and are printed only once, as the bare expressions:
\begin{align}
\label{eq:pol-gg-pseudo-bare-pp-hvbm}
x\Delta\tilde{f}^{(1),\text{pseudo,bare}}_{g/g,\Delta\mathcal{M}_{pp}}(x,z^2) = {} & \frac{\alphas}{2\pi}\,C_A\,\Bigg\{ \frac{1}{\epsilon}\bigg[ 2\,(1 - x + 2x^{2})\,\theta(0<x<1) + \Big[ \frac{2}{x - 1} \Big]^{[0,1]}_{(+1)} \nonumber \\
& \quad - 2\,(1 + x + 2x^{2})\,\theta(-1<x<0) + \Big[ \frac{2}{1 + x} \Big]^{[-1,0]}_{(+(-1))} \nonumber \\
& \quad - \frac{1}{2}\,\delta(1-x) + \frac{1}{2}\,\delta(1+x) \bigg] \nonumber \\
& + \Big( 3 - x + 2x^{2} + 2\,(1 - x + 2x^{2})\,\LmuP \Big)\theta(0<x<1) \nonumber \\
& + \Big[ \frac{3}{x - 1} + \frac{2\,\LmuP}{x - 1} + \frac{4\,\log(1 - x)}{x - 1} \Big]^{[0,1]}_{(+1)} \nonumber \\
& + \Big( -3 - x - 2x^{2} - 2\,(1 + x + 2x^{2})\,\LmuP \Big)\theta(-1<x<0) \nonumber \\
& + \Big[ \frac{3}{1 + x} + \frac{2\,\LmuP}{1 + x} + \frac{4\,\log(1 + x)}{1 + x} \Big]^{[-1,0]}_{(+(-1))} \nonumber \\
& + \Big( -\frac{3}{2} - \frac{\LmuP}{2} \Big)\delta(1-x) + \Big( \frac{3}{2} + \frac{\LmuP}{2} \Big)\delta(1+x) \Bigg\} \,.
\end{align}%
\begin{align}
\label{eq:pol-gg-pseudo-bare-zp-hvbm}
x\Delta\tilde{f}^{(1),\text{pseudo,bare}}_{g/g,\Delta\mathcal{M}_{zp}}(x,z^2) = {} & \frac{\alphas}{2\pi}\,C_A\,\Bigg\{ \frac{1}{\epsilon}\bigg[ \frac{1}{2}\,\delta(1-x) - \frac{1}{2}\,\delta(1+x) \bigg] \nonumber \\
& + \Big( -1 + 5x - 4x^{2} \Big)\theta(0<x<1) + \Big[ -\frac{1}{x - 1} \Big]^{[0,1]}_{(+1)} \nonumber \\
& + \Big( 1 + 5x + 4x^{2} \Big)\theta(-1<x<0) + \Big[ -\frac{1}{1 + x} \Big]^{[-1,0]}_{(+(-1))} \nonumber \\
& + \Big( \frac{1}{2} + \frac{\LmuP}{2} \Big)\delta(1-x) + \Big( -\frac{1}{2} - \frac{\LmuP}{2} \Big)\delta(1+x) \Bigg\} \,.
\end{align}%
\begin{align}
\label{eq:pol-gg-pseudo-bare-pz-hvbm}
x\Delta\tilde{f}^{(1),\text{pseudo,bare}}_{g/g,\Delta\mathcal{M}_{pz}}(x,z^2) = {} & \frac{\alphas}{2\pi}\,C_A\,\Bigg\{ \frac{1}{\epsilon}\bigg[ -\frac{1}{2}\,\delta(1-x) + \frac{1}{2}\,\delta(1+x) \bigg] \nonumber \\
& + \Big( 1 + 3x - 4x^{2} \Big)\theta(0<x<1) + \Big[ \frac{1}{x - 1} \Big]^{[0,1]}_{(+1)} \nonumber \\
& + \Big( -1 + 3x + 4x^{2} \Big)\theta(-1<x<0) + \Big[ \frac{1}{1 + x} \Big]^{[-1,0]}_{(+(-1))} \nonumber \\
& + \Big( -\frac{1}{2} - \frac{\LmuP}{2} \Big)\delta(1-x) + \Big( \frac{1}{2} + \frac{\LmuP}{2} \Big)\delta(1+x) \Bigg\} \,.
\end{align}%
\begin{align}
\label{eq:pol-gg-pseudo-bare-gg-hvbm}
x\Delta\tilde{f}^{(1),\text{pseudo,bare}}_{g/g,\Delta\mathcal{M}_{gg}}(x,z^2) = {} & \frac{\alphas}{2\pi}\,C_A\,\Bigg\{ -4\,(x - 1)\,x\,\theta(0<x<1) \nonumber \\
& + 4x\,(1 + x)\,\theta(-1<x<0) \Bigg\} \,.
\end{align}%
\begin{align}
\label{eq:pol-gg-pseudo-bare-ev-hvbm}
x\Delta\tilde{f}^{(1),\text{pseudo,bare}}_{g/g,\Delta\mathcal{M}^g_\text{ev}}(x,z^2) = {} & \frac{\alphas}{2\pi}\,C_A\,\Bigg\{ -2\,(x - 1)\,x\,\theta(0<x<1) \nonumber \\
& + 2x\,(1 + x)\,\theta(-1<x<0) \Bigg\} \,.
\end{align}%
\begin{align}
\label{eq:pol-gg-pseudo-kernel-zp-hvbm}
C_{gg,zp}(x,z^2,\mu^2) = {} & \frac{\alphas}{2\pi}\,C_A\,\Bigg\{ \Big( -1 + 5x - 4x^{2} \Big)\theta(0<x<1) + \Big[ -\frac{1}{x - 1} \Big]^{[0,1]}_{(+1)} \nonumber \\
& + \Big( 1 + 5x + 4x^{2} \Big)\theta(-1<x<0) + \Big[ -\frac{1}{1 + x} \Big]^{[-1,0]}_{(+(-1))} \nonumber \\
& + \Big( \frac{1}{2} + \frac{\LmuP}{2} \Big)\delta(1-x) + \Big( -\frac{1}{2} - \frac{\LmuP}{2} \Big)\delta(1+x) \Bigg\} \,.
\end{align}%
\begin{align}
\label{eq:pol-gg-pseudo-kernel-pz-hvbm}
C_{gg,pz}(x,z^2,\mu^2) = {} & \frac{\alphas}{2\pi}\,C_A\,\Bigg\{ \Big( 1 + 3x - 4x^{2} \Big)\theta(0<x<1) + \Big[ \frac{1}{x - 1} \Big]^{[0,1]}_{(+1)} \nonumber \\
& + \Big( -1 + 3x + 4x^{2} \Big)\theta(-1<x<0) + \Big[ \frac{1}{1 + x} \Big]^{[-1,0]}_{(+(-1))} \nonumber \\
& + \Big( -\frac{1}{2} - \frac{\LmuP}{2} \Big)\delta(1-x) + \Big( \frac{1}{2} + \frac{\LmuP}{2} \Big)\delta(1+x) \Bigg\} \,.
\end{align}

At fixed $p^z$, the corresponding bare one-loop quasi-distributions of the five non-vanishing components and the kernels $C_{gg,zp}$ and $C_{gg,pz}$ read (with $C_{gg,gg}$ and $C_{gg,\text{ev}}$ again equal to their bare expressions):
\begin{align}
\label{eq:pol-gg-quasi-bare-pp-hvbm}
x\Delta\tilde{f}^{(1),\text{quasi,bare}}_{g/g,\Delta\mathcal{M}_{pp}}(x,p^z) = {} & \frac{\alphas}{2\pi}\,C_A\,\Bigg\{ \frac{1}{\epsilon}\bigg[ \Big[ \frac{2x\,(2 - 3x + 2x^{2})}{x - 1} \Big]^{[0,1]}_{(+1)} \nonumber \\
& \quad + \Big[ -\frac{2x\,(2 + 3x + 2x^{2})}{1 + x} \Big]^{[-1,0]}_{(+(-1))} + \frac{11}{6}\,\delta(1-x) \nonumber \\
& \quad - \frac{11}{6}\,\delta(1+x) \bigg] + \Big[ \frac{1}{(x - 1)\,(1 + x)} \nonumber \\
& \qquad + \frac{2x\,(2 - 3x + 2x^{2})\,\log(x - 1)}{x - 1} - \frac{4x^{2}\,(2x^{2} - 1)\,\log(x)}{(x - 1)\,(1 + x)} \nonumber \\
& \qquad + \frac{2x\,(2 + 3x + 2x^{2})\,\log(1 + x)}{1 + x} \Big]^{[1,\infty)}_{(+1)} \nonumber \\
& + \Big[ \frac{2x\,(2 - 3x + 2x^{2})\,\LmuQ}{x - 1} + \frac{x\,(15 - 11x - 13x^{2} + 14x^{3})}{(x - 1)\,(1 + x)} \nonumber \\
& \qquad - \frac{2x\,(2 - 3x + 2x^{2})\,\log(1 - x)}{x - 1} - \frac{4x^{2}\,(2x^{2} - 1)\,\log(x)}{(x - 1)\,(1 + x)} \nonumber \\
& \qquad + \frac{2x\,(2 + 3x + 2x^{2})\,\log(1 + x)}{1 + x} \Big]^{[0,1]}_{(+1)} \nonumber \\
& + \Big[ -\frac{2x\,(2 + 3x + 2x^{2})\,\LmuQ}{1 + x} - \frac{x\,(14x^{3} + 13x^{2} - 11x - 15)}{(x - 1)\,(1 + x)} \nonumber \\
& \qquad - \frac{2x\,(2 - 3x + 2x^{2})\,\log(1 - x)}{x - 1} \nonumber \\
& \qquad + \frac{4x^{2}\,(2x^{2} - 1)\,\log(-x)}{(x - 1)\,(1 + x)} \nonumber \\
& \qquad + \frac{2x\,(2 + 3x + 2x^{2})\,\log(1 + x)}{1 + x} \Big]^{[-1,0]}_{(+(-1))} \nonumber \\
& + \Big[ -\frac{1}{(x - 1)\,(1 + x)} - \frac{2x\,(2 + 3x + 2x^{2})\,\log(-x - 1)}{1 + x} \nonumber \\
& \qquad - \frac{2x\,(2 - 3x + 2x^{2})\,\log(1 - x)}{x - 1} \nonumber \\
& \qquad + \frac{4x^{2}\,(2x^{2} - 1)\,\log(-x)}{(x - 1)\,(1 + x)} \Big]^{(-\infty,-1]}_{(+(-1))} \nonumber \\
& + \Big( \frac{50}{9} + \frac{11\,\LmuQ}{6} - \frac{2\,\pi^{2}}{3} \Big)\delta(1-x) \nonumber \\
& + \Big( -\frac{50}{9} - \frac{11\,\LmuQ}{6} + \frac{2\,\pi^{2}}{3} \Big)\delta(1+x) \Bigg\} \,.
\end{align}%
\begin{align}
\label{eq:pol-gg-quasi-bare-zp-hvbm}
x\Delta\tilde{f}^{(1),\text{quasi,bare}}_{g/g,\Delta\mathcal{M}_{zp}}(x,p^z) = {} & \frac{\alphas}{2\pi}\,C_A\,\Bigg\{ \frac{1}{\epsilon}\bigg[ \frac{1}{2}\,\delta(1-x) - \frac{1}{2}\,\delta(1+x) \bigg] \nonumber \\
& + \Big[ -\frac{1}{(x - 1)\,(1 + x)} \Big]^{[1,\infty)}_{(+1)} \nonumber \\
& + \Big[ -\frac{x\,(5 - 3x - 5x^{2} + 4x^{3})}{(x - 1)\,(1 + x)} \Big]^{[0,1]}_{(+1)} \nonumber \\
& + \Big[ \frac{x\,(4x^{3} + 5x^{2} - 3x - 5)}{(x - 1)\,(1 + x)} \Big]^{[-1,0]}_{(+(-1))} \nonumber \\
& + \Big[ \frac{1}{(x - 1)\,(1 + x)} \Big]^{(-\infty,-1]}_{(+(-1))} + \Big( \frac{2}{3} + \frac{\LmuQ}{2} \Big)\delta(1-x) \nonumber \\
& + \Big( -\frac{2}{3} - \frac{\LmuQ}{2} \Big)\delta(1+x) \Bigg\} \,.
\end{align}%
\begin{align}
\label{eq:pol-gg-quasi-bare-pz-hvbm}
x\Delta\tilde{f}^{(1),\text{quasi,bare}}_{g/g,\Delta\mathcal{M}_{pz}}(x,p^z) = {} & \frac{\alphas}{2\pi}\,C_A\,\Bigg\{ \frac{1}{\epsilon}\bigg[ -\frac{1}{2}\,\delta(1-x) + \frac{1}{2}\,\delta(1+x) \bigg] \nonumber \\
& + \Big[ \frac{1}{(x - 1)\,(1 + x)} \Big]^{[1,\infty)}_{(+1)} + \Big[ -\frac{x\,(3 - 5x - 3x^{2} + 4x^{3})}{(x - 1)\,(1 + x)} \Big]^{[0,1]}_{(+1)} \nonumber \\
& + \Big[ \frac{x\,(4x^{3} + 3x^{2} - 5x - 3)}{(x - 1)\,(1 + x)} \Big]^{[-1,0]}_{(+(-1))} \nonumber \\
& + \Big[ -\frac{1}{(x - 1)\,(1 + x)} \Big]^{(-\infty,-1]}_{(+(-1))} + \Big( \frac{2}{3} - \frac{\LmuQ}{2} \Big)\delta(1-x) \nonumber \\
& + \Big( -\frac{2}{3} + \frac{\LmuQ}{2} \Big)\delta(1+x) \Bigg\} \,.
\end{align}%
\begin{align}
\label{eq:pol-gg-quasi-bare-gg-hvbm}
x\Delta\tilde{f}^{(1),\text{quasi,bare}}_{g/g,\Delta\mathcal{M}_{gg}}(x,p^z) = {} & \frac{\alphas}{2\pi}\,C_A\,\Bigg\{ \Big[ -4\,(x - 1)\,x \Big]^{[0,1]}_{(+1)} + \Big[ 4x\,(1 + x) \Big]^{[-1,0]}_{(+(-1))} \nonumber \\
& + \frac{2}{3}\,\delta(1-x) - \frac{2}{3}\,\delta(1+x) \Bigg\} \,.
\end{align}%
\begin{align}
\label{eq:pol-gg-quasi-bare-ev-hvbm}
x\Delta\tilde{f}^{(1),\text{quasi,bare}}_{g/g,\Delta\mathcal{M}^g_\text{ev}}(x,p^z) = {} & \frac{\alphas}{2\pi}\,C_A\,\Bigg\{ \Big[ -2\,(x - 1)\,x \Big]^{[0,1]}_{(+1)} + \Big[ 2x\,(1 + x) \Big]^{[-1,0]}_{(+(-1))} \nonumber \\
& + \frac{1}{3}\,\delta(1-x) - \frac{1}{3}\,\delta(1+x) \Bigg\} \,.
\end{align}%
\begin{align}
\label{eq:pol-gg-quasi-kernel-zp-hvbm}
C_{gg,zp}\left(x,\frac{\mu}{|x|p^z}\right) = {} & \frac{\alphas}{2\pi}\,C_A\,\Bigg\{ \Big[ -\frac{1}{(x - 1)\,(1 + x)} \Big]^{[1,\infty)}_{(+1)} \nonumber \\
& + \Big[ -\frac{x\,(5 - 3x - 5x^{2} + 4x^{3})}{(x - 1)\,(1 + x)} \Big]^{[0,1]}_{(+1)} \nonumber \\
& + \Big[ \frac{x\,(4x^{3} + 5x^{2} - 3x - 5)}{(x - 1)\,(1 + x)} \Big]^{[-1,0]}_{(+(-1))} + \Big[ \frac{1}{(x - 1)\,(1 + x)} \Big]^{(-\infty,-1]}_{(+(-1))} \nonumber \\
& + \Big( \frac{2}{3} + \frac{\LmuQ}{2} \Big)\delta(1-x) + \Big( -\frac{2}{3} - \frac{\LmuQ}{2} \Big)\delta(1+x) \Bigg\} \,.
\end{align}%
\begin{align}
\label{eq:pol-gg-quasi-kernel-pz-hvbm}
C_{gg,pz}\left(x,\frac{\mu}{|x|p^z}\right) = {} & \frac{\alphas}{2\pi}\,C_A\,\Bigg\{ \Big[ \frac{1}{(x - 1)\,(1 + x)} \Big]^{[1,\infty)}_{(+1)} + \Big[ -\frac{x\,(3 - 5x - 3x^{2} + 4x^{3})}{(x - 1)\,(1 + x)} \Big]^{[0,1]}_{(+1)} \nonumber \\
& + \Big[ \frac{x\,(4x^{3} + 3x^{2} - 5x - 3)}{(x - 1)\,(1 + x)} \Big]^{[-1,0]}_{(+(-1))} + \Big[ -\frac{1}{(x - 1)\,(1 + x)} \Big]^{(-\infty,-1]}_{(+(-1))} \nonumber \\
& + \Big( \frac{2}{3} - \frac{\LmuQ}{2} \Big)\delta(1-x) + \Big( -\frac{2}{3} + \frac{\LmuQ}{2} \Big)\delta(1+x) \Bigg\} \,.
\end{align}

\subsection{Gluon in quark}
\label{app:components-gq}

Factoring $(1/2) g_s^2 C_F$ times the master integral $I_z(1,0,0,0)$ out of the one-loop tilde form factors,
\begin{equation}\label{eq:pol-gq-itd-def}
	\Delta\mathcal{\widetilde M}_k^g(\nu,z^2) = \frac{1}{2}\, g_s^2\, C_F\, I_z(1,0,0,0)\, \Delta\mathcal{\widetilde M}_k^*(\nu,z^2)\,,
\end{equation}
leaves six non-zero components $\Delta\mathcal{\widetilde M}_k^*$; $\Delta\mathcal{\widetilde M}_{ppzz}^g$ vanishes at one loop and is stored as an explicit zero in the ancillary file:
\begin{align}
\label{eq:pol-gq-itd-pp-hvbm}
\Delta\mathcal{\widetilde M}_{pp}^*(\nu,z^2) = {} & -\frac{2(d-5)}{(d-4)\,\nu}\,\big(e^{i\nu} + e^{-i\nu} - 2\big) + i\,\big(e^{i\nu} - e^{-i\nu}\big) + \frac{\nu}{d-4}\,\big(e^{i\nu} + e^{-i\nu}\big) \,.
\end{align}%
\begin{align}
\label{eq:pol-gq-itd-zz-hvbm}
\Delta\mathcal{\widetilde M}_{zz}^*(\nu,z^2) = {} & \frac{d-2}{\nu}\,\big(e^{i\nu} + e^{-i\nu} - 2\big) \,.
\end{align}%
\begin{align}
\label{eq:pol-gq-itd-zp-hvbm}
\Delta\mathcal{\widetilde M}_{zp}^*(\nu,z^2) = {} & -\frac{d-5}{\nu}\,\big(e^{i\nu} + e^{-i\nu} - 2\big) + i\,\big(e^{i\nu} - e^{-i\nu}\big) \,.
\end{align}%
\begin{align}
\label{eq:pol-gq-itd-pz-hvbm}
\Delta\mathcal{\widetilde M}_{pz}^*(\nu,z^2) = {} & \frac{1}{\nu}\,\big(e^{i\nu} + e^{-i\nu} - 2\big) - i\,\big(e^{i\nu} - e^{-i\nu}\big) \,.
\end{align}%
\begin{align}
\label{eq:pol-gq-itd-gg-hvbm}
\Delta\mathcal{\widetilde M}_{gg}^*(\nu,z^2) = {} & \frac{2}{\nu}\,\big(e^{i\nu} + e^{-i\nu} - 2\big) \,.
\end{align}%
\begin{align}
\label{eq:pol-gq-itd-ev-hvbm}
\Delta\mathcal{\widetilde M}_{\text{ev}}^*(\nu,z^2) = {} & -\frac{1}{\nu}\,\big(e^{i\nu} + e^{-i\nu} - 2\big) \,.
\end{align}

Below we list the six bare one-loop pseudo-distributions.
The five non-vanishing auxiliary components ($k = zz, zp, pz, gg, \text{ev}$) carry neither a collinear pole nor a \UV{} counterterm at one loop, so their pseudo matching kernels $C_{gq,k}$ coincide identically with their bare distributions and are printed only once, as the bare expressions (with constant values $\pm K_{\infty,k}$ at $|x| > 1$ from \cref{eq:pol-Kinf}):
\begin{align}
\label{eq:pol-gq-pseudo-bare-pp-hvbm}
x\Delta\tilde{f}^{(1),\text{pseudo,bare}}_{g/q,\Delta\mathcal{M}_{pp}}(x,z^2) = {} & \frac{\alphas}{2\pi}\,C_F\,\Bigg\{ \frac{1}{\epsilon}\bigg[ \Big( -2x + x^{2} \Big)\theta(0<x<1) \nonumber \\
& \quad + \Big( -2x - x^{2} \Big)\theta(-1<x<0) \bigg] \nonumber \\
& + \Big( (x - 2)\,x\,\LmuP + 2\,(x - 1)\,x \Big)\theta(0<x<1) \nonumber \\
& + \Big( -x\,(2 + x)\,\LmuP - 2x\,(1 + x) \Big)\theta(-1<x<0) \Bigg\} \,.
\end{align}%
\begin{align}
\label{eq:pol-gq-pseudo-bare-zz-hvbm}
x\Delta\tilde{f}^{(1),\text{pseudo,bare}}_{g/q,\Delta\mathcal{M}_{zz}}(x,z^2) = {} & \frac{\alphas}{2\pi}\,C_F\,\Bigg\{ 2\,\theta(x>1) - 2\,(x - 2)\,x\,\theta(0<x<1) \nonumber \\
& + 2x\,(2 + x)\,\theta(-1<x<0) - 2\,\theta(x<-1) \Bigg\} \,.
\end{align}%
\begin{align}
\label{eq:pol-gq-pseudo-bare-zp-hvbm}
x\Delta\tilde{f}^{(1),\text{pseudo,bare}}_{g/q,\Delta\mathcal{M}_{zp}}(x,z^2) = {} & \frac{\alphas}{2\pi}\,C_F\,\Bigg\{ 3\,\theta(x>1) + \Big( 4x - x^{2} \Big)\theta(0<x<1) \nonumber \\
& + \Big( 4x + x^{2} \Big)\theta(-1<x<0) - 3\,\theta(x<-1) \Bigg\} \,.
\end{align}%
\begin{align}
\label{eq:pol-gq-pseudo-bare-pz-hvbm}
x\Delta\tilde{f}^{(1),\text{pseudo,bare}}_{g/q,\Delta\mathcal{M}_{pz}}(x,z^2) = {} & \frac{\alphas}{2\pi}\,C_F\,\Bigg\{ -\theta(x>1) - x^{2}\,\theta(0<x<1) + x^{2}\,\theta(-1<x<0) \nonumber \\
& + \theta(x<-1) \Bigg\} \,.
\end{align}%
\begin{align}
\label{eq:pol-gq-pseudo-bare-gg-hvbm}
x\Delta\tilde{f}^{(1),\text{pseudo,bare}}_{g/q,\Delta\mathcal{M}_{gg}}(x,z^2) = {} & \frac{\alphas}{2\pi}\,C_F\,\Bigg\{ 2\,\theta(x>1) - 2\,(x - 2)\,x\,\theta(0<x<1) \nonumber \\
& + 2x\,(2 + x)\,\theta(-1<x<0) - 2\,\theta(x<-1) \Bigg\} \,.
\end{align}%
\begin{align}
\label{eq:pol-gq-pseudo-bare-ev-hvbm}
x\Delta\tilde{f}^{(1),\text{pseudo,bare}}_{g/q,\Delta\mathcal{M}^g_\text{ev}}(x,z^2) = {} & \frac{\alphas}{2\pi}\,C_F\,\Bigg\{ -\theta(x>1) + \Big( -2x + x^{2} \Big)\theta(0<x<1) \nonumber \\
& + \Big( -2x - x^{2} \Big)\theta(-1<x<0) + \theta(x<-1) \Bigg\} \,.
\end{align}

At fixed $p^z$, the six bare quasi-distributions read (with the five non-vanishing auxiliary matching kernels $C_{gq,k}$ again equal to their bare expressions, whose boundary terms at $x = \pm\infty$ follow from \cref{app:fourier}):
\begin{align}
\label{eq:pol-gq-quasi-bare-pp-hvbm}
x\Delta\tilde{f}^{(1),\text{quasi,bare}}_{g/q,\Delta\mathcal{M}_{pp}}(x,p^z) = {} & \frac{\alphas}{2\pi}\,C_F\,\Bigg\{ \frac{1}{\epsilon}\bigg[ \Big[ -2x + x^{2} \Big]^{[0,1]}_{(+1)} + \Big[ -2x - x^{2} \Big]^{[-1,0]}_{(+(-1))} - \frac{2}{3}\,\delta(1-x) \nonumber \\
& \quad + \frac{2}{3}\,\delta(1+x) \bigg] + \Big[ -3 + (x - 2)\,x\,\log(x - 1) - 2x^{2}\,\log(x) \nonumber \\
& \qquad + x\,(2 + x)\,\log(1 + x) \Big]^{[1,\infty)}_{(+1)} + \Big[ -8x + 5x^{2} \nonumber \\
& \qquad + (x - 2)\,x\,\LmuQ - (x - 2)\,x\,\log(1 - x) - 2x^{2}\,\log(x) \nonumber \\
& \qquad + x\,(2 + x)\,\log(1 + x) \Big]^{[0,1]}_{(+1)} + \Big[ -8x - 5x^{2} - x\,(2 + x)\,\LmuQ \nonumber \\
& \qquad - (x - 2)\,x\,\log(1 - x) + 2x^{2}\,\log(-x) \nonumber \\
& \qquad + x\,(2 + x)\,\log(1 + x) \Big]^{[-1,0]}_{(+(-1))} + \Big[ 3 \nonumber \\
& \qquad - x\,(2 + x)\,\log(-x - 1) - (x - 2)\,x\,\log(1 - x) \nonumber \\
& \qquad + 2x^{2}\,\log(-x) \Big]^{(-\infty,-1]}_{(+(-1))} + \Big( -\frac{10}{9} - \frac{2\,\LmuQ}{3} \Big)\delta(1-x) \nonumber \\
& + \Big( \frac{10}{9} + \frac{2\,\LmuQ}{3} \Big)\delta(1+x) \Bigg\} \,.
\end{align}%
\begin{align}
\label{eq:pol-gq-quasi-bare-zz-hvbm}
x\Delta\tilde{f}^{(1),\text{quasi,bare}}_{g/q,\Delta\mathcal{M}_{zz}}(x,p^z) = {} & \frac{\alphas}{2\pi}\,C_F\,\Bigg\{ \frac{1}{\epsilon}\bigg[ -\frac{(\delta^+)'(1/x)}{x^2} - \frac{(\delta^-)'(1/x)}{x^2} \bigg] + \Big[ 2 \Big]^{[1,\infty)}_{(+\infty,1)} \nonumber \\
& + \Big[ -2\,(x - 2)\,x \Big]^{[0,1]}_{(+1)} + \Big[ 2x\,(2 + x) \Big]^{[-1,0]}_{(+(-1))} + \Big[ -2 \Big]^{(-\infty,-1]}_{(+(-\infty),1)} \nonumber \\
& + \frac{4}{3}\,\delta(1-x) - \frac{4}{3}\,\delta(1+x) - 2\,\frac{\delta^+(1/x)}{x^2} + 2\,\frac{\delta^-(1/x)}{x^2} \nonumber \\
& + \Big( 1 - \LmuQ \Big)\frac{(\delta^+)'(1/x)}{x^2} + \Big( 1 - \LmuQ \Big)\frac{(\delta^-)'(1/x)}{x^2} \Bigg\} \,.
\end{align}%
\begin{align}
\label{eq:pol-gq-quasi-bare-zp-hvbm}
x\Delta\tilde{f}^{(1),\text{quasi,bare}}_{g/q,\Delta\mathcal{M}_{zp}}(x,p^z) = {} & \frac{\alphas}{2\pi}\,C_F\,\Bigg\{ \frac{1}{\epsilon}\bigg[ -\frac{3}{2}\,\frac{(\delta^+)'(1/x)}{x^2} - \frac{3}{2}\,\frac{(\delta^-)'(1/x)}{x^2} \bigg] + \Big[ 3 \Big]^{[1,\infty)}_{(+\infty,1)} \nonumber \\
& + \Big[ 4x - x^{2} \Big]^{[0,1]}_{(+1)} + \Big[ 4x + x^{2} \Big]^{[-1,0]}_{(+(-1))} + \Big[ -3 \Big]^{(-\infty,-1]}_{(+(-\infty),1)} \nonumber \\
& + \frac{5}{3}\,\delta(1-x) - \frac{5}{3}\,\delta(1+x) - 3\,\frac{\delta^+(1/x)}{x^2} + 3\,\frac{\delta^-(1/x)}{x^2} \nonumber \\
& + \Big( -1 - \frac{3\,\LmuQ}{2} \Big)\frac{(\delta^+)'(1/x)}{x^2} + \Big( -1 - \frac{3\,\LmuQ}{2} \Big)\frac{(\delta^-)'(1/x)}{x^2} \Bigg\} \,.
\end{align}%
\begin{align}
\label{eq:pol-gq-quasi-bare-pz-hvbm}
x\Delta\tilde{f}^{(1),\text{quasi,bare}}_{g/q,\Delta\mathcal{M}_{pz}}(x,p^z) = {} & \frac{\alphas}{2\pi}\,C_F\,\Bigg\{ \frac{1}{\epsilon}\bigg[ \frac{1}{2}\,\frac{(\delta^+)'(1/x)}{x^2} + \frac{1}{2}\,\frac{(\delta^-)'(1/x)}{x^2} \bigg] + \Big[ -1 \Big]^{[1,\infty)}_{(+\infty,1)} \nonumber \\
& + \Big[ -x^{2} \Big]^{[0,1]}_{(+1)} + \Big[ x^{2} \Big]^{[-1,0]}_{(+(-1))} + \Big[ 1 \Big]^{(-\infty,-1]}_{(+(-\infty),1)} - \frac{1}{3}\,\delta(1-x) \nonumber \\
& + \frac{1}{3}\,\delta(1+x) + \frac{\delta^+(1/x)}{x^2} - \frac{\delta^-(1/x)}{x^2} + \frac{\LmuQ}{2}\,\frac{(\delta^+)'(1/x)}{x^2} \nonumber \\
& + \frac{\LmuQ}{2}\,\frac{(\delta^-)'(1/x)}{x^2} \Bigg\} \,.
\end{align}%
\begin{align}
\label{eq:pol-gq-quasi-bare-gg-hvbm}
x\Delta\tilde{f}^{(1),\text{quasi,bare}}_{g/q,\Delta\mathcal{M}_{gg}}(x,p^z) = {} & \frac{\alphas}{2\pi}\,C_F\,\Bigg\{ \frac{1}{\epsilon}\bigg[ -\frac{(\delta^+)'(1/x)}{x^2} - \frac{(\delta^-)'(1/x)}{x^2} \bigg] + \Big[ 2 \Big]^{[1,\infty)}_{(+\infty,1)} \nonumber \\
& + \Big[ -2\,(x - 2)\,x \Big]^{[0,1]}_{(+1)} + \Big[ 2x\,(2 + x) \Big]^{[-1,0]}_{(+(-1))} + \Big[ -2 \Big]^{(-\infty,-1]}_{(+(-\infty),1)} \nonumber \\
& + \frac{4}{3}\,\delta(1-x) - \frac{4}{3}\,\delta(1+x) - 2\,\frac{\delta^+(1/x)}{x^2} + 2\,\frac{\delta^-(1/x)}{x^2} \nonumber \\
& - \LmuQ\,\frac{(\delta^+)'(1/x)}{x^2} - \LmuQ\,\frac{(\delta^-)'(1/x)}{x^2} \Bigg\} \,.
\end{align}%
\begin{align}
\label{eq:pol-gq-quasi-bare-ev-hvbm}
x\Delta\tilde{f}^{(1),\text{quasi,bare}}_{g/q,\Delta\mathcal{M}^g_\text{ev}}(x,p^z) = {} & \frac{\alphas}{2\pi}\,C_F\,\Bigg\{ \frac{1}{\epsilon}\bigg[ \frac{1}{2}\,\frac{(\delta^+)'(1/x)}{x^2} + \frac{1}{2}\,\frac{(\delta^-)'(1/x)}{x^2} \bigg] + \Big[ -1 \Big]^{[1,\infty)}_{(+\infty,1)} \nonumber \\
& + \Big[ -2x + x^{2} \Big]^{[0,1]}_{(+1)} + \Big[ -2x - x^{2} \Big]^{[-1,0]}_{(+(-1))} + \Big[ 1 \Big]^{(-\infty,-1]}_{(+(-\infty),1)} \nonumber \\
& - \frac{2}{3}\,\delta(1-x) + \frac{2}{3}\,\delta(1+x) + \frac{\delta^+(1/x)}{x^2} - \frac{\delta^-(1/x)}{x^2} \nonumber \\
& + \frac{\LmuQ}{2}\,\frac{(\delta^+)'(1/x)}{x^2} + \frac{\LmuQ}{2}\,\frac{(\delta^-)'(1/x)}{x^2} \Bigg\} \,.
\end{align}

\subsection{Quark in gluon}
\label{app:components-qg}

The two diagrams of \cref{fig:qg-direct,fig:qg-crossed} yield the same bare one-loop matrix element $\Delta\mathcal{Q}^{(1)}_{qg}$ for $\gamma^0\gamma_5$ and $\gamma^z\gamma_5$ (\cref{sec:results-qg}), displayed below with $I_z(1,0,0,0)$ kept explicit, followed by its bare pseudo- and quasi-distributions:
\begin{align}
\label{eq:pol-qg-itd-hvbm}
\Delta\mathcal{Q}^{(1)}_{qg} = {} & -\frac{2}{d-4}\,g_s^2\,T_R\,\frac{1}{(\pz)^2}\,\zt\,I_z(1,0,0,0) \nonumber \\
& \times \Big[ e^{i\pz}\big((\pz)^{2} + 2i\,\pz\big) - e^{-i\pz}\big((\pz)^{2} - 2i\,\pz\big) - 4i\,\pz \Big] \,.
\end{align}%
\begin{align}
\label{eq:pol-qg-pseudo-bare-hvbm}
\Delta\tilde{f}^{(1),\text{pseudo,bare}}_{q/g}(x,z^2) = {} & \frac{\alphas}{2\pi}\,T_R\,\Bigg\{ \frac{1}{\epsilon}\bigg[ \Big[ 1 - 2x \Big]^{[0,1]}_{(+1)} + \Big[ 1 + 2x \Big]^{[-1,0]}_{(+(-1))} \bigg] \nonumber \\
& + \Big[ -(2x - 1)\,\LmuP \Big]^{[0,1]}_{(+1)} + \Big[ (1 + 2x)\,\LmuP \Big]^{[-1,0]}_{(+(-1))} \Bigg\} \,.
\end{align}%
\begin{align}
\label{eq:pol-qg-quasi-bare-hvbm}
\Delta\tilde{f}^{(1),\text{quasi,bare}}_{q/g}(x,p^z) = {} & \frac{\alphas}{2\pi}\,T_R\,\Bigg\{ \frac{1}{\epsilon}\bigg[ \Big[ 1 - 2x \Big]^{[0,1]}_{(+1)} + \Big[ 1 + 2x \Big]^{[-1,0]}_{(+(-1))} \bigg] \nonumber \\
& + \Big[ -(2x - 1)\,\log(x - 1) + 4x\,\log(x) \nonumber \\
& \qquad - (1 + 2x)\,\log(1 + x) \Big]^{[1,\infty)}_{(+1)} + \Big[ -(2x - 1)\,\LmuQ - 4\,(x - 1) \nonumber \\
& \qquad + (2x - 1)\,\log(1 - x) + 4x\,\log(x) \nonumber \\
& \qquad - (1 + 2x)\,\log(1 + x) \Big]^{[0,1]}_{(+1)} + \Big[ 4\,(1 + x) + (1 + 2x)\,\LmuQ \nonumber \\
& \qquad + (2x - 1)\,\log(1 - x) - 4x\,\log(-x) \nonumber \\
& \qquad - (1 + 2x)\,\log(1 + x) \Big]^{[-1,0]}_{(+(-1))} + \Big[ (1 + 2x)\,\log(-x - 1) \nonumber \\
& \qquad + (2x - 1)\,\log(1 - x) - 4x\,\log(-x) \Big]^{(-\infty,-1]}_{(+(-1))} \Bigg\} \,.
\end{align}
\section{The ancillary file}
\label{app:ancillary}

The ancillary file \texttt{pol\_helicity\_oneloop.m} stores all one-loop expressions of this paper as a single Mathematica association (116 keys).
Every form factor, bare distribution, matching kernel, operator shift, and hadron axial-charge relation printed in \cref{sec:results,app:components} is indexed alongside its equation label.
The file also includes the parallel NDR quark-in-quark check (\cref{sec:results-qq}), the \UV{}-renormalized quark-in-quark distributions, the vanishing gluon-in-gluon and gluon-in-quark form-factor components, and the per-side $x^{-1}$ moments of the gluon kernels for $\widetilde{M}_{00}$ and $O_{g,h}$ (\cref{sec:results-cross}; moments of $m^{0\mu;3\mu}$ follow from the stored $pp$ and $pz$ component kernels).
All channels are stored in the HVBM scheme (\cref{sec:scheme}), with NDR entries included solely for the quark-in-quark check.
The finite quark-operator conversion $z_{qq}(x) = -4C_F(1-x)$ (in units of $\alphas/(2\pi)$) is stored as a separate entry (\texttt{qq/lightcone/zqq/HVBM}) rather than absorbed into the quark kernels, giving $C^\text{fit}_{qq,\Gamma} = C^\text{HVBM}_{qq,\Gamma} - z_{qq}$; no finite renormalization enters the other channels at one loop.

Each entry is addressed by a key of the form \texttt{channel/object/stage/component/scheme}, whose fields and exceptions are listed in \cref{tab:anc-keys} (e.g.\ \texttt{gq/quasi/kernel/zp/HVBM}).
Distribution and kernel entries (\texttt{type -> "distribution"}) record the equation label, a boolean flag indicating whether the expression is printed in the paper, the overall prefactor and kinematic arguments, and the Laurent coefficients in $\epsilon$ ($d = 4 - 2\epsilon$).
Ioffe-time form-factor entries (\texttt{type -> "itd"}) give the closed-form expression and its tree normalization, while the hadron axial-charge entry (\texttt{type -> "relation"}) records the Ioffe-time and $x$-space expressions.
Finally, moment entries (\texttt{type -> "moment"}) store the per-side Laurent parts (or \texttt{Missing["LogDivergent"]} where the fixed-order $x^{-1}$ pseudo moment diverges logarithmically).
The channel prefactors are $\alphas C_F/(2\pi)$ for quark in quark and gluon in quark, $\alphas C_A/(2\pi)$ for gluon in gluon, and $\alphas T_R/(2\pi)$ per flavor for quark in gluon, with scale dependence carried by $\LmuP$ and $\LmuQ$ (\cref{sec:matching}).
Within each Laurent coefficient, the $x$ dependence uses the five distribution heads of \cref{tab:anc-heads}, encoding the region functions, endpoint plus distributions, and subtractions and boundary deltas at $x = \pm\infty$ defined in \cref{sec:matching,app:fourier}.

\begin{table}[t]
	\centering
	\small
	\begin{tabular}{@{}lp{0.78\linewidth}@{}}
		\hline
		field & values \\
		\hline
		channel & \texttt{qq}, \texttt{gg}, \texttt{gq}, \texttt{qg} \\
		object & \texttt{pseudo}, \texttt{quasi} (distributions); \texttt{itd} (form factors in Ioffe time); \texttt{lightcone} ($z_{qq}$); \texttt{hadron} (hadron $K_\infty$ relation); \texttt{moment} ($x^{-1}$ moments of the gluon-in-gluon and gluon-in-quark kernels) \\
		stage & \texttt{bare}, \texttt{ren} (quark in quark only), \texttt{kernel}, \texttt{shift} ($\gamma^z\gamma_5 - \gamma^0\gamma_5$, quark in quark only) \\
		component & \texttt{g0g5}, \texttt{gzg5}, \texttt{gzg5-g0g5} ($\Gamma$, quark in quark); \texttt{pp}, \texttt{z} (quark form factors); \texttt{zqq} ($z_{qq}$); $k$ (gluon); \texttt{tree} (gluon-in-gluon tree); \texttt{K} (hadron $K_\infty$ relation) \\
		scheme & \texttt{HVBM}; \texttt{NDR} (quark in quark only) \\
		\hline
	\end{tabular}
	\caption{Fields of the 116 keys of the ancillary file, \texttt{channel/\allowbreak object/\allowbreak stage/\allowbreak component/\allowbreak scheme}, for example \texttt{gq/\allowbreak quasi/\allowbreak kernel/\allowbreak zp/\allowbreak HVBM}, with $k \in \{\texttt{pp}, \texttt{zz}, \texttt{zp}, \texttt{pz}, \texttt{ppzz}, \texttt{gg}, \texttt{ev}\}$ the form factors $\Delta\mathcal{\widetilde M}_k$. Exceptions to the five-field layout: quark-in-gluon keys omit \texttt{component}; \texttt{itd}, \texttt{lightcone}, and \texttt{hadron} keys omit \texttt{stage}; the scheme-independent \texttt{shift} keys (\texttt{qq/\allowbreak pseudo/\allowbreak shift/\allowbreak gzg5-g0g5}, \texttt{qq/\allowbreak quasi/\allowbreak shift/\allowbreak gzg5-g0g5}) omit \texttt{scheme}; and \texttt{moment} keys read \texttt{channel/\allowbreak moment/\allowbreak xinv/\allowbreak case/\allowbreak operator/\allowbreak scheme}, with case \texttt{pseudo} or \texttt{quasi} and operator \texttt{M00} ($\widetilde{M}_{00}$) or \texttt{Ogh} ($O_{g,h}$).}
	\label{tab:anc-keys}
\end{table}

\begin{table}[t]
	\centering
	\small
	\begin{tabular}{@{}ll@{}}
		\hline
		head & distribution \\
		\hline
		\texttt{ThetaRegion[f, \{a, b\}]} & $f(x)$ on $a<x<b$: $\int_a^b \mathrm{d}x\, f\,\phi$ \\
		\texttt{PlusSub[f, \{a, b\}, c]} & $\int_a^b \mathrm{d}x\, f\,[\phi(x)-\phi(c)]$, $c=\pm1$ \\
		\texttt{PlusSubInf[f, \{a, b\}, m]} & $\int_a^b \mathrm{d}x\, f\,\big[\phi(x)-\sum_{j=0}^{m}\Phi_j\,x^{-j}\big]$ at the infinite end \\
		\texttt{DeltaAt[1]}, \texttt{DeltaAt[-1]} & $\delta(1-x)$, $\delta(1+x)$ \\
		\texttt{DeltaBoundary[s, n]} & $(\delta^{s})^{(n)}(1/x)/x^2$ at $x=s\infty$ ($s = \pm 1$): $(-1)^n\, n!\,\Phi^{s}_n$ \\
		\hline
	\end{tabular}
	\caption{Distribution heads of the ancillary file, with $\Phi_j$ the coefficient of $x^{-j}$ of the test function $\phi$ at the infinite end of the region.}
	\label{tab:anc-heads}
\end{table}

	\newpage
	
\providecommand{\href}[2]{#2}\begingroup\raggedright\endgroup

\end{document}